\documentclass[]{aa}  

\usepackage{graphicx}
\usepackage{txfonts}
\usepackage{lipsum}
\usepackage{subcaption}         
\usepackage{lscape}            
                                
\usepackage{placeins}

\usepackage{threeparttable}        
\RequirePackage{etex}

\usepackage{hyperref}
\hypersetup{
    colorlinks=true,
    linkcolor=blue,
    citecolor=blue
    }
\usepackage{sidecap}

\begin{document}

   \title{Vertical wind shear hints at magnetically damped circulation on the ultra-hot Jupiter KELT-20b}

    \titlerunning{Vertical wind shear hints at magnetically damped circulation on the ultra-hot Jupiter KELT-20b}

   \author{V.~De Lia\inst{1} \thanks{Corresponding author: \email{vdelia@oca.eu}}
        \and V.~Parmentier \inst{1} \fnmsep \and  J.\,V.~Seidel\inst{1,2} \and R.~Van Den Broeck \inst{1} \and  H.~Beltz \inst{3} \and B.~Prinoth \inst{4,5} \and T.\,D.~Komacek \inst{6} \and E.~Rauscher \inst{7} \and T.~Hood \inst{1} \and J.\,L.~Bean \inst{8} \and M.~Brogi \inst{9,10} \and A.~Simonnin \inst{5} \and L.~Pino \inst{11} \and S.\,K.~Nugroho \inst{12}
        }

   \institute{Laboratoire Lagrange, Université Côte d’Azur, Observatoire de la Côte d’Azur, CNRS, Nice, France 
    \and 
    European Southern Observatory, Alonso de Córdova 3107, Vitacura, Región Metropolitana, Chile
    \and
    Department of Physics and Astronomy, University of Kansas, Lawrence, KS, USA
    \and 
    European Southern Observatory, Karl-Schwarzschild-Strasse 2, 85748 Garching, Germany
    \and
    Lund Observatory, Division of Astrophysics, Department of Physics, Lund University, Box 118, 221 00 Lund, Sweden
    \and
    Atmospheric, Oceanic and Planetary Physics, Department of Physics, University of Oxford, Parks Road, Oxford OX1 3PU, United Kingdom
    \and
    Astronomy Department, University of Michigan, Ann Arbor, MI 48109, USA
    \and
    Department of Astronomy \& Astrophysics, University of Chicago, Chicago, IL 60637, USA
    \and
    Dipartimento di Fisica, Universit\`a degli Studi di Torino, via P. Giuria 1, 10125 Torino, Italy
    \and
    INAF-Osservatorio Astrofisico di Torino, Via Osservatorio 20, 10025 Pino Torinese, Italy
    \and 
    INAF-Osservatorio Astrofisico di Arcetri, Largo Enrico Fermi, Florence, Italy
    \and
    Department of Earth and Planetary Sciences, School of Science, Institute of Science Tokyo, 2-12-1 Ookayama, Meguro, Tokyo 152-8551, Japan
    }

   \date{Received 12 May 2026 / Accepted 27 November 2026}

  \abstract
   {} 
   {We analyse one transit observation of the ultra-hot Jupiter KELT-20b ($T_\mathrm{eq}=2262\pm73$\,K, $R_p = 1.735^{+0.070}_{-0.075}\,R_\mathrm{Jup}$) from the high-resolution spectrograph MAROON-X. The goal is to characterize both the chemical composition and the dynamics of its atmosphere.} 
   {Key steps of the data reduction include telluric removal using {\tt{molecfit}}, cross-correlation with template spectra, and Rossiter-McLaughlin effect correction with the {\tt{StarRotator}} package. We also derive a new method that allows to map each detected species to their respective probed pressure layer in the atmosphere.}
   {We report the detection of Ca, Ca+, Cr, Fe, Fe+, K, Mg, Na, and V in the atmosphere of KELT-20b. We also tentatively detect Ni and Mn and report non detections of Ti, TiO, and VO. We separate Fe and Cr detections in two components, by selectively choosing the maximum line depth of our template spectra. We find Doppler shift velocities varying between species, with values ranging from $v\approx-6$\,km\,s$^{-1}$ to $v\approx0$\,km\,s$^{-1}$. We interpret this range of velocity as a vertical wind shear in the atmosphere of the exoplanet. We find that hydrodynamical models do not predict a decreasing velocity with altitude, and conclude that magnetic effects are likely the origin of this gradient. We compare the profile to two magnetic drag models and find that the vertical wind shear allows to constrain the vertical gradient of ionisation fraction and temperature.
} 
   {Despite the detection of a large chemical inventory in KELT-20b, we do not detect TiO and VO, which might be the result of condensation mechanisms. The decreasing wind speed with altitude cannot be reproduced by hydrodynamics models and is likely due to magnetically damped atmospheric circulation. However, a quantitative comparison requires more advanced magnetohydrodynamics simulations of ultra-hot Jupiter atmospheres that can couple magnetic induction with other complex physical processes shaping their atmospheric circulation.  }


   \maketitle
    \nolinenumbers

\section{Introduction} \label{sec:intro}

Hot Jupiters are exoplanets of the approximate size of Jupiter, but orbiting at very short distances from their stars with periods of less than 10 days. Providing accurate dynamical measurements of Hot Jupiter circulation is crucial to test our understanding of atmospheric dynamics in a highly irradiated regime. First hints at the dynamical structure of exoplanets were provided by phase curves, i.e. the variation of the planet brightness as a function of time \citep{2007Knutson}. Indeed, global circulation models (GCMs) predicted that an offset of the maximum of hot Jupiter phase curves should be observed, due to an eastward equatorial jet \citep{2002Showman}. The actual measurement of this offset using infrared phase curves allowed to provide indirect evidence for the presence of an equatorial jet-stream in a few Hot Jupiters \citep{2014Stevenson, 2021Bell}. The variation of the offset with wavelength even showed that vertical information may be retrieved from phase curves \citep{2014Stevenson}. Several space telescope observations showed that phase curve offsets were reduced for planets at increasingly higher equilibrium temperatures \citep{2018Parmentier-book,2019Arcangeli, 2023Coulombe}, indicating that Hot Jupiter circulations likely convert from an equatorial jet stream to a substellar-to-antistellar flow, as temperature increases. However, these phase curve offsets are determined by a combination of factors: wind speed, radiative cooling, chemistry \citep{2013Parmentier, 2015Kataria, 2018Mendonca,2018Drummond,2024Roth}, presence of clouds \citep{2021Parmentier, 2021Roman,2023Steinrueck}, magnetic field \citep{2013Rauscher, 2022Beltz}, and thus require complex GCMs to be interpreted. Accurate estimations of wind speeds are thus difficult since this indirect method is convoluted and contains many degeneracies. In addition, these GCMs often contain artificial numerical damping or hyper-dissipation that can affect the calculated wind speed \citep{2011Heng, 2018Koll}.

Measuring wind speeds directly in hot exoplanets can partly remove these degeneracies. Direct measurements have become possible with the advent of high spectral resolution spectrographs. More than a decade ago, the very first detection of a blueshifted molecular signature of 2\,km\,s$^{-1}$ in the atmosphere of a Hot Jupiter was reported using high-resolution cross-correlation spectroscopy \citep{2010Snellen}. This breakthrough paved the way toward the direct characterization of the dynamics of exoplanet atmospheres. Ultra-hot Jupiters, hot Jupiters with equilibrium temperatures exceeding 2000\,K \citep{2018Parmentier, 2018Bell}, are favoured targets to test these new methods thanks to their hot and inflated atmospheres providing highly favourable signal-to-noise values. The development of a new generation of spectrographs (e.g. MAROON-X \citep{2020Seifahrt}, ESPRESSO \citep{2021Pepe}) led to an increasing number of identified dynamical features in ultra-hot Jupiters. First of all, time-resolved spectroscopy allowed the measurement of the time-variable Doppler shift of absorption spectral lines during transit, which has been interpreted as an asymmetry on the thermal and chemical properties of the two planetary limbs (e.g. \citet{2020Ehrenreich, 2023Pelletier}). The signature of an equatorial jet could be hinted by a double-peaked feature in the cross-correlation function (CCF). Indeed, the trailing limb may in this case have a blueshifted signature, while the leading limb would have a redshifted counterpart. However, this feature has never been found in ultra-hot Jupiters yet. The only double-peaked feature observation, interpreted has an equatorial jet stream, has been reported in the Hot Jupiter WASP-127b ($T_\mathrm{eq}=1135 $\,K; \citet{2025Nortmann}). However, a jet was discovered in the ultra-hot Jupiter WASP-121b ($T_\mathrm{eq} = 2350 $\,K), but from the time-resolved observation of the Na doublet line shape \citep{2025Seidel}. Systematic blueshifts as a function of time have been detected in transmission spectra of ultra-hot Jupiters (e.g. \citet{2020Nugroho, 2021Seidel, 2021Borsa,2022Kesseli, 2025Simonnin,2024Prinoth,2024Damasceno, 2024Maguire}). These blueshifts indicate that the portions of the atmosphere probed by transmission spectroscopy are likely dominated by substellar-to-antistellar flows. This dynamical regime is expected for the highly irradiated planets since equatorial jets are weakened as temperature increases \citep{2016Komacek}.

Chemical species do not probe the same pressure layers, depending on their opacity and their abundance distribution across the atmosphere \citep{2012Miller}. At first, these vertical effects on the Doppler shifts measurements were only explored using narrow band analysis and estimations of the pressure levels were qualitative, for instance the cases of highly-broadened sodium features \citep{2019Seidel}. However, it is now possible to estimate quantitatively the pressure layer probed by each species \citep{2025Seidel}, using contribution functions that estimate the distribution of pressures probed by a set of spectral lines. \citet{2024Kesseli} pioneered an alternative approach that uses the intrinsic difference in probing depth for different lines of the same species and found that the wind speed of iron actually decrease as a function of altitude in WASP-76b. Given the use of single lines, they reverted to line strength ratios and full-width half maximum (FWHM) to conclude that the observed trend is likely the consequence of magnetic drag effects. Thus, accurate measurements of the vertical wind shears could be proxies for local magnetic fields of the hottest exoplanets. Estimations of this vertical profile must be gathered for several targets in order to reach a robust population-level trend.

\begin{figure}
    \centering
    \includegraphics[width=\linewidth]{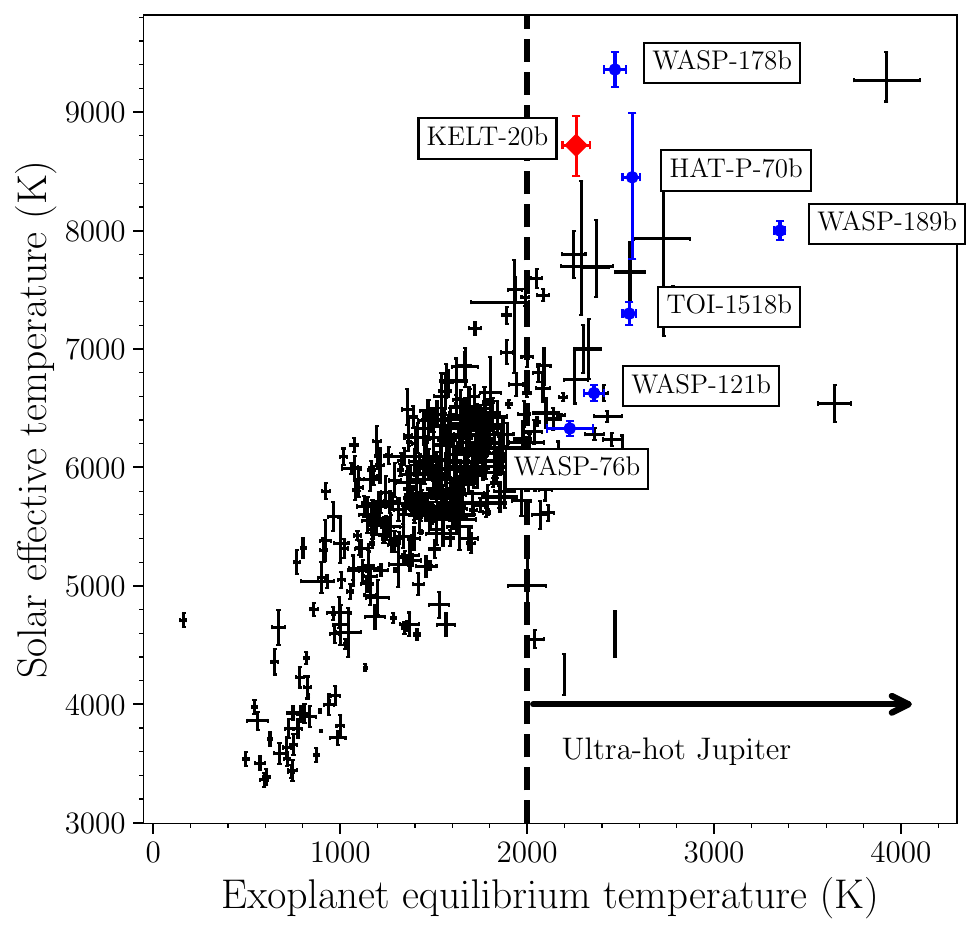}
    \caption{Exoplanet population represented in the host star effective temperature-equilibrium temperature plane. KELT-20b is shown as a red diamond, while other ultra-hot Jupiters with transit detection of iron are shown as blue dots. This figure uses data from the NASA Exoplanet Archive \citep{2025Christiansen} (downloaded on 27 Oct 2026).}
    \label{fig:population}
\end{figure}

KELT-20b (also known as MASCARA-2b and HD 185603b) is an ultra-hot Jupiter with an equilibrium temperature $T_\mathrm{eq}=2262\pm73 $\,K \citep{2017Lund, 2018Talens}, orbiting an A-type star. Fig.~\ref{fig:population} highlights the position of this exoplanet in the ultra-hot Jupiter population. KELT-20 stands out by its host star effective temperature, one of the hottest among ultra-hot Jupiters with $T_\mathrm{eff}\approx 9000$\,K. Numerous chemical species have been previously detected in the atmosphere of KELT-20b, such as Fe, Ca, Mg, Si, H$_2$O, Fe+ \citep{2019Casasayas-Barris, 2022Cont, 2022Fu, 2020Hoeijmakers, 2024Stangret}. Surprisingly, no strong optical absorbers such as TiO and VO have been found to date \citep{2020Nugroho}, despite emission features from dayside emission spectroscopy that show a thermal inversion \citep{2022Yan, 2022Borsa}. Additional emission observations hinted at an asymmetric pressure-temperature ($P$-$T$) profile between leading and trailing limbs \citep{2026Bonidie}. Detection of individual spectral lines of Fe+ and H showed the importance of taking into account non-local thermodynamic effects in the upper atmosphere of KELT-20b \citep{2023Fossati,2024Stangret}. Finally, excess absorption in far UV has been found from \textit{Hubble} Space Telescope transit observations \citep{2025Behr}. A few measurements of atmospheric dynamics have been reported thanks to cross-correlation Doppler shifts measurements, deviating from the expected systemic velocity. For instance, blueshifts of H, Na \citep{2019Casasayas-Barris} and Fe, Cr \citep{2026Lenhart} detections have been reported using transmission spectroscopy, indicating that strong winds are likely present in the atmosphere of KELT-20b. Finally, an intriguing double feature in the signal of Fe might hint at even finer dynamics in the deeper atmosphere \citep{2020Nugroho}.

This work presents the analysis of a single high-resolution spectroscopy transit of KELT-20b with the MAROON-X spectrograph. We first tackle the data reduction, including telluric removal and Rossiter-McLaughlin (RM) masking, in Sect.~\ref{sec:data_red}. Then, we discuss the detection of several chemical species, the detection of two components of Fe and Cr, and develop a method to build the velocity profile as a function of pressure and interpret it with two magnetic drag models in Sect.~\ref{sec:results}. We finally conclude in Sect.~\ref{sec:conclusion}.

\section{Data reduction and processing} \label{sec:data_red}

\subsection{Data reduction}\label{subsec:continuum}

KELT-20b (general parameters can be found in Table~\ref{tab:KELT_param}) was observed during the night of the 07-Jul-2023 at Gemini North, using the MAROON-X spectrograph \citep{2020Seifahrt}. 29 exposures were taken during the transit of the planet, with an integration time of 450s and 490s for the red and blue arms respectively. Integration times are different because the blue arm has a lower reading time than the red arm \citep{2020Seifahrt}. The associated smearing due to the orbital velocity of the planet is 1.7\,km\,s$^{-1}$ for a single exposure. The airmass varied between 1.04 and 1.49 during the transit. One exposure of MAROON-X raw data is composed of two independent spectra from the red and blue arms. There are respectively 28 and 33 orders for the red and blue arms, achieving a spectral resolution $R\approx 85\;000$. We use the standard MAROON-X pipeline \citep{2020Seifahrt} to convert raw data into two cubes, one for each arm. We report a wavelength-averaged signal-to-noise ratio (S/N) that varied between exposures, with values comprised between 413 and 534 (average=460).

\begin{figure}
    \centering
    \includegraphics[width=\linewidth]{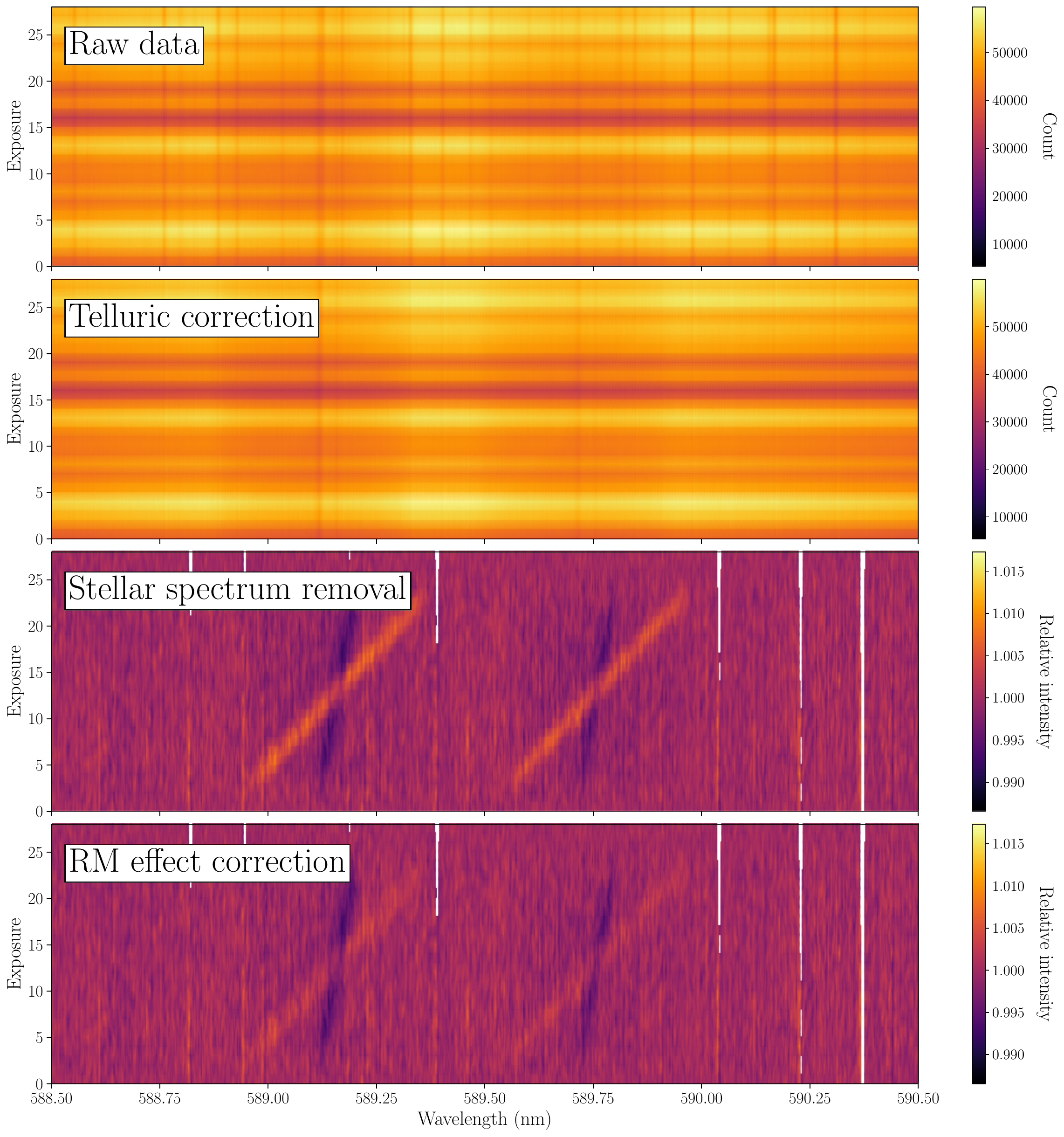}
    \caption{Reduction process of the MAROON-X data for a portion of the order 12 of the blue arm. Starting from the top, the first panel shows raw MAROON-X data. The second panel represents the data divided by the {\tt{molecfit}} spectrum, thus removing telluric features. The third panel shows the telluric-corrected data divided by the master stellar spectrum, and subsequently divided by a second-order polynomial fit in order to further flatten the residual. We also apply a $7\sigma$ clipping filter to remove outliers, and all data points where the telluric transmission is less than $95\%$ have been flagged as NaN. Finally, the last panel shows the result of a similar procedure, but with the initial raw data divided by the residuals of the stellar spectrum modelled in {\tt{StarRotator}}.}
    \label{fig:reduction_process}
\end{figure}

We apply {\tt{molecfit}} 1.5.3 to the data. {\tt{molecfit}} is an algorithm provided by the European Southern Observatory (ESO) to remove telluric contamination out of high-resolution spectra \citep{2015Smette, 2015Kausch}. We follow the procedure of application of {\tt{molecfit}} to MAROON-X data, as developed in \citet{2024Prinoth}. We apply additionally a masking approach, and discarded from the analysis wavelengths regions that display strong telluric lines. We mask telluric lines that have less than 5 \% of transmission. This allows to recover a spectrum that is partially corrected from telluric lines (second panel of Fig.~\ref{fig:reduction_process}). The correction is not perfect, as a few residuals of telluric lines that look like faint, thin, and nearly vertical structures can be perceived in the third and fourth panels of Fig.~\ref{fig:reduction_process}. However, the impact of these residuals is negligible since the planet orbital velocity is large enough so that the absorption of the planet is well-separated from the residual telluric absorption in the velocity space.

We follow the general post-processing steps of \citet{2023Pelletier} without the principal component analysis since we already applied a {\tt{molecfit}} correction. Data is shifted in the frame of the host star using the systemic velocity $v^*_\mathrm{sys} = -24.63 \pm 0.01$\,\,km\,s$^{-1}$, derived from the same dataset in \citet{2026Seidel}, which together with the typical surface convection of A-type host star (0.7\,km\,s$^{-1}$; \citet{1996Freytag}), leads to $v^*_\mathrm{sys} = -24.6 \pm 0.7$\,\,km\,s$^{-1}$. Afterward, we perform the division by the master stellar spectrum, division by a second-order polynomial for each order to flatten the spectrum, and filtering of any outliers by flagging them as not a number (NaN). The third panel of Fig.~\ref{fig:reduction_process} shows cleaned data after all these processes were applied. For this order, the planetary signal of the Na doublet can be already observed.

\begin{figure}
    \includegraphics[width=\linewidth]{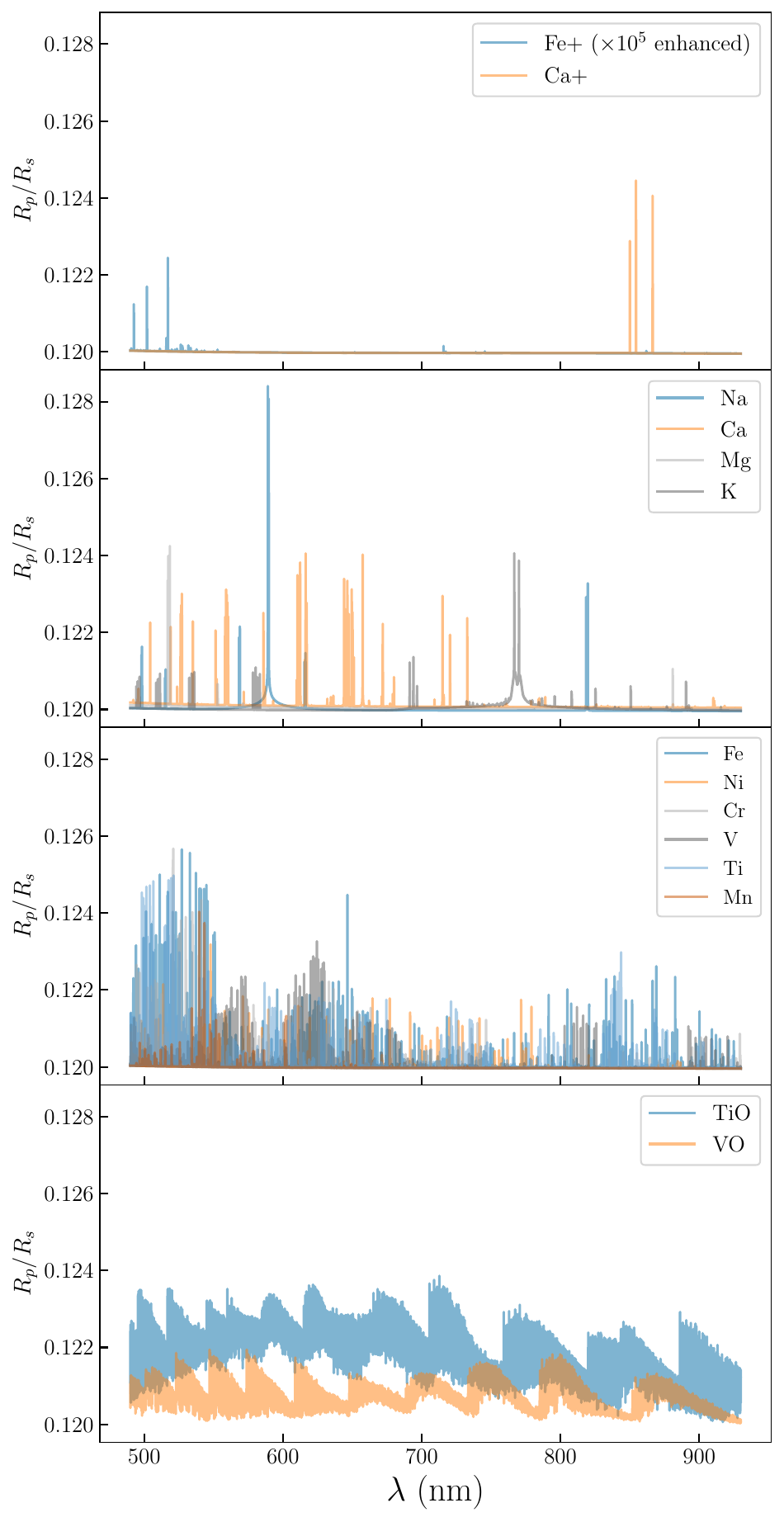}
    \caption{Template spectra of 14 species generated with {\tt{petitRADTRANS}}, assuming $T=2250$\,K and chemical equilibrium. Starting from the top, first and second panels are respectively grouping ionized metals and alkali metals, which are species with very few absorption lines. In contrast, third and fourth panels respectively display metal atoms and molecules, whose chemical structure create dense line forests and absorption bands. Fe+ line depth is highly enhanced since its abundance is still low at the equilibrium temperature of the planet.}
    \label{fig:templates_prad}
\end{figure}

\subsection{Cross-correlation for high-resolution spectroscopy}\label{subsec:cross_correlation}
CCFs provide a simple framework to increase the S/N by combining thousands of absorption lines that are individually hidden in the noise. CCFs allow one to detect species that cannot be detected from a line by line inspection \citep{2010Snellen, 2019Brogi}. We compute the CCF following \citet{2023Pelletier}: 
\begin{equation}
    \mathrm{CCF}(v,t) = \sum^N_{i=1} \left(D(i,t)-1\right)\times \left(T(i-v,t)-1\right) \,/\,\sigma_F(i,t)^2
\end{equation}
with $D$ the post-processed and normalized data, $T$ the template, $F$ the original photon count from the detector, $i$ the spectral bins, $v$ the velocity shift and $t$ the time. Each bin is weighted by the estimation of the relative error $ \sigma_F(i,t) = \sqrt{V(i,t)} / F(i,t) $, with $V(i,t)$ the individual pixel variance of the photon count provided by the MAROON-X pipeline. Therefore, spectral bins with lower relative uncertainties on their photon count contribute more to the final CCF, while noisy bins of each spectral order contribute less. This allows to naturally take into account the blaze structure of the MAROON-X Echelle spectrograph, leading to an increase of S/N.

We generate templates using {\tt{petitRADTRANS}}, a Python package designed to perform radiative transfer calculations for exoplanets \citep{2019Molliere}. {\tt{petitRADTRANS}} is initialized with an isothermal $P$-$T$ profile consisting of 200 layers ranging from $10^{-10}$ to 100\,bar, and set at the equilibrium temperature of KELT-20b. The mass fractions are computed with the {\tt{easyCHEM}} package \citep{2025Lei}. {\tt{easyCHEM}} assumes chemical equilibrium for all pressures, and takes into account thermal dissociation of molecules, equilibrium condensation (without rainout) and ionisation. We compute each template by considering only the opacity of the target species and the opacities contributing to the continuum. The continuum opacities include the collision-induced absorptions from H$_2-$H$_2$ \citep{2001Borysow}, H$_2$-He \citep{1988Borysow}, and H$^-$ \citep{2008Gray}, and Rayleigh scattering from H$_2$ \citep{1962Dalgarno} and He \citep{1965Chan}. Spectra are generated at $R = 250\,000$ from 480\,nm to 930\,nm, the continuum is then subtracted, and finally results are interpolated into the wavelength grid of MAROON-X data. We also broaden all templates by a Gaussian kernel of Full Width Half Maximum $\mathrm{FWHM= 3.53}$\,km\,s$^{-1}$ to match the spectral broadening of MAROON-X \citep{2020Seifahrt}. For the VO template, we take the new HyVO opacity list \citep{2024Bowesman} instead of VOMYT \citep{2016McKemmish}. This has already proven effective for the detection of VO in similar datasets \citep{2025Simonnin}. We use the \citet{2019McKemmish} opacity list for TiO, Sharp and Burrows opacities for Na and K \citep{2007Sharp}. All other species opacities rely on Kurucz database \citep{1995Kurucz}. The different templates for each species are shown in Fig.~\ref{fig:templates_prad}.

\subsection{Correction of the Rossiter-McLaughlin effect} \label{subsec:Rossiter_effect}

The RM effect \citep{1924Rossiter,1924McLaughlin} is a spectroscopic signature left by a body that is transiting in front of a rotating star. This effect alters the stellar line profile as a function of time, and is depending on both the geometry of the system and the physical parameters of the star. We use the Python package {\tt{StarRotator}} \footnote{Hoeijmakers, J., Seidel, J., Thorsbro, B., Lam, M., Prinoth, B. 2024, GitHub : \url{https://github.com/Hoeijmakers/StarRotator}, DOI : \url{https://doi.org/10.5281/zenodo.13789136}} in order to correct the RM effect \citep{2024Lam, 2024Prinoth}. {\tt{StarRotator}} uses stellar models in order to compute the spectrum of the star for each rotating parcel of the surface. We use stellar models from pySME \citep{2023Wehrhahn}, a Python package designed to accurately compute high-resolution stellar spectra from spectral line lists. We recover the line list from 400\,nm to 1\,$\mu$m using the VALD database \citep{2015Ryabchikova}, and assume a stellar thermal structure generated by the ATLAS12 code \citep{1970Kurucz}. We follow a procedure similar to the one used in \citet{2024Damasceno}, and simulate the spectra of the transit of KELT-20b for all orbital phases of the data.

By visual inspection, we find that this procedure results in corrections of the RM effect to noise level for all species, except Na, Fe+, and Mg. For these three cases,  substantial above-noise RM effect is still present. Thus, we build a RM mask of the species in the CCF space instead of the spectra space, by cross-correlating the {\tt{StarRotator}} residual with the planet species template. Then, we fit the depth of the data Doppler shadow, and scale the RM mask to this level. Finally, we subtract the scaled RM mask and the data in the CCF space. Fig.~\ref{fig:RM_masks} illustrates these steps. We make sure that the procedure is not over-correcting the RM effect to a notable level. We report no significant difference for the detection maps computed using the RM-corrected CCF or the RM-masked CCF, except an increase in S/N.

\section{Results and discussion} \label{sec:results}
\subsection{Detection of chemical species using cross-correlation} 

\subsubsection{Detection of species in KELT-20b}\label{subsubsec:CCF_results}

We integrate the CCF value as a function of the orbital phase, for different hypothetical trajectories of the planet. We build the so-called $K_p-v_\mathrm{sys}$ maps for each species by integrating the CCF over circular orbits:
\begin{equation}
    v_p(\phi) = K_p \sin(2\pi\phi) + v_\mathrm{sys} \label{eq:v_planet}
\end{equation}
with $v_p(\phi)$ the velocity of the planet, $\phi$ the orbital phase, $K_p$ the orbital velocity, and $v_\mathrm{sys}$ the systemic radial velocity, in the reference frame of the star. We choose species following their high detectability when performing optical transmission spectroscopy. We rely on the work of \citet{2022Kesseli, 2024Petz}, where likelihoods of detecting chemical species on ultra-hot Jupiters were computed. For a typical ultra-hot Jupiter observed at optical wavelengths, three families of major absorbers can be identified: The first series of transition metals (Al, Sc, Ti, V, Cr, Mn, Fe, Co, Ni), their associated ions (Sc+, Ti+, V+, Cr+, Fe+, Co+), alkali metals (Na, K), alkaline earth metals (Ca, Mg) and their associated ions (Ca+), and the two oxides TiO and VO.

\begin{figure*}
    \centering
    \includegraphics[trim={1cm 0.5cm 2cm 2cm},clip, width=0.9\linewidth]{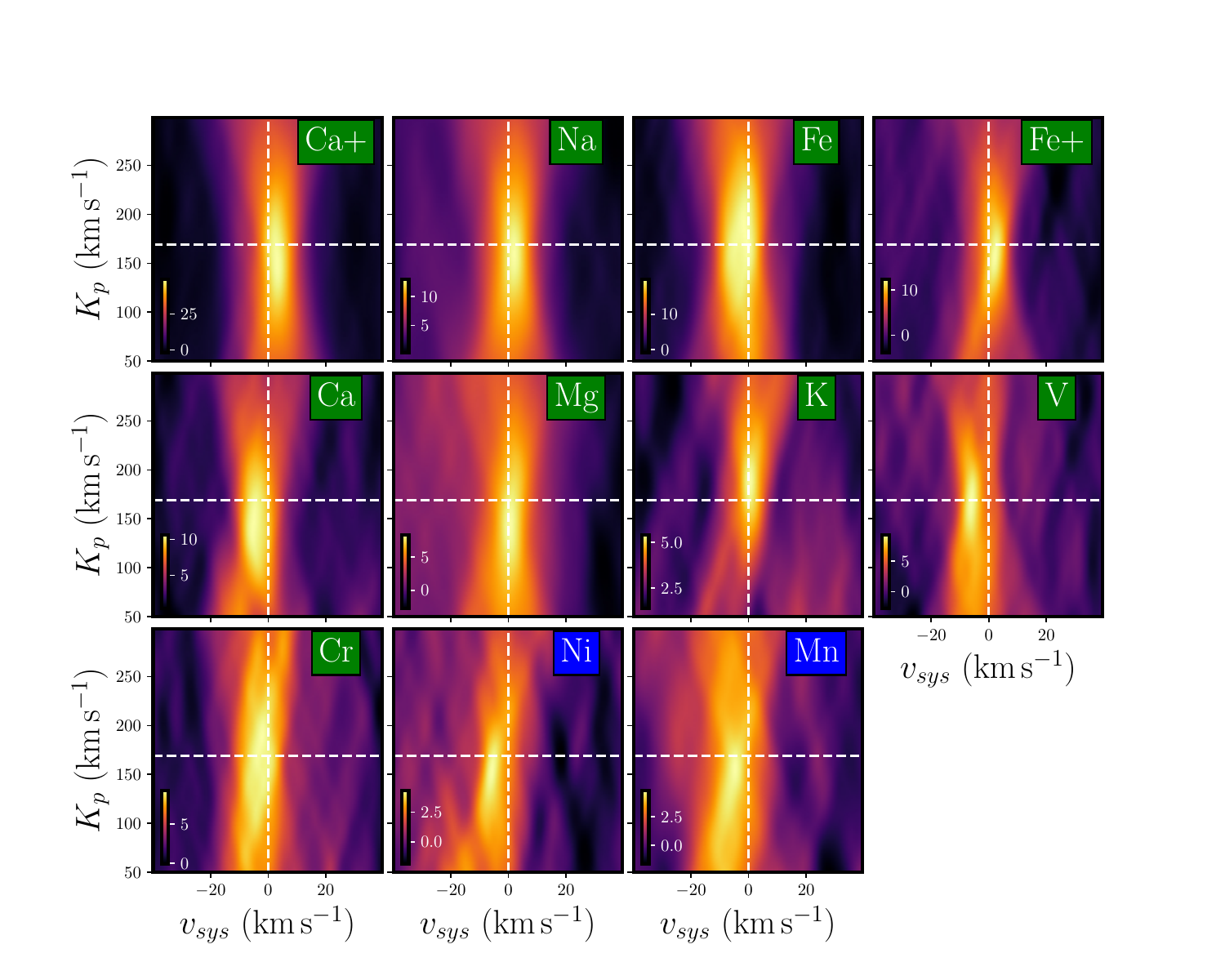}
    \caption{$K_p-v_\mathrm{sys}$ map for the nine chemical species detected at more than $5\sigma$ (in green), and the two tentative detections (in blue). White lines intersect at the expected position of the planetary signal, if the atmosphere was not moving. All maps are normalised in $\sigma$, using the standard deviation of points chosen from a sampling method such that correlated noise is minimized (App.~\ref{App:Correlations_Kp_vsys}). Finally, the colour bar in the bottom left corner is the estimated number of $\sigma$.}
    \label{fig:detection_maps}
\end{figure*}

We report the detections of Ca+, Na, Fe, Fe+, Ca, Mg, K, V, and Cr, as shown in Fig.~\ref{fig:detection_maps}. We also tentatively detect Ni and Mn. However, we do not detect VO, TiO, Ti, Ti+, V+, Cr+, Co, Al, Sc, and Sc+  (Fig.~\ref{fig:undetection_maps}). All $K_p-v_\mathrm{sys}$ maps are normalised into an equivalent "$\sigma$", which is computed as the standard deviation of a part of the map that is far from the expected signal. We choose a region delimited between $v_\mathrm{sys} =  -200$\,km\,s$^{-1}$ and $v_\mathrm{sys} =  -100$\,km\,s$^{-1}$, and between $K_p=50$\,km\,s$^{-1}$ and $K_p=300$\,km\,s$^{-1}$, where noise is dominating. Despite being traditionally called $\sigma$, it is important to keep in mind that estimating the noise in $K_p-v_\mathrm{sys}$ maps is a challenge. The two main issues when estimating $\sigma$ are that neighbour points in the maps are highly correlated \citep{2022Prinoth}, and that aliasing structures can artificially increase the noise level \citep{2023Borsato}. Therefore, in order to provide a more accurate value of $\sigma$, we do not compute the standard deviation of the full region far from the signal. Instead, we sample a specific set of points that are not correlated with each other, following the procedure of \citet{2020bHoeijmakers, 2022Prinoth}. We estimate the sampling step for $v_\mathrm{sys}$ by considering correlations created by line widths of the templates. Since $\mathrm{FWHM}_{MX}=  3.62$\,km\,s$^{-1}$ is the minimum instrumental width, we choose $\Delta v_\mathrm{sys}=7.5$\,km\,s$^{-1}$. For the sampling in the $K_p$ direction, we evaluate the minimum change of $K_p$ that would lead to a fraction $f=0.8$ of orbital phases to be interpolated onto different CCFs pixels, and find $\Delta K_p=15 $\,km\,s$^{-1}$. We choose $f=0.8$ since it is a good compromise between reduced correlations and a high number of points to accurately evaluate the standard deviation. Detailed computations of the sampling steps $\Delta K_p$ and $\Delta v_\mathrm{sys}$, a visualisation of the normalization region, and comparisons with the other methods can be found in App.~\ref{App:Correlations_Kp_vsys}. We stress that this method can lower the final S/N values by a few, compared to using a continuous, but small, normalization region (Fig.~\ref{fig:sampling_comparison}). However, we believe it to be a more accurate characterisation of the noise level.

Non-detections do not necessarily imply that species are not present inside the atmosphere of KELT-20b, inaccuracies of opacity lists or low abundances can be responsible for non-detections. For instance, inaccuracies of line lists are well-known for optical absorbers such as TiO or VO that possess large absorption bands \citep{2015Hoeijmakers, 2022deRegt}.

\subsubsection{Discussion regarding the chemical composition of KELT-20b} \label{subsubsec:discussion_chemical}

Previous studies have reported a large chemical inventory inside the atmosphere of KELT-20b using both transmission and emission high-resolution spectroscopy. Detections of H, Ca+, Na, Fe+ \citep{2019Casasayas-Barris}, Fe \citep{2020Hoeijmakers, 2020Nugroho, 2020Stangret}, Si \citep{2022Cont}, H$_2$O, CO \citep{2022Fu}, Cr, and Ca \citep{2023Gandhi} have been confirmed, while Ni \citep{2023Kasper, 2024Petz}, N \citep{2025Behr}, Mg, and Cr+ \citep{2020Hoeijmakers} were tentatively discovered. Therefore, this work adds V, Mg, and K to the list of detected species, as well as Mn to the list of tentative detections.

All detected species are either metal atoms, alkali metals or molecules that are known to be major optical absorbers in ultra-hot Jupiters. All of them have already been previously detected inside other ultra-hot Jupiters in previous studies (for example in the chemical inventory of WASP-189b \citep{2023Prinoth} or the detection of VO in TOI-1518b \citep{2025Simonnin} ). KELT-20b has a well-known temperature inversion on its dayside, detected from dayside observations of iron emission lines \citep{2022Yan}. However, we did not detect TiO and VO, in accordance with previous studies \citep{2020Nugroho, 2023Johnson}, which are expected to be the two main molecules responsible for thermal inversions in ultra-hot Jupiters. 

The non-detection of Ti, TiO, and Ti+ might be due to a partial depletion of Ti in the atmosphere of KELT-20b as has been reported for other ultra-hot Jupiters, e.g. in WASP-189b \citep{2023Prinoth}. More recently, the high S/N provided by the 4-UT mode of the spectrograph ESPRESSO allowed to detect Ti in the transmission observation of WASP-121b \citep{2025Prinoth}. This revealed that the previous non-detections of Ti \citep{2020Hoeijmakers, 2024Hoeijmakers} were due to a severe depletion of this element. This was also confirmed by JWST dayside observations of WASP-121b, which found that Ti was depleted by an order of magnitude compared to other refractories \citep{2026Pelletier}. At the ultra-hot Jupiter population level, higher depletion rates of Ti seem to be correlated with lower equilibrium temperatures \citep{2026Prinoth}. Further transit observations of KELT-20b may be performed in order to increase the significance of the non-detections of TiO and VO. Nevertheless, these non-detections might also be caused by inaccuracies of the line lists \citep{2015Hoeijmakers, 2022deRegt}.

\subsection{Dynamical analysis of detected species in KELT-20b } \label{subsec:Fe_components}

\subsubsection{Blueshifted detections as an indication of strong winds}

\begin{figure*}
    \centering
    \includegraphics[width=0.9\linewidth]{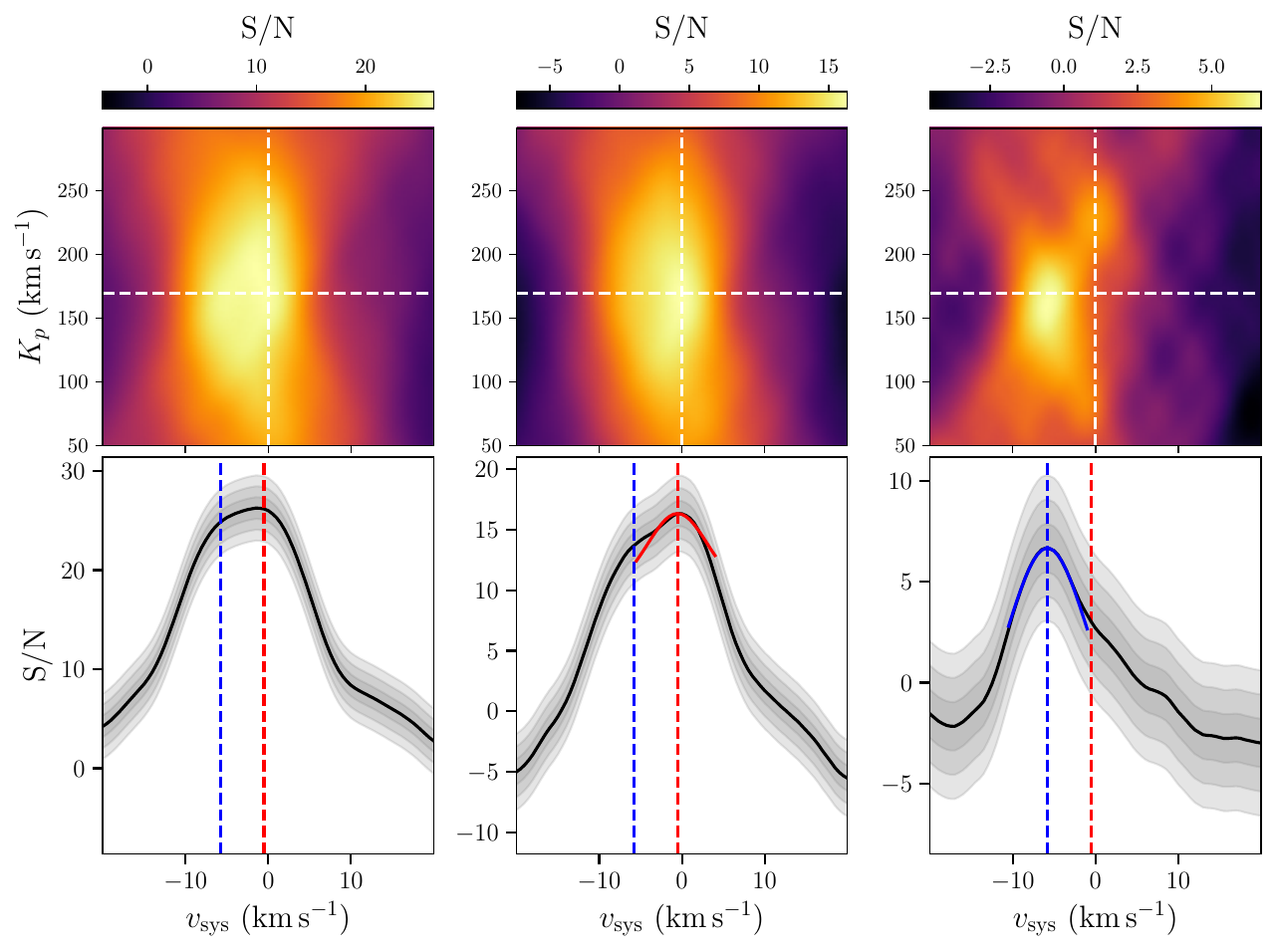}
    \caption{Detection of the two components of Fe after masking spectral lines by their respective strengths in the template. Left panels are computed using the full template, while middle and right panels isolate respectively the strong and weak spectral lines. Significant negative correlation structures in the middle panel correspond to residuals of RM effect. \textit{Top:} $K_p - v_\mathrm{sys}$ maps of Fe. White lines indicate the expected position of the signal for a steady atmosphere. The colourbars at the top represent the estimated S/N. \textit{Bottom:} CCF of Fe averaged in time for the entire transit, assuming the trajectory obtained for maximum detection. The CCFs are enveloped by the 1,2,3$\sigma$ regions. Best Gaussian fits of the maxima are shown as blue (left) and red (right) solid curves. Both estimated $v_\mathrm{sys}$ are shown as vertical dashed lines, and reported in all plots to guide the eye.}
    \label{fig:Line_strength_Fe}
\end{figure*}

We first study any deviation of the species detected by cross-correlation, compared to the expected velocity of the planet. Table~\ref{tab:Kp_vsys_max_detection} compiles the $ K_p$ and $v_\mathrm{sys}$ of maximum detection for the 10 species detected. There are significant velocity deviations of many species compared to the rest frame of the planet. We attribute this to the effect of\,km\,s$^{-1}$ winds that sweep the planet, in addition to the planetary rotation. Both redshifted and blueshifted signatures are detected among the species.

We estimate the value and uncertainty of $v_\mathrm{sys}$ and $K_p$ for each species using a Monte-Carlo bootstrap method, as described in \citet{2026Borsato}. We randomly generate an entire dataset with artificial pixel values. We make sure that the pixel count is much higher than the detector readout noise for each spectral bin of each exposure. Following \citet{2020Seifahrt}, the readout and dark current contribution is less than 2 ADU for each pixel of both detectors, which is much smaller than the lowest count in the dataset of about 1000 ADU outside the masked deepest telluric lines. This indicates that the dominating source of noise is the photon noise. Then, we draw individual new pixel value following a Gaussian distribution with average the pixel count, and with standard deviation the pixel standard deviation provided by the MAROON-X pipeline. The Gaussian distribution is a valid approximation of the Poisson distribution followed by the photons since every spectral bin count is $\gg 100$. Then, we apply the same data reduction pipeline as described previously, and determine the $v_\mathrm{sys}$ and $K_p$ where the maximum of detection is achieved. Finally, we repeat the process a large number of times, and the measured value and uncertainty on the quantity is set as the average and the standard deviation of the series of measurements. We conduct a convergence test using $N_\mathrm{it}=1000$ iterations of the bootstrap method on the Na detection. We find that the method converges rapidly after about 100 iterations, (Fig.~\ref{fig:bootstrap}). Therefore, we use $N_\mathrm{it}=200$ for the rest of the species, which is a compromise between accuracy and reasonable computation time.

We stress that the uncertainty provided by the bootstrap method only covers the uncertainty from photon noise, and therefore does not take into account the error due to potential inaccuracies in cross-correlation templates, especially regarding the spectral line positions. In addition, we implicitly make the assumption that we do measure the wind speed through $v_\mathrm{sys}$. Additional effects that could bias the wind speed estimation are discussed in Sect.~\ref{subsec:alternative_possibilties} .

For most species, $K_p$ is lower than the expected $K_p = 2\pi a/P = 169.7\pm7.0$\,km\,s$^{-1}$. This points at additional blueshifts of the species as a function of time, similarly to \citet{2020Ehrenreich}. We verified that the variations of $K_p$ between species had no major incidence on the fitted velocity, and therefore could not explain the range of velocity measured between species. The values of the fit and the uncertainties are reported in Table~\ref{tab:Kp_vsys_max_detection}. We highlight that species with higher S/N are not necessarily the ones with lower uncertainties on their velocities. Indeed, a plateau-shaped CCF instead of peaked CCF can lead to higher uncertainties on the velocity. We report a consequent spread in $v_\mathrm{sys}$, with values ranging from $3.05\pm0.21$\,km\,s$^{-1}$ to $-5.81\pm0.46$\,km\,s$^{-1}$.

This measured spread in $v_\mathrm{sys}$ hints at a varying wind speeds at the limb of the planet. For instance, the average $v_\mathrm{sys}$ is positive for alkali metals and ions, while negative for alkaline earth and metal atoms. Given the high S/N of our detections, we propose to further analyse individual detections, with the goal of measuring the different components at the level of single species.

\subsubsection{Double detections of Fe and Cr}

For the case of Fe, the $K_p-v_\mathrm{sys}$ detection map seems to show a singular structure compared to other species. Indeed, Fig.~\ref{fig:detection_maps} shows that its $K_p-v_\mathrm{sys}$ map comprises two clear separate detection regions of substantially different Doppler shift. Hints at two components for Fe in KELT-20b have already been reported in \citet{2020Nugroho}, after analysis of the peculiar shape of the $K_p-v_\mathrm{sys}$ map. Further transit observations from \citet{2021Rainer} have shown a tentative detection of a double component that could be time-dependant. 

In order to separate the two components, we computed the CCF of Fe using a template that partially mask selected lines, following the idea developed in \citet{2012Miller} and \citet{2024Kesseli}. In fact, this idea has been developed even before by the stellar community in order to retrieve information about the vertical structure of stellar photospheres, e.g. the case of stellar granulation \citep{1981Dravins,2000Asplund}.The filtering is performed by masking all values of the template that are higher than a given threshold. We also make sure to mask the wings of all spectral lines above the threshold, by slightly increasing the mask size close to each edge. This is necessary to attenuate the contamination due to the line spread of the instrument. Fig.~\ref{fig:Line_strength_Fe} highlights the shape of the detection map when isolating either strong or weak spectral lines in the wavelength range. Two separate detections appear with a significance of $3\sigma$ : the strongest lines lead to a detection at $v_\mathrm{sys} = -0.63\pm0.60$\,km\,s$^{-1}$ while the CCF from weak lines peaks at $v_\mathrm{sys} = -5.81\pm0.46$\,km\,s$^{-1}$.  The weak line detection value of $v_\mathrm{sys}$  is compatible with the velocity offset found in \citet{2026Seidel}, using the same dataset. As shown in the bottom left panel of Fig.~\ref{fig:Line_strength_Fe}, we recover a CCF of Fe that displays a plateau at maximal detection. We verified that the \citet{2026Seidel} $K_p - v_\mathrm{sys}$ map is compatible with ours, showing a similarly large plateau. However, the $1\sigma$ variations within that plateau are different, likely due to differences in the reduction pipeline such as the correction of the RM effect. The same behaviour has been observed for Fe in WASP-76b \citep{2024Kesseli}, which is an ultra-hot Jupiter that is similar to KELT-20b, and for individual Ca+ lines in HAT-P-70b \citep{2025Langeveld}, which is slightly hotter than KELT-20b. This shows that, when $K_p - v_\mathrm{sys}$ maps are not sufficiently peaked, a Gaussian fit can lead to large variations of the measured position of the maxima. In such a case, either a more detailed effort to separate potential components is needed (as in this work) or, when comparing data from multiple planets, an homogeneous reduction is needed (as in \citet{2026Seidel}).

\renewcommand{\arraystretch}{1.5} 
\begin{table}
\caption{Values of $K_p$, $v_\mathrm{sys}$, S/N, and probed pressure for the maximum of detection of nine species.}
\centering
\begin{tabular}{l c c c c}
\hline
\hline
Species   & $K_p$ (km\,s$^{-1}$) & $v_\mathrm{sys}$ (km\,s$^{-1}$) & S/N & $\log{P({\mathrm{bar}})}$ \\
\hline
Ca+ & $151.2\pm4.7$ & 3.05 $\pm 0.21$ & 49.0  & ... \tablefootmark{a} \\
Na & $157.8\pm2.3$ & 1.95 $\pm 0.20$& 13.0 & ... \tablefootmark{a}\\
Fe+ & $157.2\pm4.1$ & 2.17 $\pm 0.26$& 12.3 & ... \tablefootmark{a}\\
Ca &  $153\pm18$ & -4.07 $\pm 0.94$& 10.6 & -3.5 $\pm0.2$\\
Mg & $145.2\pm6.9$ & 0.61 $\pm 0.37$& 8.3  & -4.7 $\pm0.3$ \\
K &  $187\pm11$ & 0.60 $\pm 0.43$& 5.4  & ... \tnote{$^a$}\\
V &  $167.4\pm8.6$& -5.80 $\pm 0.54$& 9.2  & -3.1 $\pm0.2$ \\
\hline
Fe strong  & $165\pm11$ & -0.63 $\pm0.60$& 16.3 & -4.2 $\pm0.5$\\
Fe weak  & $159.9\pm7.0$ & -5.81 $\pm0.46$ & 6.0 & -3.2 $\pm0.2$ \\
Cr strong  & $158\pm38$  & -2.3 $\pm 2.8$ & 5.1 & -3.8 $\pm0.3$\\
Cr weak & $172\pm27$ & -4.76 $\pm1.91$ & 4.0 & -3.1 $\pm0.1$\\
\hline
Ni & $155\pm 11$ & -5.37 $\pm 0.81$& 4.3 & ...\tablefootmark{b} \\
Mn & $151\pm22$ & -5.2 $\pm1.9$ & 4.9 & ...\tablefootmark{b} \\
\hline
Reference & 169.7 $\pm7.0$ \tablefootmark{c}  & 0.00 $\pm 0.70$ \tablefootmark{c}  & ... & ... \\
\hline
\end{tabular}
\tablefoot{
\tablefoottext{a}{We expect these species to probe pressures lower than $10^{-5}$\,bar, which will not be considered in the further parts of this work.}
\tablefoottext{b}{Tentative detections will not be considered in the next parts of this work.}
\tablefoottext{c}{The uncertainty on the expected $K_p$ and the radial velocity of the star are not propagated to the detected values, since it would be a systematic offset.}}

\label{tab:Kp_vsys_max_detection}
\end{table}
We also show in the bottom panel of Fig.~\ref{fig:Line_strength_Fe} the corresponding CCF in the reference frame where the $K_p$ of maximum detection is achieved, to make sure that our method was not overestimating the S/N when building $K_p-v_\mathrm{sys}$ maps. Indeed, the noise level estimated directly from the CCF also indicates a significant detection of the two components. Finally, we further verify that the transition from the high-velocity to the low-velocity mode do not depend on the line depth threshold (left panel of Fig.~\ref{fig:all_cut_param_Fe_Cr_Ca}). We expect a similar behaviour for any other species that possess a large diversity of spectral line depths, within the spectral range of MAROON-X. Hereafter, line depth diversity refers to chemical species with opacities characterized by a substantial number of both strong and weak lines. Following Fig.~\ref{fig:templates_prad}, transition metals are the only chemical species considered in this work that have opacity lists with such a property. Thus, we report a similar behaviour for Cr, even though the S/N is smaller for this species (middle panel of Fig.~\ref{fig:all_cut_param_Fe_Cr_Ca}). We could not find any significant variations for V, which is likely due to a lack of S/N. Finally, we verified that species that exhibit no particular spectral line depth diversity were showing stable Doppler shift, for instance Ca on the right panel of Fig.~\ref{fig:all_cut_param_Fe_Cr_Ca}

\subsection{Resolving KELT-20b pressure layers dynamically}\label{subsec:velocity_profile}

\subsubsection{Contribution functions methodology}\label{subsubsec:contrib_functions}

The detection of a large spread of Doppler shifts recovered from the $K_p-v_\mathrm{sys}$ maps imply that chemical species probe different parts of the atmosphere. Particularly, the range of line strengths between species mean that they should probe different pressure levels. This should gives us access to the vertical wind profile of KELT-20b, similarly to \citet{2025Seidel}. We update their approach to quantify the pressure level probed by each species with contribution functions. The main idea of a contribution function is to perform a radiative transfer simulation of an atmosphere, and selectively modify a physical characteristic of the pressure layer that should be probed. Then, this modified simulation is compared to a reference case, where no alteration of the profile has been done. Finding a significant difference between the two simulations implies that the altered layer is highly contributing to the final template \citep{2019Molliere}. We usually set the species volume mixing ratio of the layer to zero to decorrelate the considered layer from the rest. Whereas this method estimates the layers where the photons are absorbed, we are interested in the layers that most contribute to the measured Doppler shift. For example, continuum opacities contribute strongly to the absorption, but do not contribute to the measured Doppler shift (App.~\ref{App:Contrib_functions}).

We first introduce a variation of the previous method, that consists of Doppler shifting the opacity at the layer we would like to probe. This method takes better care of the continuum since all opacities are still present for each computation, as presented in App.~\ref{App:Contrib_functions}. However, it might not be adapted to the cross-correlation step that is performed in the data analysis. Indeed, we actually would like to retrieve an information that is intrinsically different from what these contribution functions can compute. We would like to retrieve the pressure layer that contributes most to the position of the maximum of the CCF. 

We design a new method that allows to estimate this particular pressure layer for any species. We will refer to this new method as the velocity-pressure calibration function. We inject a monotonic velocity profile in a 1D atmosphere model, in order to unambiguously map each pressure to a certain Doppler shift. We modified the {\tt{petitRADTRANS}} package \citep{2019Molliere} to Doppler shift opacities at each pressure layer for a given velocity profile. We use a profile that is linearly increasing between -50 and 0\,km\,s$^{-1}$, as a function of the logarithm of the pressure. The sole purpose of this profile is to generate a calibration curve that allows us to discriminate between pressure layers later. Our method is only based on forward modelling, and does not involve data. Thus, the profile can be arbitrary in regards to previously measured velocities in the planet. Then, we generate the spectrum and cross-correlate it with the template used in this work, i.e. the zero velocity profile spectrum. The velocity of the peak of correlation is measured, and then mapped to the related pressure using the injected velocity profile. The advantage of this method is that it does not contain unphysical gradients of density or velocity, and uses a smooth wind profile. The method is very close to the data analysis performed on high-resolution spectroscopy since we evaluate the pressure through the position of the maximum of the simulated CCF. We verified that we obtained similar results using a decreasing instead of increasing velocity calibration profile, or a shifted profile (App.~\ref{App:Contrib_functions}).

\begin{figure}
    \centering
    \includegraphics[width=\linewidth]{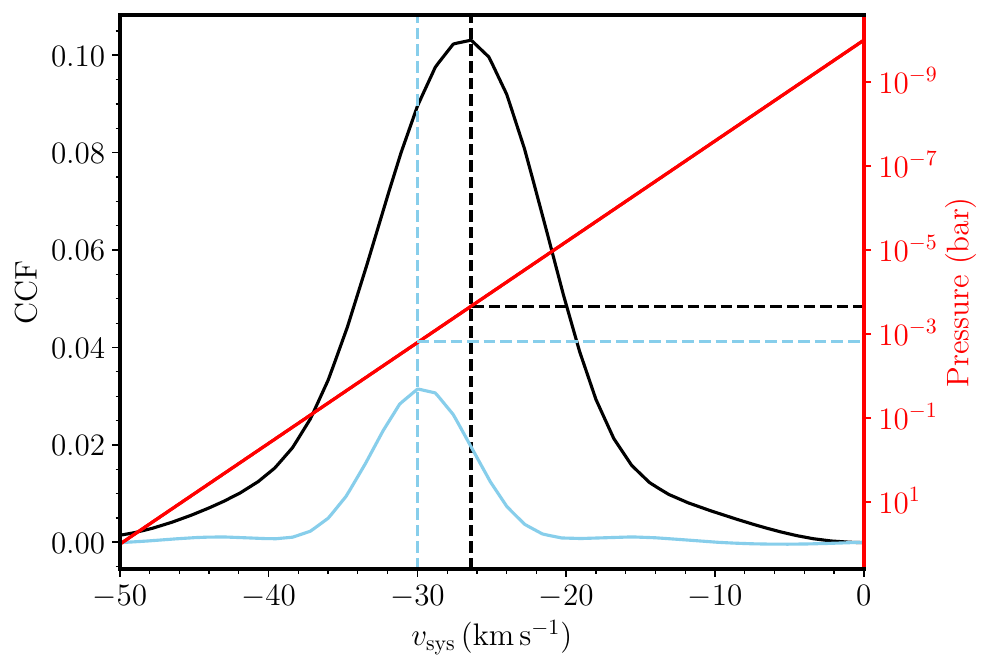}
    \caption{Example of velocity-pressure calibration function. The simulated CCF of V is shown for two isothermal pressure-temperature profiles at $T=2500$\,K (black) and $T= 4000$\,K (blue). We additionally show the calibration velocity profile (red line) injected into the {\tt{petitRADTRANS}} model. This velocity profile is arbitrary and only aimed at calibrating the method. We verify that the choice of the profile does not affect the result.}
    \label{fig:contribution_func}
\end{figure}

Fig.~\ref{fig:contribution_func} shows the result for V assuming chemical equilibrium, and an isothermal profile at $T=2000$\,K and  $T=4000$\,K. Cross-correlation is performed with a temperature-independent template, which was previously used for the data analysis. The simulated CCF is $\approx10$\,km\,s$^{-1}$ wide, showing that the lines probe a wide range of pressures. However, we are interested in the peak of the CCF, which is shifted by a velocity value that corresponds to a specific pressure layer in the atmosphere. We can estimate the pressure at which the wind speed is measured for this particular species by comparing the position of the maximum of the CCF with the velocity curve. Using the calibration velocity curve, the velocity offset translates in this case to pressure layers at $P\approx10^{-3}$\,bar. 

\begin{figure}
    \centering
    \includegraphics[width=0.9\linewidth]{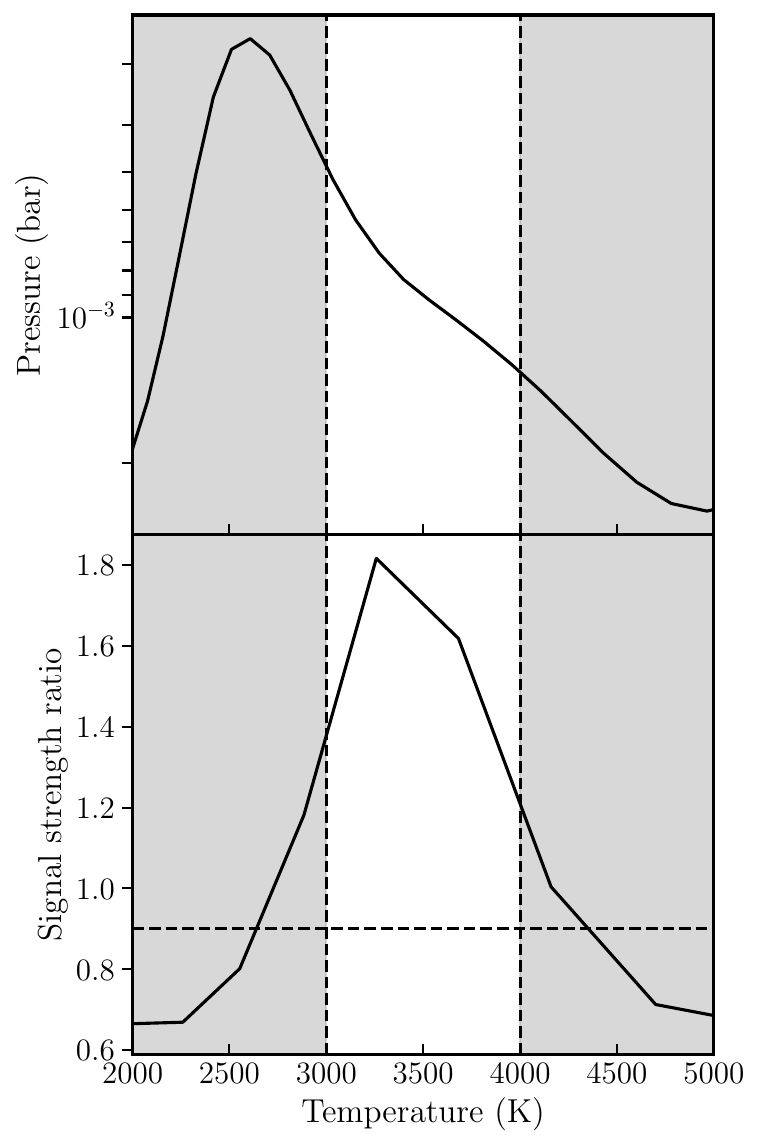}
    \caption{Estimation of the pressure probed by V. Top panel shows the pressure derived from the velocity-pressure calibration function for different temperatures of the isothermal profile. The range of probed pressure estimated in the rest of this work is the one reached inside the white area delimited by the two vertical dashed lines}, based on the retried temperatures from \citet{2023Gandhi}. Bottom panel displays the signal strength of V normalized to the one of the data, for injections at different temperatures.
    \label{fig:P_and_SNR_variations_with_T}
\end{figure}

The uncertainty on the retrieved pressure is mainly driven by the assumed $P$-$T$ profile. Increasing the temperature has major impacts on both the equilibrium mass fractions and the depth of the spectral lines. Therefore, we run the calculations for a set of 10 isothermal profiles with $T=$2000--5000\,K.  This allows to cover a reasonable set of pressures and temperatures that are likely probed by any species. Fig.~\ref{fig:P_and_SNR_variations_with_T} shows an example of the variation of the peak pressure of the contribution function as a function of temperature. The pressure probed varies over one order of magnitude, therefore the uncertainty is a priori large for this species. At first, the pressure is decreasing with temperature, because of spectral lines of V getting stronger. However, close to 2700\,K, the pressure starts to increase again. This phenomenon is directly caused by thermal ionization in the upper layers of the atmosphere. The metal is easily ionized at lower pressures, and therefore the main contribution is confined to deeper layers of the atmosphere as all the upper layers get optically thin.

We can further narrow the pressure layer likely probed by our data using additional constraints. First of all, we reduce the temperature range by using the transmission $P$-$T$ profile derived by \citet{2023Gandhi} for KELT-20b.  This work showed that the temperature likely probed by all species are between 3000\,K and 4000\,K at $2\sigma$ confidence. In order to assess the compatibility between our data and the $P$-$T$ profile from \citet{2023Gandhi}, we inject model spectra inside the data to make sure that predicted S/N ratios in this temperature range are compatible with our data. We generate a set of ten spectra with {\tt{petitRADTRANS}}, each one using an isothermal $P$-$T$ profile with temperatures ranging from 2000\,K to 5000\,K. We consider simultaneously Na, Ca+, K, Mg, Fe, V, Ca, Cr, Fe+, Ni, VO, TiO at chemical equilibrium, as well as H$_2$-H$_2$, H$_2$-He, and H$^-$ continuum opacities. We assumed proto-solar abundances for all elements \citep{2020Lodders} since the star metallicity has been measured at [Fe/H]$=-0.02 \pm 0.07$\,dex \citep{2018Talens}, and is thus compatible with [Fe/H]=0\,dex. For each spectrum, we inject the result inside the data at $v_\mathrm{sys} = -100$\,km\,s$^{-1}$ and $K_p = 170 $\,km\,s$^{-1}$, and conduct the same cross-correlation process as the one described previously. We measure the strength of the injected signal compared to the one of the data. The injected part of the CCF is less broadened than the data since we did not consider any velocity profile inside the injected spectra. Thus, to provide a fair comparison between the injection and the data, we measure the ratio of the areas covered by the detections peaks and the injections peaks, instead of the ratio of the maximum CCF values. We also evaluate a first version of the velocity profile and use it to produce a new model, broadened by the winds, that we inject in the data. We found that using either the ratio of areas of the non-broadened injections, or the ratio of the intensity peak of the broadened injections were providing similar results. Therefore, we choose to use to broadened injections in this work.

Fig.~\ref{fig:P_and_SNR_variations_with_T} shows the detection significance ratio of V as a function of the temperature of the isothermal profile. By assuming a hot, isothermal, cloudless profile, we emphasize that the S/N obtained by this injection is likely close to the most favourable case we could get when observing an exoplanet. In reality, we might have a higher continuum due to clouds, regions of lower temperature, a presence of the considered species in only a fraction of the terminator or a higher velocity broadening. All these caveats would decrease the strength of the signal. The only case that could result in a lower S/N in the data compared to the injection would be lower elemental abundances. Since [Fe/H]$=-0.02 \pm 0.07$\,dex for the host star KELT-20 \citep{2018Talens}, the uncertainty is the order of 10\% for the stellar abundances. We assume that planetary abundances are equal to stellar abundances, ignoring any depletion or trapping effect \citep{2013Parmentier}. Considering this hypothesis, we estimate the most optimistic S/N we could get for the detections. We conclude that Fe, V, Cr, Mg, and Ca are compatible with the S/N observed inside the data for the temperature range of 3000\,K to 4000\,K derived in \citet{2023Gandhi}. However, the alkali Na and K, and the ions Ca+ and Fe+ are not compatible with the injections. We therefore remove them from the analysis. In fact, we expect these species to probe parts of the unbounded, escaping atmosphere, which is not the subject of this study \citep{2015Ehrenreich,2020Wyttenbach,2025Seidel, 2026Wang}. These higher parts of the atmosphere are regions where the physics of low pressures / high temperatures is reached, and the gas is escaping at non-local thermodynamic equilibrium. Additionally, the model presented here does not take into account opacity variations above 4000\,K and out-of-equilibrium chemistry. A similar issue was already reported in \citet{2022Zhang}, who showed that Fe+ and H$\alpha$ spectral lines intensities were not correlated with their number of atmospheric scale heights. We therefore discard these species for the rest of the paper, and focus on the deeper atmospheric pressures.

\subsubsection{KELT-20b wind profile}\label{sec:KELT_wind_profile}

We apply the methodology presented in the previous section to Fe, V, Cr, Mg, and Ca. The result is presented in Fig.\ref{fig:winds_pressures}, and all estimated probed pressures are compiled in Table~\ref{tab:Kp_vsys_max_detection}. The trend that we already intuited with Fe and Cr is confirmed with other species: the wind speed is decreasing with altitude, increasing with pressure. The wind speed goes from $\approx 0$\,km\,s$^{-1}$ at $5\times10^{-5}$\,bar, to $\approx 6$\,km\,s$^{-1}$ at $10^{-3}$\,bar. Using a linear approximation, we measure a wind gradient in KELT-20b of approximately 5\,km\,s$^{-1}$\,$\log$(bar)$^{-1}$, i.e. 5\,km\,s$^{-1}$ per order of magnitude of pressure in bar.

The Fe, Mg and Cr detections are compatible with a zero wind velocity since the average rotational velocity of the planet is :
\begin{equation}
    \bar{v}_\mathrm{rot} = \frac{1}{\sqrt{2}}\frac{2\pi R_p }{P} = 1.8 \,\mathrm{km}\,\mathrm{s}^{-1}
\end{equation}
We verify that the spread in $K_p$ between the different species cannot explain the measured gradient. We compute the pressure-velocity profile assuming either a fixed $K_p= 150$\,km\,s$^{-1}$ or a fixed $K_p= 170$\,km\,s$^{-1}$, representative of the range of $K_p$ measured in Table~\ref{tab:Kp_vsys_max_detection}, and do not find any major difference.

\subsubsection{Comparison to hydrodynamical models} \label{subsubsec:hydro_models}

\begin{figure}
    \centering
    \includegraphics[width=\linewidth]{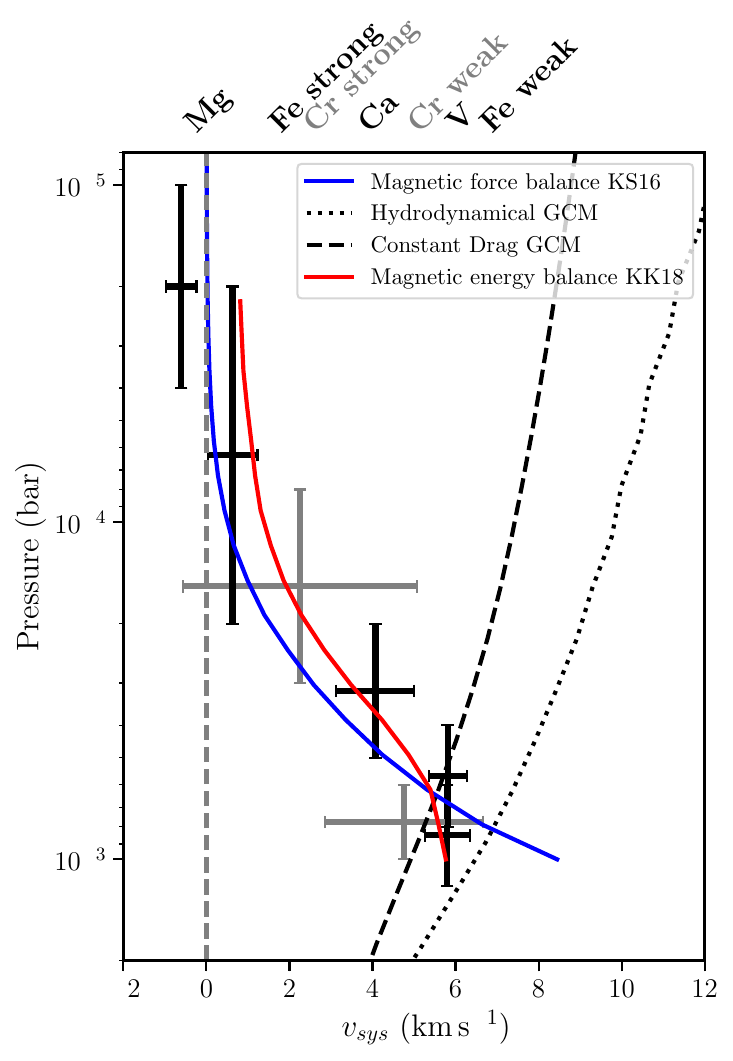}
    \caption{Wind speed as a function of the probed pressure for 5 species detected, and 2 double detections for Fe and Cr, in the transit observation of KELT-20b. The weak line Cr is shown in gray since it is a tentative detection. It is kept for complementarity with the strong line detection. The error on the velocity is the $3\sigma$ fitting uncertainty, and the error on the pressure is the range probed when considering temperatures between 3000\,K and 4000\,K. The black dotted and dashed lines corresponds respectively to the root mean-square velocity at the limb from an hydrodynamical and constant drag GCM of a hypothetical exoplanet at $T_\mathrm{eq} = 2200$\,K \citep{2024Roth}. The red and blue lines represent respectively examples of fitting curves using the energy balance model from \citet{2018Koll} (KK18), and the force balance model from \citet{2016Komacek} (KS16).} 
    \label{fig:winds_pressures}
\end{figure}

Numerous hydrodynamical simulations of ultra-hot Jupiters have been extensively analysed in the literature to this day. These models were mainly used to predict the phase curves of exoplanets \citep{2018Parmentier}. However, they needed an additional drag term in order to mitigate the substellar-to-antistellar energy transport, and thus reproduce observations of ultra-hot Jupiters \citep{2016Komacek}. This drag term appears as a Rayleigh drag term in the dynamical equations. It can take the form of either a constant drag \citep{2019Arcangeli}, or a pressure/temperature/direction dependant drag that represents the effect of magnetic fields \citep{2010Perna,2012Perna, 2013Rauscher,2024Kesseli, 2025Christie, 2026Blocker}. These simulations showed that including no form of drag (i.e. an hydrodynamical flow) results in a jet that extends from high to low pressure layers, with an increasing or stable wind amplitude as a function of altitude. We compare the results to a GCM simulation from \citet{2024Roth}, considering a hypothetical ultra-hot Jupiter of $T_\mathrm{eq} = 2200$\,K. The dashed red curve in Fig.~\ref{fig:winds_pressures} shows the root mean-square wind speed predicted by the GCM at the terminator, and as a function of pressure. The wind speed tends to increase as a function of decreasing pressure in an hydrodynamical flow. This is due to the increasing gradient of geopotential $\phi$ between the dayside and nightside, as the pressure decreases \citep{2016Komacek} : 
\begin{equation} \label{eq:geobalance}
    \Delta \Phi = \Delta\left(\int_{z_\mathrm{bot}}^{z} g \, dz'\right) =  \left( \int_{P}^{P_\mathrm{bot}} R \Delta T (P)d\ln(P')\right) \approx R \Delta T\Delta\ln(P)
\end{equation}
with $g$ the gravity, R the specific gas constant, $\Delta T$ the day-night temperature contrast, and $\Delta \ln(P)  = \ln(P_\mathrm{bot}/P)$ with $\ln$ the natural logarithm and $P_\mathrm{bot}$ the lowest pressure where the day-to-night temperature contrast is negligible. 
This trend is the opposite of what we observe in KELT-20b. Similarly, enabling uniform drag to dissipate energy in the GCM leads to an overall decrease of the wind speed in all layers of the atmosphere, without inverting the increasing trend with altitude (blue dashed curve in Fig.~\ref{fig:winds_pressures}) \citep{2016Komacek, 2024Kesseli, 2026Blocker}. Therefore, the vertical wind shear trend measured in this work goes against predictions from hydrodynamical flows. 

\subsubsection{The magnetic drag models}

Additional elements must be added to the hydrodynamical flow to reproduce the wind shear of KELT-20b. As density decreases, the inertia of the flow decreases, but the magnetic force stays constant, because the conductivity is independent of the density \citep{2013Batygin}. As a consequence, the magnetic force becomes more important at lower pressures. Additionally, changes in the ionisation fraction with height can further increase or decrease the strength of the force. This trend was already captured in simulations with spatially-varying drag that try to reproduce magnetic effects \citep{2017Rogers, 2024Kesseli, 2026Blocker}, and is a priori a credible interpretation of our results. We compare our data to two simple magnetic drag models to test this hypothesis.

The first model, shown as solid red in Fig.~\ref{fig:winds_pressures}, follows predictions from \citet{2018Koll}. It relies on the energy balance between magnetic drag dissipation and incoming flux, assuming that atmospheres of Hot Jupiters act as a large scale heat engine \citep{2010Perna}. The wind speed is computed as  \citep{2026Seidel}:
\begin{equation}
    v_\mathrm{sys} = 0.25 \left( \tau_\mathrm{drag} \,\eta \,\sigma T_\mathrm{eq}^4 \,\frac{g}{P}\right)^{1/2}
\end{equation}
with 
\begin{equation}
   \tau_\mathrm{drag} = \frac{4\pi\rho}{B^2} \left( D_e\,\frac{\sqrt{T}}{x_e}\right)
\end{equation}
with $\eta\approx 0.36$ the Ericsson cycle efficiency for a typical ultra-hot Jupiter, $T_\mathrm{eq}=2250$\,K the equilibrium temperature of the planet, $g$ the surface gravity, $T$ the local temperature, $P$ the local pressure, $\rho$ the local density, $x_e(T,P)$ the local ionization fraction assuming solar abundances that depends on both pressure and temperature, $B$ the magnetic field, and $D_e = 230 \,\mathrm{cm}^2\,\mathrm{s}^{-1}$ is a conversion factor \citep{2010Perna}. The $0.25$ constant comes from GCM simulation calibrations \citep{2018Koll, 2026Seidel}. In this model, the decrease of velocity with altitude is captured by the magnetic $\tau_\mathrm{drag}$ term. The variation of $\tau_\mathrm{drag}$ is dominated by the electronic fraction $x_e$, that is an exponential function of both $P$ and $T$. This model is a global energy balance model and is thus not designed to properly reproduce the vertical variation of the wind speed. However, it serves here as a proxy to test whether the dependency of $\tau_\mathrm{drag}/P$ is sufficient to capture the observed trend. 

The second model is taken from the work of \citet{2016Komacek}, and is shown as solid blue in Fig.~\ref{fig:winds_pressures}. We consider the limit where the dominant force balance in the momentum equation is between the magnetic drag and the geopotential gradient between the dayside and nightside (Eq.~\ref{eq:geobalance}). The horizontal wind is thus given by :

\begin{equation}
    v_\mathrm{sys} = \frac{R \Delta T \Delta \ln(P)}{\mathcal{L}} \;\tau_\mathrm{drag}
\end{equation}
with $R=3700$\,J\,kg$^{-1}$\,K$^{-1}$ the H$_2$ specific gas constant, $\Delta T \approx 1000$\,K the day-night temperature contrast \citep{2018Parmentier}, $\Delta \ln(P) = \ln(10\,\mathrm{bar}/P)$, and $\mathcal{L}\approx \pi R_p$ the typical length along longitude. Contrary to the previous model, this force balance explicitly takes into account variations along pressures. However, it is likely also limited by the simple assumptions made to compute the geopotential gradient, including mainly the omission of advection and Coriolis terms in the dynamical equation.

In both cases, the drag timescale decreases with decreasing pressure, due to an increasing ionisation fraction. This phenomenon was already noticed in \citet{2012Miller}, and leads to a decreasing wind speed as a function of altitude, contrary to hydrodynamical models. We stress that they both are only toy models compared to the real circulation of an . We neglect the effect of H$_2$ dissociation for the sake of simplicity, even though this could be prominent for ultra-hot Jupiters. It could have an impact on the mean molecular weight, the energy balance, and the day-to-night temperature contrast of the planet \citep{2018Komacek}. Both models also do not capture many of the non-ideal magnetohydrodynamics effects that could impact the dynamics, such as Ohmic dissipation, ambipolar diffusion and Hall effect \citep{2014Rogers, 2013Batygin}. A precise fit would require a full magnetohydrodynamics simulation that takes into account the coupling between hydrodynamics and magnetic induction. This includes in particular induced currents, given that the dayside of the atmosphere must be a high magnetic Reynolds number region \citep{2014Rogers,2025Soriano}. Therefore, they do not allow to predict quantitatively any considered physical parameters. However, we believe that they might capture the general variation of the wind speed as a function of pressure, temperature and ionization fraction.

\subsubsection{Constraints from the magnetic drag models}

\begin{figure*}
    \centering
  
    \includegraphics[width=\linewidth]{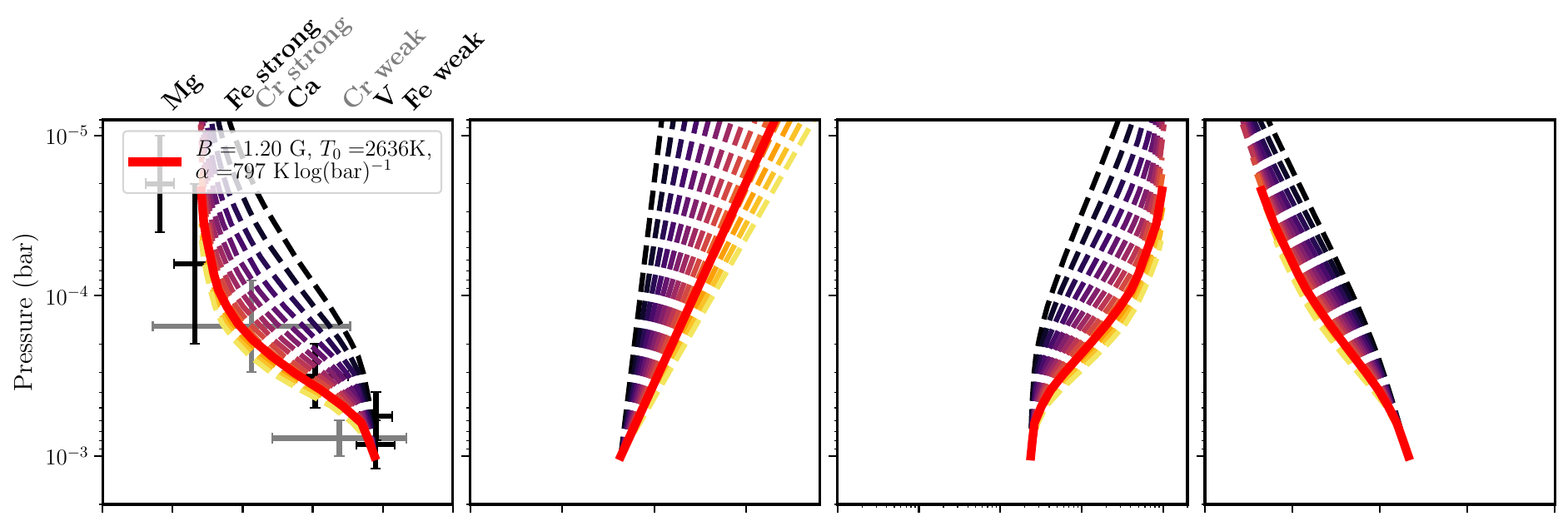}\\
    \includegraphics[width=\linewidth]{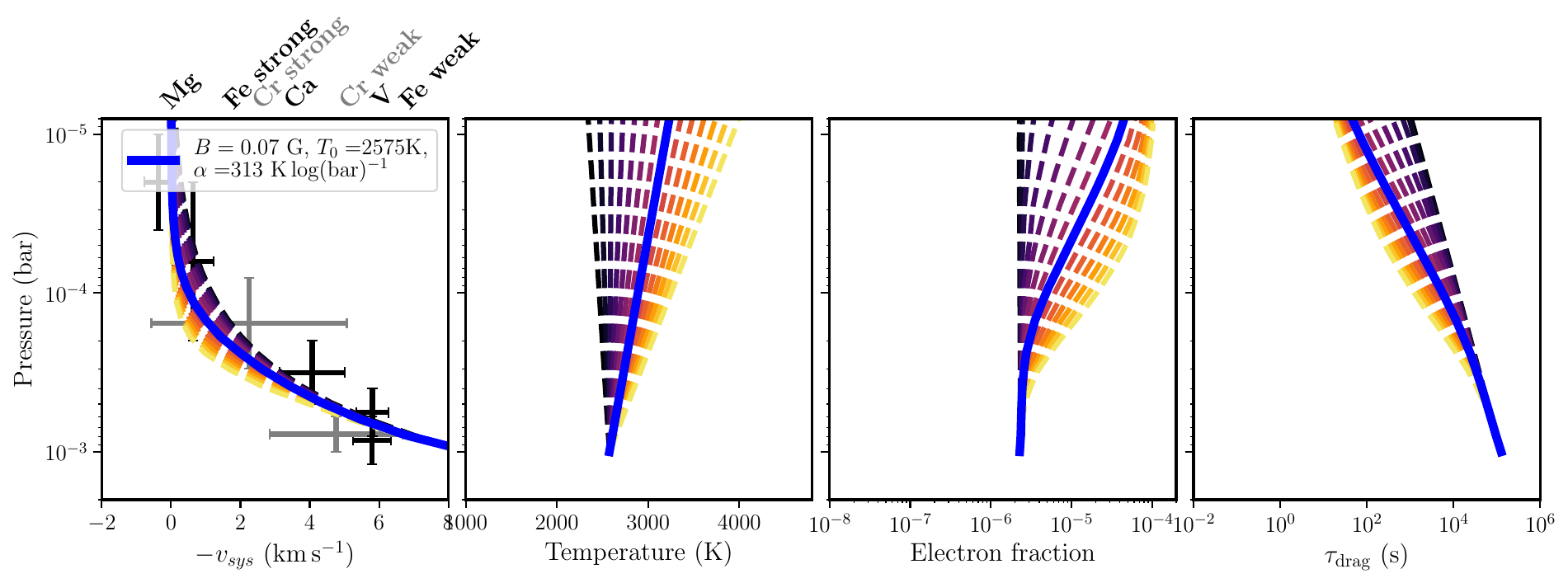}\\
    \caption{Variations of the velocity, temperature, electron fraction,  and drag timescale profiles for two models, when modifying the slope of the $P$-$T$ profile $\alpha$ (different dashed line colours). Top panels show the energy balance model from \citet{2018Koll}, while bottom panels show the force balance model from \citet{2016Komacek}.  We use the steps $\Delta \alpha = 50\,K\,\log(\mathrm{bar})^{-1} $.}
    \label{fig:alpha_var_model}
\end{figure*}

We compute a grid of wind speed predictions for both models, with parameters ranging from $T=$1000--4000\,K, $P=10^{-2}-10^{-6}$\,bar and $B=$0.01--100\,G. From now, we parametrize the $P$-$T$ profile using $T_0$ and $\alpha$ as follows:  $ T(P) = T_0 - \alpha \log(P/P_0)$, with $P_0= 10^{-3}$\,bar. It allows to take into account both regular ($\alpha\leq 0$) and thermally inverted ($\alpha > 0$) profiles, which are more realistic than isothermal profiles. Fig.~\ref{fig:alpha_var_model} highlights the variation of the velocity profile, the ionization fraction and the drag timescale for different values of $\alpha$, and for both models. The slope of the $P$-$T$ profile mainly determines the slope of the wind profile. The other dependencies of the model, i.e. $T_0$ and $B$, lead to an overall shift of the curve (Fig.~\ref{fig:T0_var_model}). A decrease in the magnetic field can be balanced by higher temperatures, since more species are thermally ionized. Therefore, a degeneracy appears without further information from the $P$-$T$ profile structure of the planet. However, the vertical wind shear profile is sensitive to the slope $\alpha$, and is therefore constrained by the data. More precisely, the $\alpha$ parameter is a proxy for any variation of the ionization fraction as a function of altitude, assuming thermochemical equilibrium. Such a variation is partly driven by the $P$-$T$ profile, but external phenomena like intense $UV$ photo-ionisation in the upper layer of the atmosphere may increase the ionization fraction. This effect may be crucial since $T_\mathrm{eff} \approx 9000$\,K for KELT-20, one of the hottest host star known to this day (Fig.~\ref{fig:population}). Consequently, KELT-20 is particularly bright in $UV$ \citep{2025Behr}, and this flux could lead to a substantial fraction of the species to be photo-ionized. Additionally, hot stars favour large temperature inversions at pressures $P\leq 10^{-2}$\,bar \citep{2019Lothringer}. This facilitates the thermal ionization of species in the upper atmosphere.

Although the general variations of both models are similar, the value of the parameters themselves are very different. As shown in Fig.\ref{fig:alpha_var_model}, the energy balance model requires a magnetic field $B \approx 1$ G and a highly inverted profile in order to reproduce the measured wind trend, while the force balance model needs $B \approx 0.1 $ G and a moderately inverted profile. This comes from the different dependencies of the energy balance and force balance model. For instance, assuming $\tau_\mathrm{drag}$ is constant, $v_\mathrm{sys}\propto P^{-1/2}$ for the energy balance, while $v_\mathrm{sys}\propto\ln(1/P)$ for the force balance. Although the predicted $P$-$T$ profiles of the energy balance model (top panels of Fig.~\ref{fig:alpha_var_model}) and the force balance model (bottom panels of Fig.~\ref{fig:alpha_var_model}) are not fully coherent with the assumed profile from \citet{2023Gandhi}, they do not necessarily need to be compatible. Indeed, the temperature range from \citet{2023Gandhi} is determined using radiative transfer, by reproducing the local absorption spectrum at the limb of the planet. However, these two dynamical models are measuring the temperature needed to fit the drag timescale. Indeed, $\tau_\mathrm{drag}$ depends on the temperature via the electron fraction at chemical equilibrium, which is a function of $P$ and $T$. This second estimation is non-local since the measured wind speed is determined by a drag timescale that varies from the dayside to the nightside, and is not only present at the limb.

We highlight that only two robust conclusions arise from these models. Firstly, the winds in KELT-20b's atmosphere are limited by magnetic effects, as no hydrodynamical model is able to reproduce a decreasing trend with altitude. Secondly, without further information, the vertical wind shear is likely only characterizing the relative ionisation fraction as a function of altitude. Additional constraints about the $P$-$T$ profile, for instance with JWST observations, combined with more accurate MHD modelling, will be needed to access the magnetic field value through this method.

\subsubsection{Alternative possibilities}
\label{subsec:alternative_possibilties}

A potential caveat could be the consideration of solar abundances for the model. Firstly, if all species were enriched or depleted the same way, this would lead to an overall vertical shift of the wind profile. Therefore, the wind gradient as a function of altitude would remain unchanged from global abundance variations. Secondly, different abundances between species may bias the retrieved wind gradient. However, the detection of two contributions for Fe allow to probe two different layers with the same species. The data points from these double detections are compatible with all the other species. This confirms that the measured vertical gradient is robust and that chemical abundances likely do not vary strongly between each other. 

Another hypothesis to explain this gradient may be the combination of chemical inhomogeneities with the differential rotation between the poles and the equator. Indeed, a species predominantly present at the equator experiences higher rotational velocity compared to a species mainly present at the poles. We do not favour this hypothesis because, assuming tidal locking, the maximum velocity at the equator is $v_\mathrm{rot,max} = 2.4$\,km\,s$^{-1}$. Therefore, the maximum gradient for longitudinal variation is $\Delta v_\mathrm{long}=2.4 $\,km\,s$^{-1}$, much less than the 6\,km\,s$^{-1}$ gradient measured in this work.

Finally, we explore the possibility of asynchronous rotation in KELT-20b. Similarly as the previous hypothesis, the profile of Fig.\ref{fig:winds_pressures} could be replicated by chemical inhomogeneities coupled with an increased rotational velocity at the equator $v_\mathrm{rot,max}\sim 6$\,km\,s$^{-1}$ driven by the asynchronous rotation. This hypothesis is also unlikely. Firstly, eclipse measurements of KELT-20b are compatible with zero eccentricity \citep{2024Singh}. However, the main mechanism that could drive away the planet from synchronicity requires eccentricity \citep{2010Arras}. Recently, a magnetic coupling has been proposed to drive non-eccentric hot planets away from synchronicity \citep{2025Wazny}. However, for planets with typical gas giant densities, this mechanism requires magnetic field values that are not compatible with the order of magnitude dipole strength derived by \citet{2026Seidel}. Secondly, the timescale of tidal locking for KELT-20b is estimated at 10\,Myr \citep{2015Parmentier}, which is much lower than the age of the system, $58\pm5$\,Myr \citep{2026Distler}. Finally, the detection of two components for Fe shows that rotation is unlikely to cause the gradient. Indeed, we expect Fe to probe very similar latitudes and longitudes between $10^{-3}$\,bar and $10^{-4}$\,bar, implying that any bias due to the rotation should be almost equal for the two Doppler shift measurements. We conclude that such an asymmetry is unlikely, and favour the more simple explanation of a synchronously rotating planet with vertical wind variations.

\section{Conclusions} \label{sec:conclusion}

This works analyses a single transit of the ultra-hot Jupiter KELT-20b from the high-resolution spectrograph MAROON-X. Key processes of data reduction include telluric correction with {\tt{molecfit}}, and RM effect correction with {\tt{StarRotator}}. Using cross-correlation, we detect Ca+, Na, Fe, Fe+, Ca, Mg, K, V, and Cr at more than $5\sigma$. We tentatively detect Ni and Mn, and do not detect Ti, TiO, and VO, which might indicate condensation mechanisms at stake in the nightside of the atmosphere. 

We identify that the Fe and Cr $K_p-v_\mathrm{sys}$ maps are both showing a large plateau. We construct cross-correlation templates by selecting weak and strong lines, and show that these plateaus are composed of two components with different Doppler shifts. This highlights the need for more detailed, multi-peaked fit for single planets, and the need for homogeneous data reduction for population studies.

We design a new way to evaluate the pressure probed by individual species when performing high-resolution cross-correlation spectroscopy. It relies on injecting a calibrated wind shear inside a radiative transfer simulation. Therefore, each species can be mapped to its wind speed and probed pressure. We show that the atmosphere of KELT-20b is swept by a large wind shear, with Doppler shifts ranging from $v\approx-6$\,km\,s$^{-1}$ at $P\approx10^{-3}$\,bar, to $v\approx0$\,km\,s$^{-1}$ at $P\approx5\times10^{-5}$\,bar. We conclude that the main mechanisms limiting the wind speed in the upper atmosphere of KELT-20b is likely the interaction between the ionised wind and the magnetic field, which should be driven by magnetohydrodynamic effects.

By comparing the data to two magnetic drag models, we deduce that the vertical wind shear can potentially constrains the gradient of ionisation fraction as a function of altitude. Variations along the magnetic field and the temperature of the planet are degenerate, indicating that additional information is needed to further restrain the parameter space. We find strong discrepancies between the two models, emphasising the need for a better analytical and simulation-based understanding of magnetically-dominated atmospheres. We invite the community to pursue efforts toward this direction, so that magnetically-dominated exoplanets can be soon precisely characterized.

\section*{Data availability}
The data analysed in this work is public, and available through the Gemini Observatory Archive : \url{https://archive.gemini.edu/}.

\begin{acknowledgements}
We sincerely thank Florian Debras for his comments during the refereeing process, which resulted in a substantial increase of the clarity and robustness of the manuscript. We also thank the Gemini and MAROON-X staff for their help in acquiring and pre-processing all spectra. The data analysed in this work was part of the program GN-2023A-Q-224 (PI: Parmentier). JVS gratefully acknowledges the financial support of the Observatoire de la Côte d’Azur via the Poincaré fellowship, as well as the MERAC foundation. This work was funded by the French National Research Agency (ANR) project EXOWINDS (ANR-23-CE31-0001-01). J.L.B. acknowledge support for this work from NSF grant AST-2307177. We additionally thank Brian Thorsbro for providing us the last VALD line list, and H.J. Hoeijmakers for insightful discussions about noise estimations.

\end{acknowledgements}

\bibliographystyle{bibtex/aa.bst}
\bibliography{bibtex/ref.bib}

@ARTICLE{1923Cannon,
       author = {{Cannon}, Annie Jump and {Pickering}, Edward Charles},
        title = "{The Henry Draper catalogue : 19h and 20h}",
      journal = {Annals of Harvard College Observatory},
         year = 1923,
        month = jan,
       volume = {98},
        pages = {1},
       adsurl = {https://ui.adsabs.harvard.edu/abs/1923AnHar..98....1C}
}

@INPROCEEDINGS{2020Seifahrt,
       author = {{Seifahrt}, Andreas and {Bean}, Jacob L. and {St{\"u}rmer}, Julian and {Kasper}, David and {Gers}, Luke and {Schwab}, Christian and {Zechmeister}, Mathias and {Stef{\'a}nsson}, Gudmundur and {Montet}, Ben and {Dos Santos}, Leonardo A. and {Peck}, Alison and {White}, John and {Tapia}, Eduardo},
        title = "{On-sky commissioning of MAROON-X: a new precision radial velocity spectrograph for Gemini North}",
    booktitle = {Ground-based and Airborne Instrumentation for Astronomy VIII},
         year = 2020,
       editor = {{Evans}, Christopher J. and {Bryant}, Julia J. and {Motohara}, Kentaro},
       series = {Society of Photo-Optical Instrumentation Engineers (SPIE) Conference Series},
       volume = {11447},
        month = dec,
          eid = {114471F},
        pages = {114471F},
          doi = {10.1117/12.2561564},
archivePrefix = {arXiv},
       eprint = {2106.02157},
 primaryClass = {astro-ph.IM},
       adsurl = {https://ui.adsabs.harvard.edu/abs/2020SPIE11447E..1FS}
}

@ARTICLE{2026Wang,
       author = {{Wang}, Lile and {Lin}, Yiren and {Wang}, Ji and {Dai}, Fei},
        title = "{Modeling the Dynamics and Thermochemistry for the Outer Atmospheres of the Ultrahot Jupiter WASP-121b}",
      journal = {\apj},
         year = 2026,
        month = oct,
       volume = {1009},
       number = {2},
          eid = {136},
        pages = {136},
          doi = {10.3847/1538-4357/ae986b},
archivePrefix = {arXiv},
       eprint = {2602.01364},
 primaryClass = {astro-ph.EP},
       adsurl = {https://ui.adsabs.harvard.edu/abs/2026ApJ..1009..136W}
}

@ARTICLE{2025Christie,
       author = {{Christie}, D.~A. and {Evans-Soma}, T.~M. and {Mayne}, N.~J. and {Kohary}, K.},
        title = "{Geometric considerations in hot Jupiter magnetic drag models}",
      journal = {\mnras},
         year = 2025,
        month = aug,
       volume = {541},
       number = {3},
        pages = {2773-2789},
          doi = {10.1093/mnras/staf1146},
archivePrefix = {arXiv},
       eprint = {2507.08511},
 primaryClass = {astro-ph.EP},
       adsurl = {https://ui.adsabs.harvard.edu/abs/2025MNRAS.541.2773C}
}

@ARTICLE{2011Heng,
       author = {{Heng}, Kevin and {Menou}, Kristen and {Phillipps}, Peter J.},
        title = "{Atmospheric circulation of tidally locked exoplanets: a suite of benchmark tests for dynamical solvers}",
      journal = {\mnras},
         year = 2011,
        month = jun,
       volume = {413},
       number = {4},
        pages = {2380-2402},
          doi = {10.1111/j.1365-2966.2011.18315.x},
archivePrefix = {arXiv},
       eprint = {1010.1257},
 primaryClass = {astro-ph.EP},
       adsurl = {https://ui.adsabs.harvard.edu/abs/2011MNRAS.413.2380H}
}

@ARTICLE{2014Rogers,
       author = {{Rogers}, T.~M. and {Komacek}, T.~D.},
        title = "{Magnetic Effects in Hot Jupiter Atmospheres}",
      journal = {\apj},
         year = 2014,
        month = oct,
       volume = {794},
       number = {2},
          eid = {132},
        pages = {132},
          doi = {10.1088/0004-637X/794/2/132},
archivePrefix = {arXiv},
       eprint = {1409.0519},
 primaryClass = {astro-ph.EP},
       adsurl = {https://ui.adsabs.harvard.edu/abs/2014ApJ...794..132R}
}

@ARTICLE{2017Rogers,
       author = {{Rogers}, T.~M.},
        title = "{Constraints on the magnetic field strength of HAT-P-7 b and other hot giant exoplanets}",
      journal = {Nature Astronomy},
         year = 2017,
        month = jun,
       volume = {1},
          eid = {0131},
        pages = {0131},
          doi = {10.1038/s41550-017-0131},
archivePrefix = {arXiv},
       eprint = {1704.06271},
 primaryClass = {astro-ph.EP},
       adsurl = {https://ui.adsabs.harvard.edu/abs/2017NatAs...1E.131R}
}

@ARTICLE{2025Soriano,
       author = {{Soriano-Guerrero}, Cl{\`a}udia and {Vigan{\`o}}, Daniele and {Perna}, Rosalba and {Elias-L{\'o}pez}, Albert and {Beltz}, Hayley},
        title = "{Non-ideal MHD simulations of hot Jupiter atmospheres}",
      journal = {\mnras},
         year = 2025,
        month = jun,
       volume = {540},
       number = {2},
        pages = {1827-1843},
          doi = {10.1093/mnras/staf842},
archivePrefix = {arXiv},
       eprint = {2505.14342},
 primaryClass = {astro-ph.EP},
       adsurl = {https://ui.adsabs.harvard.edu/abs/2025MNRAS.540.1827S}
}

@INCOLLECTION{2020Lodders,
       author = {{Lodders}, Katharina},
        title = "{Solar Elemental Abundances}",
     publisher = {Oxford University Press},
    booktitle = {Oxford Research Encyclopedia of Planetary Science},
         year = 2020,
          eid = {145},
        pages = {145},
          doi = {10.1093/acrefore/9780190647926.013.145},
       adsurl = {https://ui.adsabs.harvard.edu/abs/2020oeps.book..145L}
}

@ARTICLE{2025Langeveld,
       author = {{Langeveld}, Adam B. and {Deibert}, Emily K. and {Young}, Mitchell E. and {Mooij}, Ernst de and {Jayawardhana}, Ray and {Simpson}, Chris and {Turner}, Jake D. and {Flagg}, Laura},
        title = "{A Time-resolved High-resolution Spectroscopic Analysis of Ionized Calcium and Dynamical Processes in the Ultra-hot Jupiter HAT-P-70 b}",
      journal = {\apjl},
         year = 2025,
        month = mar,
       volume = {981},
       number = {2},
          eid = {L32},
        pages = {L32},
          doi = {10.3847/2041-8213/adb70d},
archivePrefix = {arXiv},
       eprint = {2503.03814},
 primaryClass = {astro-ph.EP},
       adsurl = {https://ui.adsabs.harvard.edu/abs/2025ApJ...981L..32L}
}

@ARTICLE{2010Perna,
       author = {{Perna}, Rosalba and {Menou}, Kristen and {Rauscher}, Emily},
        title = "{Magnetic Drag on Hot Jupiter Atmospheric Winds}",
      journal = {\apj},
         year = 2010,
        month = aug,
       volume = {719},
       number = {2},
        pages = {1421-1426},
          doi = {10.1088/0004-637X/719/2/1421},
archivePrefix = {arXiv},
       eprint = {1003.3838},
 primaryClass = {astro-ph.EP},
       adsurl = {https://ui.adsabs.harvard.edu/abs/2010ApJ...719.1421P}
}

@ARTICLE{2022Zhang,
       author = {{Zhang}, Yapeng and {Snellen}, Ignas A.~G. and {Wyttenbach}, Aur{\`e}lien and {Nielsen}, Louise D. and {Lendl}, Monika and {Casasayas-Barris}, N{\'u}ria and {Chaverot}, Guillaume and {Kesseli}, Aurora Y. and {Lovis}, Christophe and {Pepe}, Francesco A. and {Psaridi}, Angelica and {Seidel}, Julia V. and {Udry}, St{\'e}phane and {Ulmer-Moll}, Sol{\`e}ne},
        title = "{Transmission spectroscopy of the ultra-hot Jupiter MASCARA-4 b. Disentangling the hydrostatic and exospheric regimes of ultra-hot Jupiters}",
      journal = {\aap},
         year = 2022,
        month = oct,
       volume = {666},
          eid = {A47},
        pages = {A47},
          doi = {10.1051/0004-6361/202244203},
archivePrefix = {arXiv},
       eprint = {2208.11427},
 primaryClass = {astro-ph.EP},
       adsurl = {https://ui.adsabs.harvard.edu/abs/2022A&A...666A..47Z}
}

@ARTICLE{2024Kesseli,
       author = {{Kesseli}, Aurora Y. and {Beltz}, Hayley and {Rauscher}, Emily and {Snellen}, I.~A.~G.},
        title = "{Up, Up, and Away: Winds and Dynamical Structure as a Function of Altitude in the Ultrahot Jupiter WASP-76b}",
      journal = {\apj},
         year = 2024,
        month = nov,
       volume = {975},
       number = {1},
          eid = {9},
        pages = {9},
          doi = {10.3847/1538-4357/ad772f},
archivePrefix = {arXiv},
       eprint = {2409.03124},
 primaryClass = {astro-ph.EP},
       adsurl = {https://ui.adsabs.harvard.edu/abs/2024ApJ...975....9K}
}

@ARTICLE{2025Simonnin,
       author = {{Simonnin}, A. and {Parmentier}, V. and {Wardenier}, J.~P. and {Chauvin}, G. and {Chiavassa}, A. and {N'Diaye}, M. and {Tan}, X. and {Heidari}, N. and {Prinoth}, B. and {Bean}, J. and {H{\'e}brard}, G. and {Line}, M. and {Kitzmann}, D. and {Kasper}, D. and {Pelletier}, S. and {Seidel}, J.~V. and {Seifhart}, A. and {Benneke}, B. and {Bonfils}, X. and {Brogi}, M. and {D{\'e}sert}, J.-M. and {Gandhi}, S. and {Hammond}, M. and {Lee}, E.~K.~H. and {Moutou}, C. and {Palma-Bifani}, P. and {Pino}, L. and {Rauscher}, E. and {Weiner Mansfield}, M. and {Serrano Bell}, J. and {Smith}, P.},
        title = "{Time-resolved absorption of six chemical species with MAROON-X points to a strong drag in the ultra-hot Jupiter TOI-1518 b}",
      journal = {\aap},
         year = 2025,
        month = jun,
       volume = {698},
          eid = {A314},
        pages = {A314},
          doi = {10.1051/0004-6361/202453241},
archivePrefix = {arXiv},
       eprint = {2412.01472},
 primaryClass = {astro-ph.EP},
       adsurl = {https://ui.adsabs.harvard.edu/abs/2025A&A...698A.314S}
}

@ARTICLE{2017Lund,
       author = {{Lund}, Michael B. and {Rodriguez}, Joseph E. and {Zhou}, George and {Gaudi}, B. Scott and {Stassun}, Keivan G. and {Johnson}, Marshall C. and {Bieryla}, Allyson and {Oelkers}, Ryan J. and {Stevens}, Daniel J. and {Collins}, Karen A. and {Penev}, Kaloyan and {Quinn}, Samuel N. and {Latham}, David W. and {Villanueva}, Jr., Steven and {Eastman}, Jason D. and {Kielkopf}, John F. and {Oberst}, Thomas E. and {Jensen}, Eric L.~N. and {Cohen}, David H. and {Joner}, Michael D. and {Stephens}, Denise C. and {Relles}, Howard and {Corfini}, Giorgio and {Gregorio}, Joao and {Zambelli}, Roberto and {Esquerdo}, Gilbert A. and {Calkins}, Michael L. and {Berlind}, Perry and {Ciardi}, David R. and {Dressing}, Courtney and {Patel}, Rahul and {Gagnon}, Patrick and {Gonzales}, Erica and {Beatty}, Thomas G. and {Siverd}, Robert J. and {Labadie-Bartz}, Jonathan and {Kuhn}, Rudolf B. and {Col{\'o}n}, Knicole D. and {James}, David and {Pepper}, Joshua and {Fulton}, Benjamin J. and {McLeod}, Kim K. and {Stockdale}, Christopher and {Calchi Novati}, Sebastiano and {DePoy}, D.~L. and {Gould}, Andrew and {Marshall}, Jennifer L. and {Trueblood}, Mark and {Trueblood}, Patricia and {Johnson}, John A. and {Wright}, Jason and {McCrady}, Nate and {Wittenmyer}, Robert A. and {Johnson}, Samson A. and {Sergi}, Anthony and {Wilson}, Maurice and {Sliski}, David H.},
        title = "{KELT-20b: A Giant Planet with a Period of P {\ensuremath{\sim}} 3.5 days Transiting the V {\ensuremath{\sim}} 7.6 Early A Star HD 185603}",
      journal = {\apj},
         year = 2017,
        month = nov,
       volume = {154},
       number = {5},
          eid = {194},
        pages = {194},
          doi = {10.3847/1538-3881/aa8f95},
archivePrefix = {arXiv},
       eprint = {1707.01518},
 primaryClass = {astro-ph.EP},
       adsurl = {https://ui.adsabs.harvard.edu/abs/2017AJ....154..194L}
}

@ARTICLE{2018Talens,
       author = {{Talens}, G.~J.~J. and {Justesen}, A.~B. and {Albrecht}, S. and {McCormac}, J. and {Van Eylen}, V. and {Otten}, G.~P.~P.~L. and {Murgas}, F. and {Palle}, E. and {Pollacco}, D. and {Stuik}, R. and {Spronck}, J.~F.~P. and {Lesage}, A. -L. and {Grundahl}, F. and {Fredslund Andersen}, M. and {Antoci}, V. and {Snellen}, I.~A.~G.},
        title = "{MASCARA-2 b. A hot Jupiter transiting the m$_{V}$ = 7.6 A-star HD 185603}",
      journal = {\aap},
         year = 2018,
        month = apr,
       volume = {612},
          eid = {A57},
        pages = {A57},
          doi = {10.1051/0004-6361/201731512},
archivePrefix = {arXiv},
       eprint = {1707.01500},
 primaryClass = {astro-ph.EP},
       adsurl = {https://ui.adsabs.harvard.edu/abs/2018A&A...612A..57T}
}

@ARTICLE{2023Kokori,
       author = {{Kokori}, A. and {Tsiaras}, A. and {Edwards}, B. and {Jones}, A. and {Pantelidou}, G. and {Tinetti}, G. and {Bewersdorff}, L. and {Iliadou}, A. and {Jongen}, Y. and {Lekkas}, G. and {Nastasi}, A. and {Poultourtzidis}, E. and {Sidiropoulos}, C. and {Walter}, F. and {W{\"u}nsche}, A. and {Abraham}, R. and {Agnihotri}, V.~K. and {Albanesi}, R. and {Arce-Mansego}, E. and {Arnot}, D. and {Audejean}, M. and {Aumasson}, C. and {Bachschmidt}, M. and {Baj}, G. and {Barroy}, P.~R. and {Belinski}, A.~A. and {Bennett}, D. and {Benni}, P. and {Bernacki}, K. and {Betti}, L. and {Biagini}, A. and {Bosch}, P. and {Brandebourg}, P. and {Br{\'a}t}, L. and {Bretton}, M. and {Brincat}, S.~M. and {Brouillard}, S. and {Bruzas}, A. and {Bruzzone}, A. and {Buckland}, R.~A. and {Cal{\'o}}, M. and {Campos}, F. and {Carre{\~n}o}, A. and {Carrion Rodrigo}, J.~A. and {Casali}, R. and {Casalnuovo}, G. and {Cataneo}, M. and {Chang}, C. -M. and {Changeat}, L. and {Chowdhury}, V. and {Ciantini}, R. and {Cilluffo}, M. and {Coliac}, J. -F. and {Conzo}, G. and {Correa}, M. and {Coulon}, G. and {Crouzet}, N. and {Crow}, M.~V. and {Curtis}, I.~A. and {Daniel}, D. and {Dauchet}, B. and {Dawes}, S. and {Deldem}, M. and {Deligeorgopoulos}, D. and {Dransfield}, G. and {Dymock}, R. and {Eenm{\"a}e}, T. and {Esseiva}, N. and {Evans}, P. and {Falco}, C. and {Farf{\'a}n}, R.~G. and {Fern{\'a}ndez-Laj{\'u}s}, E. and {Ferratfiat}, S. and {Ferreira}, S.~L. and {Ferretti}, A. and {Fio{\l}ka}, J. and {Fowler}, M. and {Futcher}, S.~R. and {Gabellini}, D. and {Gainey}, T. and {Gaitan}, J. and {Gajdo{\v{s}}}, P. and {Garc{\'\i}a-S{\'a}nchez}, A. and {Garlitz}, J. and {Gillier}, C. and {Gison}, C. and {Gonzales}, J. and {Gorshanov}, D. and {Grau Horta}, F. and {Grivas}, G. and {Guerra}, P. and {Guillot}, T. and {Haswell}, C.~A. and {Haymes}, T. and {Hentunen}, V. -P. and {Hills}, K. and {Hose}, K. and {Humbert}, T. and {Hurter}, F. and {Hynek}, T. and {Irzyk}, M. and {Jacobsen}, J. and {Jannetta}, A.~L. and {Johnson}, K. and {J{\'o}{\'z}wik-Wabik}, P. and {Kaeouach}, A.~E. and {Kang}, W. and {Kiiskinen}, H. and {Kim}, T. and {Kivila}, {\"U}. and {Koch}, B. and {Kolb}, U. and {Ku{\v{c}}{\'a}kov{\'a}}, H. and {Lai}, S. -P. and {Laloum}, D. and {Lasota}, S. and {Lewis}, L.~A. and {Liakos}, G. -I. and {Libotte}, F. and {Lomoz}, F. and {Lopresti}, C. and {Majewski}, R. and {Malcher}, A. and {Mallonn}, M. and {Mannucci}, M. and {Marchini}, A. and {Mari}, J. -M. and {Marino}, A. and {Marino}, G. and {Mario}, J. -C. and {Marquette}, J. -B. and {Mart{\'\i}nez-Bravo}, F.~A. and {Ma{\v{s}}ek}, M. and {Matassa}, P. and {Michel}, P. and {Michelet}, J. and {Miller}, M. and {Miny}, E. and {Molina}, D. and {Mollier}, T. and {Monteleone}, B. and {Montigiani}, N. and {Morales-Aimar}, M. and {Mortari}, F. and {Morvan}, M. and {Mugnai}, L.~V. and {Murawski}, G. and {Naponiello}, L. and {Naudin}, J. -L. and {Naves}, R. and {N{\'e}el}, D. and {Neito}, R. and {Neveu}, S. and {Noschese}, A. and {{\"O}{\u{g}}men}, Y. and {Ohshima}, O. and {Orbanic}, Z. and {Pace}, E.~P. and {Pantacchini}, C. and {Paschalis}, N.~I. and {Pereira}, C. and {Peretto}, I. and {Perroud}, V. and {Phillips}, M. and {Pintr}, P. and {Pioppa}, J. -B. and {Plazas}, J. and {Poelarends}, A.~J. and {Popowicz}, A. and {Purcell}, J. and {Quinn}, N. and {Raetz}, M. and {Rees}, D. and {Regembal}, F. and {Rocchetto}, M. and {Rocci}, P. -F. and {Rockenbauer}, M. and {Roth}, R. and {Rousselot}, L. and {Rubia}, X. and {Ruocco}, N. and {Russo}, E. and {Salisbury}, M. and {Salvaggio}, F. and {Santos}, A. and {Savage}, J. and {Scaggiante}, F. and {Sedita}, D. and {Shadick}, S. and {Silva}, A.~F. and {Sioulas}, N. and {{\v{S}}koln{\'\i}k}, V. and {Smith}, M. and {Smolka}, M. and {Solmaz}, A. and {Stanbury}, N. and {Stouraitis}, D. and {Tan}, T. -G. and {Theusner}, M. and {Thurston}, G.},
        title = "{ExoClock Project. III. 450 New Exoplanet Ephemerides from Ground and Space Observations}",
      journal = {\apjs},
         year = 2023,
        month = mar,
       volume = {265},
       number = {1},
          eid = {4},
        pages = {4},
          doi = {10.3847/1538-4365/ac9da4},
archivePrefix = {arXiv},
       eprint = {2209.09673},
 primaryClass = {astro-ph.EP},
       adsurl = {https://ui.adsabs.harvard.edu/abs/2023ApJS..265....4K}
}

@ARTICLE{2024Petz,
       author = {{Petz}, Sydney and {Johnson}, Marshall C. and {Asnodkar}, Anusha Pai and {Wang}, Ji and {Gaudi}, B. Scott and {Henning}, Thomas and {Keles}, Engin and {Molaverdikhani}, Karan and {Poppenhaeger}, Katja and {Scandariato}, Gaetano and {Shkolnik}, Evgenya K. and {Sicilia}, Daniela and {Strassmeier}, Klaus G. and {Yan}, Fei},
        title = "{The PEPSI Exoplanet Transit Survey (PETS) - IV. Assessing the atmospheric chemistry of KELT-20b}",
      journal = {\mnras},
         year = 2024,
        month = jan,
       volume = {527},
       number = {3},
        pages = {7079-7092},
          doi = {10.1093/mnras/stad3481},
archivePrefix = {arXiv},
       eprint = {2310.09352},
 primaryClass = {astro-ph.EP},
       adsurl = {https://ui.adsabs.harvard.edu/abs/2024MNRAS.527.7079P}
}

@ARTICLE{2007Knutson,
       author = {{Knutson}, Heather A. and {Charbonneau}, David and {Allen}, Lori E. and {Fortney}, Jonathan J. and {Agol}, Eric and {Cowan}, Nicolas B. and {Showman}, Adam P. and {Cooper}, Curtis S. and {Megeath}, S. Thomas},
        title = "{A map of the day-night contrast of the extrasolar planet HD 189733b}",
      journal = {\nat},
         year = 2007,
        month = may,
       volume = {447},
       number = {7141},
        pages = {183-186},
          doi = {10.1038/nature05782},
archivePrefix = {arXiv},
       eprint = {0705.0993},
 primaryClass = {astro-ph},
       adsurl = {https://ui.adsabs.harvard.edu/abs/2007Natur.447..183K}
}

@ARTICLE{1970Kurucz,
       author = {{Kurucz}, R.~L.},
        title = "{Atlas: a Computer Program for Calculating Model Stellar Atmospheres}",
      journal = {SAO Special Report},
         year = 1970,
        month = feb,
       volume = {309},
       adsurl = {https://ui.adsabs.harvard.edu/abs/1970SAOSR.309.....K}
}

@ARTICLE{2026Pelletier,
       author = {{Pelletier}, S. and {Coulombe}, L.-P. and {Splinter}, J. and {Benneke}, B. and {MacDonald}, R.~J. and {Lafreni{\`e}re}, D. and {Cowan}, N.~B. and {Allart}, R. and {Rauscher}, E. and {Frazier}, R.~C. and {Meyer}, M.~R. and {Albert}, L. and {Dang}, L. and {Doyon}, R. and {Ehrenreich}, D. and {Flagg}, L. and {Johnstone}, D. and {Langeveld}, A.~B. and {Lim}, O. and {Piaulet-Ghorayeb}, C. and {Radica}, M. and {Rowe}, J. and {Taylor}, J. and {Turner}, J.~D.},
        title = "{Enriched volatiles and refractories but deficient titanium on the day-side atmosphere of WASP-121b revealed by JWST/NIRISS}",
      journal = {\aap},
         year = 2026,
        month = jan,
       volume = {706},
          eid = {A2},
        pages = {A2},
          doi = {10.1051/0004-6361/202556985},
archivePrefix = {arXiv},
       eprint = {2508.18341},
 primaryClass = {astro-ph.EP},
       adsurl = {https://ui.adsabs.harvard.edu/abs/2026A&A...706A...2P}
}

@ARTICLE{2007Sharp,
       author = {{Sharp}, C.~M. and {Burrows}, A.},
        title = "{Atomic and Molecular Opacities for Brown Dwarf and Giant Planet Atmospheres}",
      journal = {\apjs},
         year = 2007,
        month = jan,
       volume = {168},
       number = {1},
        pages = {140-166},
          doi = {10.1086/508708},
archivePrefix = {arXiv},
       eprint = {astro-ph/0607211},
 primaryClass = {astro-ph},
       adsurl = {https://ui.adsabs.harvard.edu/abs/2007ApJS..168..140S}
}

@ARTICLE{2013Rauscher,
       author = {{Rauscher}, Emily and {Menou}, Kristen},
        title = "{Three-dimensional Atmospheric Circulation Models of HD 189733b and HD 209458b with Consistent Magnetic Drag and Ohmic Dissipation}",
      journal = {\apj},
         year = 2013,
        month = feb,
       volume = {764},
       number = {1},
          eid = {103},
        pages = {103},
          doi = {10.1088/0004-637X/764/1/103},
archivePrefix = {arXiv},
       eprint = {1208.2274},
 primaryClass = {astro-ph.EP},
       adsurl = {https://ui.adsabs.harvard.edu/abs/2013ApJ...764..103R}
}

@ARTICLE{2025Christiansen,
       author = {{Christiansen}, Jessie L. and {McElroy}, Douglas L. and {Harbut}, Marcy and {Ciardi}, David R. and {Crane}, Megan and {Good}, John and {Hardegree-Ullman}, Kevin K. and {Kesseli}, Aurora Y. and {Lund}, Michael B. and {Lynn}, Meca and {Muthiar}, Ananda and {Nilsson}, Ricky and {Oluyide}, Toba and {Papin}, Michael and {Rivera}, Amalia and {Swain}, Melanie and {Susemiehl}, Nicholas D. and {Tam}, Raymond and {van Eyken}, Julian and {Beichman}, Charles},
        title = "{The NASA Exoplanet Archive and Exoplanet Follow-up Observing Program: Data, Tools, and Usage}",
      journal = {The Planetary Science Journal},
         year = 2025,
        month = aug,
       volume = {6},
       number = {8},
          eid = {186},
        pages = {186},
          doi = {10.3847/PSJ/ade3c2},
archivePrefix = {arXiv},
       eprint = {2506.03299},
 primaryClass = {astro-ph.EP},
       adsurl = {https://ui.adsabs.harvard.edu/abs/2025PSJ.....6..186C}
}

@ARTICLE{2012Miller,
       author = {{Miller-Ricci Kempton}, Eliza and {Rauscher}, Emily},
        title = "{Constraining High-speed Winds in Exoplanet Atmospheres through Observations of Anomalous Doppler Shifts during Transit}",
      journal = {\apj},
         year = 2012,
        month = jun,
       volume = {751},
       number = {2},
          eid = {117},
        pages = {117},
          doi = {10.1088/0004-637X/751/2/117},
archivePrefix = {arXiv},
       eprint = {1109.2270},
 primaryClass = {astro-ph.EP},
       adsurl = {https://ui.adsabs.harvard.edu/abs/2012ApJ...751..117M}
}

@ARTICLE{2023Wehrhahn,
       author = {{Wehrhahn}, A. and {Piskunov}, N. and {Ryabchikova}, T.},
        title = "{PySME. Spectroscopy Made Easier}",
      journal = {\aap},
         year = 2023,
        month = mar,
       volume = {671},
          eid = {A171},
        pages = {A171},
          doi = {10.1051/0004-6361/202244482},
archivePrefix = {arXiv},
       eprint = {2210.04755},
 primaryClass = {astro-ph.SR},
       adsurl = {https://ui.adsabs.harvard.edu/abs/2023A&A...671A.171W}
}

@ARTICLE{2022Prinoth,
       author = {{Prinoth}, Bibiana and {Hoeijmakers}, H. Jens and {Kitzmann}, Daniel and {Sandvik}, Elin and {Seidel}, Julia V. and {Lendl}, Monika and {Borsato}, Nicholas W. and {Thorsbro}, Brian and {Anderson}, David R. and {Barrado}, David and {Kravchenko}, Kateryna and {Allart}, Romain and {Bourrier}, Vincent and {Cegla}, Heather M. and {Ehrenreich}, David and {Fisher}, Chloe and {Lovis}, Christophe and {Guzm{\'a}n-Mesa}, Andrea and {Grimm}, Simon and {Hooton}, Matthew and {Morris}, Brett M. and {Oreshenko}, Maria and {Pino}, Lorenzo and {Heng}, Kevin},
        title = "{Titanium oxide and chemical inhomogeneity in the atmosphere of the exoplanet WASP-189 b}",
      journal = {Nature Astronomy},
         year = 2022,
        month = jan,
       volume = {6},
        pages = {449-457},
          doi = {10.1038/s41550-021-01581-z},
archivePrefix = {arXiv},
       eprint = {2111.12732},
 primaryClass = {astro-ph.EP},
       adsurl = {https://ui.adsabs.harvard.edu/abs/2022NatAs...6..449P}
}

@ARTICLE{2023Borsato,
       author = {{Borsato}, N.~W. and {Hoeijmakers}, H.~J. and {Prinoth}, B. and {Thorsbro}, B. and {Forsberg}, R. and {Kitzmann}, D. and {Jones}, K. and {Heng}, K.},
        title = "{The Mantis Network. III. Expanding the limits of chemical searches within ultra-hot Jupiters: New detections of Ca I, V I, Ti I, Cr I, Ni I, Sr II, Ba II, and Tb II in KELT-9 b}",
      journal = {\aap},
         year = 2023,
        month = may,
       volume = {673},
          eid = {A158},
        pages = {A158},
          doi = {10.1051/0004-6361/202245121},
archivePrefix = {arXiv},
       eprint = {2304.04285},
 primaryClass = {astro-ph.EP},
       adsurl = {https://ui.adsabs.harvard.edu/abs/2023A&A...673A.158B}
}

@ARTICLE{2025Lei,
       author = {{Lei}, Elise and {Molli{\`e}re}, Paul},
        title = "{easyCHEM: A Python package for calculating chemical equilibrium abundances in exoplanet atmospheres}",
      journal = {The Journal of Open Source Software},
         year = 2025,
        month = aug,
       volume = {10},
       number = {112},
          eid = {7712},
        pages = {7712},
          doi = {10.21105/joss.07712},
archivePrefix = {arXiv},
       eprint = {2410.21364},
 primaryClass = {astro-ph.IM},
       adsurl = {https://ui.adsabs.harvard.edu/abs/2025JOSS...10.7712L}
}

@ARTICLE{2016McKemmish,
       author = {{McKemmish}, Laura K. and {Yurchenko}, Sergei N. and {Tennyson}, Jonathan},
        title = "{ExoMol line lists - XVIII. The high-temperature spectrum of VO}",
      journal = {\mnras},
         year = 2016,
        month = nov,
       volume = {463},
       number = {1},
        pages = {771-793},
          doi = {10.1093/mnras/stw1969},
archivePrefix = {arXiv},
       eprint = {1609.06120},
 primaryClass = {astro-ph.SR},
       adsurl = {https://ui.adsabs.harvard.edu/abs/2016MNRAS.463..771M}
}

@ARTICLE{2021Rainer,
       author = {{Rainer}, M. and {Borsa}, F. and {Pino}, L. and {Frustagli}, G. and {Brogi}, M. and {Biazzo}, K. and {Bonomo}, A.~S. and {Carleo}, I. and {Claudi}, R. and {Gratton}, R. and {Lanza}, A.~F. and {Maggio}, A. and {Maldonado}, J. and {Mancini}, L. and {Micela}, G. and {Scandariato}, G. and {Sozzetti}, A. and {Buchschacher}, N. and {Cosentino}, R. and {Covino}, E. and {Ghedina}, A. and {Gonzalez}, M. and {Leto}, G. and {Lodi}, M. and {Martinez Fiorenzano}, A.~F. and {Molinari}, E. and {Molinaro}, M. and {Nardiello}, D. and {Oliva}, E. and {Pagano}, I. and {Pedani}, M. and {Piotto}, G. and {Poretti}, E.},
        title = "{The GAPS programme at TNG. XXX. Atmospheric Rossiter-McLaughlin effect and atmospheric dynamics of KELT-20b}",
      journal = {\aap},
         year = 2021,
        month = may,
       volume = {649},
          eid = {A29},
        pages = {A29},
          doi = {10.1051/0004-6361/202039247},
archivePrefix = {arXiv},
       eprint = {2103.10395},
 primaryClass = {astro-ph.EP},
       adsurl = {https://ui.adsabs.harvard.edu/abs/2021A&A...649A..29R}
}

@ARTICLE{2018Koll,
       author = {{Koll}, Daniel D.~B. and {Komacek}, Thaddeus D.},
        title = "{Atmospheric Circulations of Hot Jupiters as Planetary Heat Engines}",
      journal = {\apj},
         year = 2018,
        month = feb,
       volume = {853},
       number = {2},
          eid = {133},
        pages = {133},
          doi = {10.3847/1538-4357/aaa3de},
archivePrefix = {arXiv},
       eprint = {1712.07643},
 primaryClass = {astro-ph.EP},
       adsurl = {https://ui.adsabs.harvard.edu/abs/2018ApJ...853..133K}
}

@ARTICLE{2015Kausch,
       author = {{Kausch}, W. and {Noll}, S. and {Smette}, A. and {Kimeswenger}, S. and {Barden}, M. and {Szyszka}, C. and {Jones}, A.~M. and {Sana}, H. and {Horst}, H. and {Kerber}, F.},
        title = "{Molecfit: A general tool for telluric absorption correction. II. Quantitative evaluation on ESO-VLT/X-Shooterspectra}",
      journal = {\aap},
         year = 2015,
        month = apr,
       volume = {576},
          eid = {A78},
        pages = {A78},
          doi = {10.1051/0004-6361/201423909},
archivePrefix = {arXiv},
       eprint = {1501.07265},
 primaryClass = {astro-ph.IM},
       adsurl = {https://ui.adsabs.harvard.edu/abs/2015A&A...576A..78K}
}

@ARTICLE{2022Beltz,
       author = {{Beltz}, Hayley and {Rauscher}, Emily and {Roman}, Michael T. and {Guilliat}, Abigail},
        title = "{Exploring the Effects of Active Magnetic Drag in a General Circulation Model of the Ultrahot Jupiter WASP-76b}",
      journal = {\aj},
         year = 2022,
        month = jan,
       volume = {163},
       number = {1},
          eid = {35},
        pages = {35},
          doi = {10.3847/1538-3881/ac3746},
archivePrefix = {arXiv},
       eprint = {2109.13371},
 primaryClass = {astro-ph.EP},
       adsurl = {https://ui.adsabs.harvard.edu/abs/2022AJ....163...35B}
}

@ARTICLE{2019Seidel,
       author = {{Seidel}, J.~V. and {Ehrenreich}, D. and {Wyttenbach}, A. and {Allart}, R. and {Lendl}, M. and {Pino}, L. and {Bourrier}, V. and {Cegla}, H.~M. and {Lovis}, C. and {Barrado}, D. and {Bayliss}, D. and {Astudillo-Defru}, N. and {Deline}, A. and {Fisher}, C. and {Heng}, K. and {Joseph}, R. and {Lavie}, B. and {Melo}, C. and {Pepe}, F. and {S{\'e}gransan}, D. and {Udry}, S.},
        title = "{Hot Exoplanet Atmospheres Resolved with Transit Spectroscopy (HEARTS). II. A broadened sodium feature on the ultra-hot giant WASP-76b}",
      journal = {\aap},
         year = 2019,
        month = mar,
       volume = {623},
          eid = {A166},
        pages = {A166},
          doi = {10.1051/0004-6361/201834776},
archivePrefix = {arXiv},
       eprint = {1902.00001},
 primaryClass = {astro-ph.EP},
       adsurl = {https://ui.adsabs.harvard.edu/abs/2019A&A...623A.166S}
}

@ARTICLE{2024Damasceno,
       author = {{Damasceno}, Y.~C. and {Seidel}, J.~V. and {Prinoth}, B. and {Psaridi}, A. and {Esparza-Borges}, E. and {Stangret}, M. and {Santos}, N.~C. and {Zapatero-Osorio}, M.~R. and {Alibert}, Y. and {Allart}, R. and {Azevedo Silva}, T. and {Cointepas}, M. and {Costa Silva}, A.~R. and {Cristo}, E. and {Di Marcantonio}, P. and {Ehrenreich}, D. and {Gonz{\'a}lez Hern{\'a}ndez}, J.~I. and {Herrero-Cisneros}, E. and {Lendl}, M. and {Lillo-Box}, J. and {Martins}, C.~J.~A.~P. and {Micela}, G. and {Pall{\'e}}, E. and {Sousa}, S.~G. and {Steiner}, M. and {Vaulato}, V. and {Zhao}, Y. and {Pepe}, F.},
        title = "{The atmospheric composition of the ultra-hot Jupiter WASP-178 b observed with ESPRESSO}",
      journal = {\aap},
         year = 2024,
        month = sep,
       volume = {689},
          eid = {A54},
        pages = {A54},
          doi = {10.1051/0004-6361/202450119},
archivePrefix = {arXiv},
       eprint = {2406.08348},
 primaryClass = {astro-ph.EP},
       adsurl = {https://ui.adsabs.harvard.edu/abs/2024A&A...689A..54D}
}

@ARTICLE{2024Prinoth,
       author = {{Prinoth}, B. and {Hoeijmakers}, H.~J. and {Morris}, B.~M. and {Lam}, M. and {Kitzmann}, D. and {Sedaghati}, E. and {Seidel}, J.~V. and {Lee}, E.~K.~H. and {Thorsbro}, B. and {Borsato}, N.~W. and {Damasceno}, Y.~C. and {Pelletier}, S. and {Seifahrt}, A.},
        title = "{An atlas of resolved spectral features in the transmission spectrum of WASP-189 b with MAROON-X}",
      journal = {\aap},
         year = 2024,
        month = may,
       volume = {685},
          eid = {A60},
        pages = {A60},
          doi = {10.1051/0004-6361/202349125},
archivePrefix = {arXiv},
       eprint = {2403.08863},
 primaryClass = {astro-ph.EP},
       adsurl = {https://ui.adsabs.harvard.edu/abs/2024A&A...685A..60P}
}

@ARTICLE{2015Smette,
       author = {{Smette}, A. and {Sana}, H. and {Noll}, S. and {Horst}, H. and {Kausch}, W. and {Kimeswenger}, S. and {Barden}, M. and {Szyszka}, C. and {Jones}, A.~M. and {Gallenne}, A. and {Vinther}, J. and {Ballester}, P. and {Taylor}, J.},
        title = "{Molecfit: A general tool for telluric absorption correction. I. Method and application to ESO instruments}",
      journal = {\aap},
         year = 2015,
        month = apr,
       volume = {576},
          eid = {A77},
        pages = {A77},
          doi = {10.1051/0004-6361/201423932},
archivePrefix = {arXiv},
       eprint = {1501.07239},
 primaryClass = {astro-ph.IM},
       adsurl = {https://ui.adsabs.harvard.edu/abs/2015A&A...576A..77S}
}

@ARTICLE{1924Rossiter,
       author = {{Rossiter}, R.~A.},
        title = "{On the detection of an effect of rotation during eclipse in the velocity of the brigher component of beta Lyrae, and on the constancy of velocity of this system.}",
      journal = {\apj},
         year = 1924,
        month = jul,
       volume = {60},
        pages = {15-21},
          doi = {10.1086/142825},
       adsurl = {https://ui.adsabs.harvard.edu/abs/1924ApJ....60...15R}
}

@ARTICLE{1924McLaughlin,
       author = {{McLaughlin}, D.~B.},
        title = "{Some results of a spectrographic study of the Algol system.}",
      journal = {\apj},
         year = 1924,
        month = jul,
       volume = {60},
        pages = {22-31},
          doi = {10.1086/142826},
       adsurl = {https://ui.adsabs.harvard.edu/abs/1924ApJ....60...22M}
}

@ARTICLE{2019Molliere,
       author = {{Molli{\`e}re}, P. and {Wardenier}, J.~P. and {van Boekel}, R. and {Henning}, Th. and {Molaverdikhani}, K. and {Snellen}, I.~A.~G.},
        title = "{petitRADTRANS. A Python radiative transfer package for exoplanet characterization and retrieval}",
      journal = {\aap},
         year = 2019,
        month = jul,
       volume = {627},
          eid = {A67},
        pages = {A67},
          doi = {10.1051/0004-6361/201935470},
archivePrefix = {arXiv},
       eprint = {1904.11504},
 primaryClass = {astro-ph.EP},
       adsurl = {https://ui.adsabs.harvard.edu/abs/2019A&A...627A..67M}
}

@ARTICLE{2010Snellen,
       author = {{Snellen}, Ignas A.~G. and {de Kok}, Remco J. and {de Mooij}, Ernst J.~W. and {Albrecht}, Simon},
        title = "{The orbital motion, absolute mass and high-altitude winds of exoplanet HD209458b}",
      journal = {Nature},
         year = 2010,
        month = jun,
       volume = {465},
       number = {7301},
        pages = {1049-1051},
          doi = {10.1038/nature09111},
archivePrefix = {arXiv},
       eprint = {1006.4364},
 primaryClass = {astro-ph.EP},
       adsurl = {https://ui.adsabs.harvard.edu/abs/2010Natur.465.1049S}
}

@ARTICLE{2019Brogi,
       author = {{Brogi}, Matteo and {Line}, Michael R.},
        title = "{Retrieving Temperatures and Abundances of Exoplanet Atmospheres with High-resolution Cross-correlation Spectroscopy}",
      journal = {\apj},
         year = 2019,
        month = mar,
       volume = {157},
       number = {3},
          eid = {114},
        pages = {114},
          doi = {10.3847/1538-3881/aaffd3},
archivePrefix = {arXiv},
       eprint = {1811.01681},
 primaryClass = {astro-ph.EP},
       adsurl = {https://ui.adsabs.harvard.edu/abs/2019AJ....157..114B}
}

@ARTICLE{2023Pelletier,
       author = {{Pelletier}, Stefan and {Benneke}, Bj{\"o}rn and {Ali-Dib}, Mohamad and {Prinoth}, Bibiana and {Kasper}, David and {Seifahrt}, Andreas and {Bean}, Jacob L. and {Debras}, Florian and {Klein}, Baptiste and {Bazinet}, Luc and {Hoeijmakers}, H. Jens and {Kesseli}, Aurora Y. and {Lim}, Olivia and {Carmona}, Andres and {Pino}, Lorenzo and {Casasayas-Barris}, N{\'u}ria and {Hood}, Thea and {St{\"u}rmer}, Julian},
        title = "{Vanadium oxide and a sharp onset of cold-trapping on a giant exoplanet}",
      journal = {Nature},
         year = 2023,
        month = jul,
       volume = {619},
       number = {7970},
        pages = {491-494},
          doi = {10.1038/s41586-023-06134-0},
archivePrefix = {arXiv},
       eprint = {2306.08739},
 primaryClass = {astro-ph.EP},
       adsurl = {https://ui.adsabs.harvard.edu/abs/2023Natur.619..491P}
}

@ARTICLE{2024Hoeijmakers,
       author = {{Hoeijmakers}, H.~J. and {Kitzmann}, D. and {Morris}, B.~M. and {Prinoth}, B. and {Borsato}, N.~W. and {Thorsbro}, B. and {Pino}, L. and {Lee}, E.~K.~H. and {Ak{\i}n}, C. and {Seidel}, J.~V. and {Birkby}, J.~L. and {Allart}, R. and {Heng}, Kevin},
        title = "{The Mantis Network. IV. A titanium cold trap on the ultra-hot Jupiter WASP-121 b}",
      journal = {\aap},
         year = 2024,
        month = may,
       volume = {685},
          eid = {A139},
        pages = {A139},
          doi = {10.1051/0004-6361/202244968},
archivePrefix = {arXiv},
       eprint = {2210.12847},
 primaryClass = {astro-ph.EP},
       adsurl = {https://ui.adsabs.harvard.edu/abs/2024A&A...685A.139H}
}

@ARTICLE{1981Dravins,
       author = {{Dravins}, D. and {Lindegren}, L. and {Nordlund}, A.},
        title = "{Solar granulation - Influence of convection on spectral line asymmetries and wavelength shifts}",
      journal = {\aap},
         year = 1981,
        month = mar,
       volume = {96},
       number = {1-2},
        pages = {345-364},
       adsurl = {https://ui.adsabs.harvard.edu/abs/1981A&A....96..345D}
}

@ARTICLE{2010Arras,
       author = {{Arras}, Phil and {Socrates}, Aristotle},
        title = "{Thermal Tides in Fluid Extrasolar Planets}",
      journal = {\apj},
         year = 2010,
        month = may,
       volume = {714},
       number = {1},
        pages = {1-12},
          doi = {10.1088/0004-637X/714/1/1},
archivePrefix = {arXiv},
       eprint = {0912.2313},
 primaryClass = {astro-ph.EP},
       adsurl = {https://ui.adsabs.harvard.edu/abs/2010ApJ...714....1A}
}

@ARTICLE{2025Wazny,
       author = {{Wazny}, Marek and {Menou}, Kristen},
        title = "{Hot Jupiters Are Asynchronous Rotators}",
      journal = {\apjl},
         year = 2025,
        month = feb,
       volume = {979},
       number = {2},
          eid = {L31},
        pages = {L31},
          doi = {10.3847/2041-8213/ada954},
archivePrefix = {arXiv},
       eprint = {2409.07651},
 primaryClass = {astro-ph.EP},
       adsurl = {https://ui.adsabs.harvard.edu/abs/2025ApJ...979L..31W}
}

@ARTICLE{2018Mendonca,
       author = {{Mendon{\c{c}}a}, Jo{\~a}o M. and {Tsai}, Shang-min and {Malik}, Matej and {Grimm}, Simon L. and {Heng}, Kevin},
        title = "{Three-dimensional Circulation Driving Chemical Disequilibrium in WASP-43b}",
      journal = {\apj},
         year = 2018,
        month = dec,
       volume = {869},
       number = {2},
          eid = {107},
        pages = {107},
          doi = {10.3847/1538-4357/aaed23},
archivePrefix = {arXiv},
       eprint = {1808.00501},
 primaryClass = {astro-ph.EP},
       adsurl = {https://ui.adsabs.harvard.edu/abs/2018ApJ...869..107M}
}

@ARTICLE{2020Wyttenbach,
       author = {{Wyttenbach}, A. and {Molli{\`e}re}, P. and {Ehrenreich}, D. and {Cegla}, H.~M. and {Bourrier}, V. and {Lovis}, C. and {Pino}, L. and {Allart}, R. and {Seidel}, J.~V. and {Hoeijmakers}, H.~J. and {Nielsen}, L.~D. and {Lavie}, B. and {Pepe}, F. and {Bonfils}, X. and {Snellen}, I.~A.~G.},
        title = "{Mass-loss rate and local thermodynamic state of the KELT-9 b thermosphere from the hydrogen Balmer series}",
      journal = {\aap},
         year = 2020,
        month = jun,
       volume = {638},
          eid = {A87},
        pages = {A87},
          doi = {10.1051/0004-6361/201937316},
archivePrefix = {arXiv},
       eprint = {2004.13733},
 primaryClass = {astro-ph.EP},
       adsurl = {https://ui.adsabs.harvard.edu/abs/2020A&A...638A..87W}
}

@ARTICLE{2015Ehrenreich,
       author = {{Ehrenreich}, David and {Bourrier}, Vincent and {Wheatley}, Peter J. and {Lecavelier des Etangs}, Alain and {H{\'e}brard}, Guillaume and {Udry}, St{\'e}phane and {Bonfils}, Xavier and {Delfosse}, Xavier and {D{\'e}sert}, Jean-Michel and {Sing}, David K. and {Vidal-Madjar}, Alfred},
        title = "{A giant comet-like cloud of hydrogen escaping the warm Neptune-mass exoplanet GJ 436b}",
      journal = {\nat},
         year = 2015,
        month = jun,
       volume = {522},
       number = {7557},
        pages = {459-461},
          doi = {10.1038/nature14501},
archivePrefix = {arXiv},
       eprint = {1506.07541},
 primaryClass = {astro-ph.EP},
       adsurl = {https://ui.adsabs.harvard.edu/abs/2015Natur.522..459E}
}

@ARTICLE{2023Steinrueck,
       author = {{Steinrueck}, Maria E. and {Koskinen}, Tommi and {Lavvas}, Panayotis and {Parmentier}, Vivien and {Zieba}, Sebastian and {Tan}, Xianyu and {Zhang}, Xi and {Kreidberg}, Laura},
        title = "{Photochemical Hazes Dramatically Alter Temperature Structure and Atmospheric Circulation in 3D Simulations of Hot Jupiters}",
      journal = {\apj},
         year = 2023,
        month = jul,
       volume = {951},
       number = {2},
          eid = {117},
        pages = {117},
          doi = {10.3847/1538-4357/acd4bb},
archivePrefix = {arXiv},
       eprint = {2305.09654},
 primaryClass = {astro-ph.EP},
       adsurl = {https://ui.adsabs.harvard.edu/abs/2023ApJ...951..117S}
}

@ARTICLE{2021Roman,
       author = {{Roman}, Michael T. and {Kempton}, Eliza M.-R. and {Rauscher}, Emily and {Harada}, Caleb K. and {Bean}, Jacob L. and {Stevenson}, Kevin B.},
        title = "{Clouds in Three-dimensional Models of Hot Jupiters over a Wide Range of Temperatures. I. Thermal Structures and Broadband Phase-curve Predictions}",
      journal = {\apj},
         year = 2021,
        month = feb,
       volume = {908},
       number = {1},
          eid = {101},
        pages = {101},
          doi = {10.3847/1538-4357/abd549},
archivePrefix = {arXiv},
       eprint = {2010.06936},
 primaryClass = {astro-ph.EP},
       adsurl = {https://ui.adsabs.harvard.edu/abs/2021ApJ...908..101R}
}

@ARTICLE{2015Kataria,
       author = {{Kataria}, Tiffany and {Showman}, Adam P. and {Fortney}, Jonathan J. and {Stevenson}, Kevin B. and {Line}, Michael R. and {Kreidberg}, Laura and {Bean}, Jacob L. and {D{\'e}sert}, Jean-Michel},
        title = "{The Atmospheric Circulation of the Hot Jupiter WASP-43b: Comparing Three-dimensional Models to Spectrophotometric Data}",
      journal = {\apj},
         year = 2015,
        month = mar,
       volume = {801},
       number = {2},
          eid = {86},
        pages = {86},
          doi = {10.1088/0004-637X/801/2/86},
archivePrefix = {arXiv},
       eprint = {1410.2382},
 primaryClass = {astro-ph.EP},
       adsurl = {https://ui.adsabs.harvard.edu/abs/2015ApJ...801...86K}
}

@ARTICLE{2018Drummond,
       author = {{Drummond}, B. and {Mayne}, N.~J. and {Baraffe}, I. and {Tremblin}, P. and {Manners}, J. and {Amundsen}, D.~S. and {Goyal}, J. and {Acreman}, D.},
        title = "{The effect of metallicity on the atmospheres of exoplanets with fully coupled 3D hydrodynamics, equilibrium chemistry, and radiative transfer}",
      journal = {\aap},
         year = 2018,
        month = may,
       volume = {612},
          eid = {A105},
        pages = {A105},
          doi = {10.1051/0004-6361/201732010},
archivePrefix = {arXiv},
       eprint = {1801.01045},
 primaryClass = {astro-ph.EP},
       adsurl = {https://ui.adsabs.harvard.edu/abs/2018A&A...612A.105D}
}

@INCOLLECTION{2018Parmentier-book,
       author = {{Parmentier}, Vivien and {Crossfield}, Ian J.~M.},
        title = "{Exoplanet Phase Curves: Observations and Theory}",
    booktitle = {Handbook of Exoplanets},
         year = 2018,
         publisher={Springer},
       editor = {{Deeg}, Hans J. and {Belmonte}, Juan Antonio},
          eid = {116},
        pages = {116},
          doi = {10.1007/978-3-319-55333-7_116},
       adsurl = {https://ui.adsabs.harvard.edu/abs/2018haex.bookE.116P}
}

@ARTICLE{2020Stangret,
       author = {{Stangret}, M. and {Casasayas-Barris}, N. and {Pall{\'e}}, E. and {Yan}, F. and {S{\'a}nchez-L{\'o}pez}, A. and {L{\'o}pez-Puertas}, M.},
        title = "{Detection of Fe I and Fe II in the atmosphere of MASCARA-2b using a cross-correlation method}",
      journal = {\aap},
         year = 2020,
        month = jun,
       volume = {638},
          eid = {A26},
        pages = {A26},
          doi = {10.1051/0004-6361/202037541},
archivePrefix = {arXiv},
       eprint = {2003.04650},
 primaryClass = {astro-ph.EP},
       adsurl = {https://ui.adsabs.harvard.edu/abs/2020A&A...638A..26S}
}

@ARTICLE{2023Johnson,
       author = {{Johnson}, Marshall C. and {Wang}, Ji and {Asnodkar}, Anusha Pai and {Bonomo}, Aldo S. and {Gaudi}, B. Scott and {Henning}, Thomas and {Ilyin}, Ilya and {Keles}, Engin and {Malavolta}, Luca and {Mallonn}, Matthias and {Molaverdikhani}, Karan and {Nascimbeni}, Valerio and {Patience}, Jennifer and {Poppenhaeger}, Katja and {Scandariato}, Gaetano and {Schlawin}, Everett and {Shkolnik}, Evgenya and {Sicilia}, Daniela and {Sozzetti}, Alessandro and {Strassmeier}, Klaus G. and {Veillet}, Christian and {Yan}, Fei},
        title = "{The PEPSI Exoplanet Transit Survey (PETS). II. A Deep Search for Thermal Inversion Agents in KELT-20 b/MASCARA-2 b with Emission and Transmission Spectroscopy}",
      journal = {\aj},
         year = 2023,
        month = apr,
       volume = {165},
       number = {4},
          eid = {157},
        pages = {157},
          doi = {10.3847/1538-3881/acb7e2},
archivePrefix = {arXiv},
       eprint = {2205.12162},
 primaryClass = {astro-ph.EP},
       adsurl = {https://ui.adsabs.harvard.edu/abs/2023AJ....165..157J}
}

@ARTICLE{2026Distler,
       author = {{Distler}, Adam and {Soares-Furtado}, Melinda and {Mann}, Andrew W. and {Kraus}, Adam L. and {Gagn{\'e}}, Jonathan and {Becker}, Juliette and {Narayan}, Ritvik Sai and {Clark}, Max and {Vanderburg}, Andrew and {Rodriguez}, Joseph E. and {Rogers}, Laura K. and {Kerr}, Ronan},
        title = "{TESS Hunt for Young and Maturing Exoplanets (THYME). XIV. A Comoving-based Age Constraint for KELT-20}",
      journal = {\aj},
         year = 2026,
        month = apr,
       volume = {171},
       number = {4},
          eid = {248},
        pages = {248},
          doi = {10.3847/1538-3881/ae4c48},
archivePrefix = {arXiv},
       eprint = {2603.01313},
 primaryClass = {astro-ph.EP},
       adsurl = {https://ui.adsabs.harvard.edu/abs/2026AJ....171..248D}
}

@ARTICLE{2015Parmentier,
       author = {{Parmentier}, Vivien and {Showman}, Adam P. and {de Wit}, Julien},
        title = "{Unveiling the atmospheres of giant exoplanets with an EChO-class mission}",
      journal = {Experimental Astronomy},
         year = 2015,
        month = dec,
       volume = {40},
       number = {2-3},
        pages = {481-500},
          doi = {10.1007/s10686-014-9395-0},
archivePrefix = {arXiv},
       eprint = {1401.3673},
 primaryClass = {astro-ph.EP},
       adsurl = {https://ui.adsabs.harvard.edu/abs/2015ExA....40..481P}
}

@ARTICLE{2024Singh,
       author = {{Singh}, V. and {Scandariato}, G. and {Smith}, A.~M.~S. and {Cubillos}, P.~E. and {Lendl}, M. and {Billot}, N. and {Fortier}, A. and {Queloz}, D. and {Sousa}, S.~G. and {Csizmadia}, Sz. and {Brandeker}, A. and {Carone}, L. and {Wilson}, T.~G. and {Akinsanmi}, B. and {Patel}, J.~A. and {Krenn}, A. and {Demangeon}, O.~D.~S. and {Bruno}, G. and {Pagano}, I. and {Hooton}, M.~J. and {Cabrera}, J. and {Santos}, N.~C. and {Alibert}, Y. and {Alonso}, R. and {Asquier}, J. and {B{\'a}rczy}, T. and {Navascues}, D. Barrado and {Barros}, S.~C.~C. and {Baumjohann}, W. and {Beck}, M. and {Beck}, T. and {Benz}, W. and {Bergomi}, M. and {Bonfanti}, A. and {Bonfils}, X. and {Borsato}, L. and {Broeg}, C. and {Charnoz}, S. and {Cameron}, A. Collier and {Davies}, M.~B. and {Deleuil}, M. and {Deline}, A. and {Delrez}, L. and {Demory}, B.-O. and {Ehrenreich}, D. and {Erikson}, A. and {Fossati}, L. and {Fridlund}, M. and {Gandolfi}, D. and {Gillon}, M. and {G{\"u}del}, M. and {G{\"u}nther}, M.~N. and {Harre}, J.-V. and {Heitzmann}, A. and {Helling}, Ch. and {Hoyer}, S. and {Isaak}, K.~G. and {Kiss}, L.~L. and {Lam}, K.~W.~F. and {Laskar}, J. and {des Etangs}, A. Lecavelier and {Magrin}, D. and {Maxted}, P.~F.~L. and {Mischler}, H. and {Mordasini}, C. and {Nascimbeni}, V. and {Olofsson}, G. and {Ottensamer}, R. and {Pall{\'e}}, E. and {Peter}, G. and {Piotto}, G. and {Pollacco}, D. and {Ragazzoni}, R. and {Rando}, N. and {Rauer}, H. and {Ribas}, I. and {Salmon}, S. and {S{\'e}gransan}, D. and {Simon}, A.~E. and {Stalport}, M. and {Steinberger}, M. and {Szab{\'o}}, Gy. M. and {Thomas}, N. and {Udry}, S. and {Ulmer}, B. and {Van Grootel}, V. and {Venturini}, J. and {Villaver}, E. and {Walton}, N.~A. and {Zingales}, T.},
        title = "{CHEOPS observations of KELT-20 b/MASCARA-2 b: An aligned orbit and signs of variability from a reflective day side}",
      journal = {\aap},
         year = 2024,
        month = mar,
       volume = {683},
          eid = {A1},
        pages = {A1},
          doi = {10.1051/0004-6361/202347533},
archivePrefix = {arXiv},
       eprint = {2311.03264},
 primaryClass = {astro-ph.EP},
       adsurl = {https://ui.adsabs.harvard.edu/abs/2024A&A...683A...1S}
}

@ARTICLE{2026Prinoth,
       author = {{Prinoth}, Bibiana and {Parmentier}, Vivien and {Pelletier}, Stefan and {Kitzmann}, Daniel and {Seidel}, Julia V. and {Simonnin}, Adrien and {De Lia}, Valentin and {Vach}, Sydney and {Kammerer}, Jens and {Brogi}, Matteo and {Debras}, Florian and {Line}, Michael R.},
        title = "{A population view of transiting hot giant exoplanets: Tracing Fe and Ti chemistry with ESPRESSO and MAROON-X}",
      journal = {\aap},
         year = 2026,
        month = sep,
       volume = {713},
          eid = {A84},
        pages = {A84},
          doi = {10.1051/0004-6361/202660185},
archivePrefix = {arXiv},
       eprint = {2606.14490},
 primaryClass = {astro-ph.EP},
       adsurl = {https://ui.adsabs.harvard.edu/abs/2026A&A...713A..84P}
}

@ARTICLE{2000Asplund,
       author = {{Asplund}, M. and {Nordlund}, {\r{A}}. and {Trampedach}, R. and {Allende Prieto}, C. and {Stein}, R.~F.},
        title = "{Line formation in solar granulation. I. Fe line shapes, shifts and asymmetries}",
      journal = {\aap},
         year = 2000,
        month = jul,
       volume = {359},
        pages = {729-742},
          doi = {10.48550/arXiv.astro-ph/0005320},
archivePrefix = {arXiv},
       eprint = {astro-ph/0005320},
 primaryClass = {astro-ph},
       adsurl = {https://ui.adsabs.harvard.edu/abs/2000A&A...359..729A}
}

@ARTICLE{2026Lenhart,
       author = {{Lenhart}, Calder and {Johnson}, Marshall C. and {Wang}, Ji and {Asnodkar}, Anusha Pai and {Petz}, Sydney and {Duck}, Alison and {Strassmeier}, Klaus G. and {Ilyin}, Ilya},
        title = "{PEPSI Investigation, Retrieval, and Atlas of Numerous Giant Atmospheres (PIRANGA). II. Phase-resolved Cross-correlation Transmission Spectroscopy of KELT-20b}",
      journal = {\aj},
         year = 2026,
        month = feb,
       volume = {171},
       number = {2},
          eid = {81},
        pages = {81},
          doi = {10.3847/1538-3881/ae2252},
archivePrefix = {arXiv},
       eprint = {2503.07719},
 primaryClass = {astro-ph.EP},
       adsurl = {https://ui.adsabs.harvard.edu/abs/2026AJ....171...81L}
}

@ARTICLE{2022Kesseli,
       author = {{Kesseli}, Aurora Y. and {Snellen}, I.~A.~G. and {Casasayas-Barris}, N. and {Molli{\`e}re}, P. and {S{\'a}nchez-L{\'o}pez}, A.},
        title = "{An Atomic Spectral Survey of WASP-76b: Resolving Chemical Gradients and Asymmetries}",
      journal = {\apj},
         year = 2022,
        month = mar,
       volume = {163},
       number = {3},
          eid = {107},
        pages = {107},
          doi = {10.3847/1538-3881/ac4336},
archivePrefix = {arXiv},
       eprint = {2111.09916},
 primaryClass = {astro-ph.EP},
       adsurl = {https://ui.adsabs.harvard.edu/abs/2022AJ....163..107K}
}

@ARTICLE{2023Prinoth,
       author = {{Prinoth}, B. and {Hoeijmakers}, H.~J. and {Pelletier}, S. and {Kitzmann}, D. and {Morris}, B.~M. and {Seifahrt}, A. and {Kasper}, D. and {Korhonen}, H.~H. and {Burheim}, M. and {Bean}, J.~L. and {Benneke}, B. and {Borsato}, N.~W. and {Brady}, M. and {Grimm}, S.~L. and {Luque}, R. and {St{\"u}rmer}, J. and {Thorsbro}, B.},
        title = "{Time-resolved transmission spectroscopy of the ultra-hot Jupiter WASP-189 b}",
      journal = {\aap},
         year = 2023,
        month = oct,
       volume = {678},
          eid = {A182},
        pages = {A182},
          doi = {10.1051/0004-6361/202347262},
archivePrefix = {arXiv},
       eprint = {2308.04523},
 primaryClass = {astro-ph.EP},
       adsurl = {https://ui.adsabs.harvard.edu/abs/2023A&A...678A.182P}
}

@ARTICLE{2022Yan,
       author = {{Yan}, F. and {Reiners}, A. and {Pall{\'e}}, E. and {Shulyak}, D. and {Stangret}, M. and {Molaverdikhani}, K. and {Nortmann}, L. and {Molli{\`e}re}, P. and {Henning}, Th. and {Casasayas-Barris}, N. and {Cont}, D. and {Chen}, G. and {Czesla}, S. and {S{\'a}nchez-L{\'o}pez}, A. and {L{\'o}pez-Puertas}, M. and {Ribas}, I. and {Quirrenbach}, A. and {Caballero}, J.~A. and {Amado}, P.~J. and {Galad{\'\i}-Enr{\'\i}quez}, D. and {Khalafinejad}, S. and {Lara}, L.~M. and {Montes}, D. and {Morello}, G. and {Nagel}, E. and {Sedaghati}, E. and {Zapatero Osorio}, M.~R. and {Zechmeister}, M.},
        title = "{Detection of iron emission lines and a temperature inversion on the dayside of the ultra-hot Jupiter KELT-20b}",
      journal = {\aap},
         year = 2022,
        month = mar,
       volume = {659},
          eid = {A7},
        pages = {A7},
          doi = {10.1051/0004-6361/202142395},
archivePrefix = {arXiv},
       eprint = {2201.08759},
 primaryClass = {astro-ph.EP},
       adsurl = {https://ui.adsabs.harvard.edu/abs/2022A&A...659A...7Y}
}

@ARTICLE{2013Parmentier,
       author = {{Parmentier}, Vivien and {Showman}, Adam P. and {Lian}, Yuan},
        title = "{3D mixing in hot Jupiters atmospheres. I. Application to the day/night cold trap in HD 209458b}",
      journal = {\aap},
         year = 2013,
        month = oct,
       volume = {558},
          eid = {A91},
        pages = {A91},
          doi = {10.1051/0004-6361/201321132},
archivePrefix = {arXiv},
       eprint = {1301.4522},
 primaryClass = {astro-ph.EP},
       adsurl = {https://ui.adsabs.harvard.edu/abs/2013A&A...558A..91P}
}

@ARTICLE{2018Parmentier,
       author = {{Parmentier}, Vivien and {Line}, Mike R. and {Bean}, Jacob L. and {Mansfield}, Megan and {Kreidberg}, Laura and {Lupu}, Roxana and {Visscher}, Channon and {D{\'e}sert}, Jean-Michel and {Fortney}, Jonathan J. and {Deleuil}, Magalie and {Arcangeli}, Jacob and {Showman}, Adam P. and {Marley}, Mark S.},
        title = "{From thermal dissociation to condensation in the atmospheres of ultra hot Jupiters: WASP-121b in context}",
      journal = {\aap},
         year = 2018,
        month = sep,
       volume = {617},
          eid = {A110},
        pages = {A110},
          doi = {10.1051/0004-6361/201833059},
archivePrefix = {arXiv},
       eprint = {1805.00096},
 primaryClass = {astro-ph.EP},
       adsurl = {https://ui.adsabs.harvard.edu/abs/2018A&A...617A.110P}
}

@ARTICLE{2019Casasayas-Barris,
       author = {{Casasayas-Barris}, N. and {Pall{\'e}}, E. and {Yan}, F. and {Chen}, G. and {Kohl}, S. and {Stangret}, M. and {Parviainen}, H. and {Helling}, Ch. and {Watanabe}, N. and {Czesla}, S. and {Fukui}, A. and {Monta{\~n}{\'e}s-Rodr{\'\i}guez}, P. and {Nagel}, E. and {Narita}, N. and {Nortmann}, L. and {Nowak}, G. and {Schmitt}, J.~H.~M.~M. and {Zapatero Osorio}, M.~R.},
        title = "{Atmospheric characterization of the ultra-hot Jupiter MASCARA-2b/KELT-20b. Detection of CaII, FeII, NaI, and the Balmer series of H (H{\ensuremath{\alpha}}, H{\ensuremath{\beta}}, and H{\ensuremath{\gamma}}) with high-dispersion transit spectroscopy}",
      journal = {\aap},
         year = 2019,
        month = aug,
       volume = {628},
          eid = {A9},
        pages = {A9},
          doi = {10.1051/0004-6361/201935623},
archivePrefix = {arXiv},
       eprint = {1905.12491},
 primaryClass = {astro-ph.EP},
       adsurl = {https://ui.adsabs.harvard.edu/abs/2019A&A...628A...9C}
}

@ARTICLE{2020Nugroho,
       author = {{Nugroho}, Stevanus K. and {Gibson}, Neale P. and {de Mooij}, Ernst J.~W. and {Watson}, Chris A. and {Kawahara}, Hajime and {Merritt}, Stephanie},
        title = "{Searching for thermal inversion agents in the transmission spectrum of KELT-20b/MASCARA-2b: detection of neutral iron and ionised calcium H\&K lines}",
      journal = {\mnras},
         year = 2020,
        month = jul,
       volume = {496},
       number = {1},
        pages = {504-522},
          doi = {10.1093/mnras/staa1459},
archivePrefix = {arXiv},
       eprint = {2003.04856},
 primaryClass = {astro-ph.EP},
       adsurl = {https://ui.adsabs.harvard.edu/abs/2020MNRAS.496..504N}
}

@ARTICLE{2023Kasper,
       author = {{Kasper}, David and {Bean}, Jacob L. and {Line}, Michael R. and {Seifahrt}, Andreas and {Brady}, Madison T. and {Lothringer}, Joshua and {Pino}, Lorenzo and {Fu}, Guangwei and {Pelletier}, Stefan and {St{\"u}rmer}, Julian and {Benneke}, Bj{\"o}rn and {Brogi}, Matteo and {D{\'e}sert}, Jean-Michel},
        title = "{Unifying High- and Low-resolution Observations to Constrain the Dayside Atmosphere of KELT-20b/MASCARA-2b}",
      journal = {\apj},
         year = 2023,
        month = jan,
       volume = {165},
       number = {1},
          eid = {7},
        pages = {7},
          doi = {10.3847/1538-3881/ac9f40},
archivePrefix = {arXiv},
       eprint = {2208.04759},
 primaryClass = {astro-ph.EP},
       adsurl = {https://ui.adsabs.harvard.edu/abs/2023AJ....165....7K}
}

@ARTICLE{2022Fu,
       author = {{Fu}, Guangwei and {Sing}, David K. and {Lothringer}, Joshua D. and {Deming}, Drake and {Ih}, Jegug and {Kempton}, Eliza M. -R. and {Malik}, Matej and {Komacek}, Thaddeus D. and {Mansfield}, Megan and {Bean}, Jacob L.},
        title = "{Strong H$_{2}$O and CO Emission Features in the Spectrum of KELT-20b Driven by Stellar UV Irradiation}",
      journal = {\apjl},
         year = 2022,
        month = jan,
       volume = {925},
       number = {1},
          eid = {L3},
        pages = {L3},
          doi = {10.3847/2041-8213/ac4968},
archivePrefix = {arXiv},
       eprint = {2201.02261},
 primaryClass = {astro-ph.EP},
       adsurl = {https://ui.adsabs.harvard.edu/abs/2022ApJ...925L...3F}
}

@ARTICLE{2020Hoeijmakers,
       author = {{Hoeijmakers}, H. Jens and {Cabot}, Samuel H.~C. and {Zhao}, Lily and {Buchhave}, Lars A. and {Tronsgaard}, Ren{\'e} and {Davis}, Allen B. and {Kitzmann}, Daniel and {Grimm}, Simon L. and {Cegla}, Heather M. and {Bourrier}, Vincent and {Ehrenreich}, David and {Heng}, Kevin and {Lovis}, Christophe and {Fischer}, Debra A.},
        title = "{High-resolution transmission spectroscopy of MASCARA-2 b with EXPRES}",
      journal = {\aap},
         year = 2020,
        month = sep,
       volume = {641},
          eid = {A120},
        pages = {A120},
          doi = {10.1051/0004-6361/202037437},
archivePrefix = {arXiv},
       eprint = {2004.08415},
 primaryClass = {astro-ph.EP},
       adsurl = {https://ui.adsabs.harvard.edu/abs/2020A&A...641A.120H}
}

@ARTICLE{2020Ehrenreich,
       author = {{Ehrenreich}, David and {Lovis}, Christophe and {Allart}, Romain and {Zapatero Osorio}, Mar{\'\i}a Rosa and {Pepe}, Francesco and {Cristiani}, Stefano and {Rebolo}, Rafael and {Santos}, Nuno C. and {Borsa}, Francesco and {Demangeon}, Olivier and {Dumusque}, Xavier and {Gonz{\'a}lez Hern{\'a}ndez}, Jonay I. and {Casasayas-Barris}, N{\'u}ria and {S{\'e}gransan}, Damien and {Sousa}, S{\'e}rgio and {Abreu}, Manuel and {Adibekyan}, Vardan and {Affolter}, Michael and {Allende Prieto}, Carlos and {Alibert}, Yann and {Aliverti}, Matteo and {Alves}, David and {Amate}, Manuel and {Avila}, Gerardo and {Baldini}, Veronica and {Bandy}, Timothy and {Benz}, Willy and {Bianco}, Andrea and {Bolmont}, {\'E}meline and {Bouchy}, Fran{\c{c}}ois and {Bourrier}, Vincent and {Broeg}, Christopher and {Cabral}, Alexandre and {Calderone}, Giorgio and {Pall{\'e}}, Enric and {Cegla}, H.~M. and {Cirami}, Roberto and {Coelho}, Jo{\~a}o M.~P. and {Conconi}, Paolo and {Coretti}, Igor and {Cumani}, Claudio and {Cupani}, Guido and {Dekker}, Hans and {Delabre}, Bernard and {Deiries}, Sebastian and {D'Odorico}, Valentina and {Di Marcantonio}, Paolo and {Figueira}, Pedro and {Fragoso}, Ana and {Genolet}, Ludovic and {Genoni}, Matteo and {G{\'e}nova Santos}, Ricardo and {Hara}, Nathan and {Hughes}, Ian and {Iwert}, Olaf and {Kerber}, Florian and {Knudstrup}, Jens and {Landoni}, Marco and {Lavie}, Baptiste and {Lizon}, Jean-Louis and {Lendl}, Monika and {Lo Curto}, Gaspare and {Maire}, Charles and {Manescau}, Antonio and {Martins}, C.~J.~A.~P. and {M{\'e}gevand}, Denis and {Mehner}, Andrea and {Micela}, Giusi and {Modigliani}, Andrea and {Molaro}, Paolo and {Monteiro}, Manuel and {Monteiro}, Mario and {Moschetti}, Manuele and {M{\"u}ller}, Eric and {Nunes}, Nelson and {Oggioni}, Luca and {Oliveira}, Ant{\'o}nio and {Pariani}, Giorgio and {Pasquini}, Luca and {Poretti}, Ennio and {Rasilla}, Jos{\'e} Luis and {Redaelli}, Edoardo and {Riva}, Marco and {Santana Tschudi}, Samuel and {Santin}, Paolo and {Santos}, Pedro and {Segovia Milla}, Alex and {Seidel}, Julia V. and {Sosnowska}, Danuta and {Sozzetti}, Alessandro and {Span{\`o}}, Paolo and {Su{\'a}rez Mascare{\~n}o}, Alejandro and {Tabernero}, Hugo and {Tenegi}, Fabio and {Udry}, St{\'e}phane and {Zanutta}, Alessio and {Zerbi}, Filippo},
        title = "{Nightside condensation of iron in an ultrahot giant exoplanet}",
      journal = {Nature},
         year = 2020,
        month = apr,
       volume = {580},
       number = {7805},
        pages = {597-601},
          doi = {10.1038/s41586-020-2107-1},
archivePrefix = {arXiv},
       eprint = {2003.05528},
 primaryClass = {astro-ph.EP},
       adsurl = {https://ui.adsabs.harvard.edu/abs/2020Natur.580..597E}
}

@ARTICLE{2022Patel,
       author = {{Patel}, Jayshil A. and {Espinoza}, N{\'e}stor},
        title = "{Empirical Limb-darkening Coefficients and Transit Parameters of Known Exoplanets from TESS}",
      journal = {\apj},
         year = 2022,
        month = may,
       volume = {163},
       number = {5},
          eid = {228},
        pages = {228},
          doi = {10.3847/1538-3881/ac5f55},
archivePrefix = {arXiv},
       eprint = {2203.05661},
 primaryClass = {astro-ph.EP},
       adsurl = {https://ui.adsabs.harvard.edu/abs/2022AJ....163..228P}
}

@ARTICLE{2025Nortmann,
       author = {{Nortmann}, L. and {Lesjak}, F. and {Yan}, F. and {Cont}, D. and {Czesla}, S. and {Lavail}, A. and {Rains}, A.~D. and {Nagel}, E. and {Boldt-Christmas}, L. and {Hatzes}, A. and {Reiners}, A. and {Piskunov}, N. and {Kochukhov}, O. and {Heiter}, U. and {Shulyak}, D. and {Rengel}, M. and {Seemann}, U.},
        title = "{CRIRES$^{+}$ transmission spectroscopy of WASP-127 b: Detection of the resolved signatures of a supersonic equatorial jet and cool poles in a hot planet}",
      journal = {\aap},
         year = 2025,
        month = jan,
       volume = {693},
          eid = {A213},
        pages = {A213},
          doi = {10.1051/0004-6361/202450438},
archivePrefix = {arXiv},
       eprint = {2404.12363},
 primaryClass = {astro-ph.EP},
       adsurl = {https://ui.adsabs.harvard.edu/abs/2025A&A...693A.213N}
}

@ARTICLE{2024Maguire,
       author = {{Maguire}, Cathal and {Sedaghati}, Elyar and {Gibson}, Neale P. and {Smette}, Alain and {Pino}, Lorenzo},
        title = "{Assessing methods for telluric removal on atmospheric retrievals of high-resolution optical exoplanetary transmission spectra}",
      journal = {\aap},
         year = 2024,
        month = dec,
       volume = {692},
          eid = {A8},
        pages = {A8},
          doi = {10.1051/0004-6361/202451784},
archivePrefix = {arXiv},
       eprint = {2410.19588},
 primaryClass = {astro-ph.EP},
       adsurl = {https://ui.adsabs.harvard.edu/abs/2024A&A...692A...8M}
}

@BOOK{1995Kurucz,
       author = {{Kurucz}, Robert L. and {Bell}, Barbara},
        title = "{Atomic line list, 1st ed.}",
         year = 1995,
    publisher = {Cambridge},
       adsurl = {https://ui.adsabs.harvard.edu/abs/1995all..book.....K}
}

@ARTICLE{2019McKemmish,
       author = {{McKemmish}, Laura K. and {Masseron}, Thomas and {Hoeijmakers}, H. Jens and {P{\'e}rez-Mesa}, V{\'\i}ctor and {Grimm}, Simon L. and {Yurchenko}, Sergei N. and {Tennyson}, Jonathan},
        title = "{ExoMol molecular line lists - XXXIII. The spectrum of Titanium Oxide}",
      journal = {\mnras},
         year = 2019,
        month = sep,
       volume = {488},
       number = {2},
        pages = {2836-2854},
          doi = {10.1093/mnras/stz1818},
archivePrefix = {arXiv},
       eprint = {1905.04587},
 primaryClass = {astro-ph.SR},
       adsurl = {https://ui.adsabs.harvard.edu/abs/2019MNRAS.488.2836M}
}

@ARTICLE{2024Bowesman,
       author = {{Bowesman}, Charles A. and {Qu}, Qianwei and {McKemmish}, Laura K. and {Yurchenko}, Sergei N. and {Tennyson}, Jonathan},
        title = "{ExoMol line lists - LV: hyperfine-resolved molecular line list for vanadium monoxide ($^{51}$V$^{16}$O)}",
      journal = {\mnras},
         year = 2024,
        month = apr,
       volume = {529},
       number = {2},
        pages = {1321-1332},
          doi = {10.1093/mnras/stae542},
       adsurl = {https://ui.adsabs.harvard.edu/abs/2024MNRAS.529.1321B}
}

@ARTICLE{2015Hoeijmakers,
       author = {{Hoeijmakers}, H.~J. and {de Kok}, R.~J. and {Snellen}, I.~A.~G. and {Brogi}, M. and {Birkby}, J.~L. and {Schwarz}, H.},
        title = "{A search for TiO in the optical high-resolution transmission spectrum of HD 209458b: Hindrance due to inaccuracies in the line database}",
      journal = {\aap},
         year = 2015,
        month = mar,
       volume = {575},
          eid = {A20},
        pages = {A20},
          doi = {10.1051/0004-6361/201424794},
archivePrefix = {arXiv},
       eprint = {1411.6017},
 primaryClass = {astro-ph.EP},
       adsurl = {https://ui.adsabs.harvard.edu/abs/2015A&A...575A..20H}
}

@ARTICLE{2022deRegt,
       author = {{de Regt}, S. and {Kesseli}, A.~Y. and {Snellen}, I.~A.~G. and {Merritt}, S.~R. and {Chubb}, K.~L.},
        title = "{A quantitative assessment of the VO line list: Inaccuracies hamper high-resolution VO detections in exoplanet atmospheres}",
      journal = {\aap},
         year = 2022,
        month = may,
       volume = {661},
          eid = {A109},
        pages = {A109},
          doi = {10.1051/0004-6361/202142683},
archivePrefix = {arXiv},
       eprint = {2203.03585},
 primaryClass = {astro-ph.EP},
       adsurl = {https://ui.adsabs.harvard.edu/abs/2022A&A...661A.109D}
}

@ARTICLE{2025Behr,
       author = {{Behr}, Patrick R. and {France}, Kevin and {Fossati}, Luca and {Koskinen}, Tommi and {Cubillos}, Patricio E. and {Egan}, Arika and {Cauley}, P. Wilson},
        title = "{HST-COS Transit Spectroscopy of KELT-20b: First Detection of Excess Far-ultraviolet Absorption from an Ultrahot Jupiter}",
      journal = {\aj},
         year = 2025,
        month = dec,
       volume = {170},
       number = {6},
          eid = {359},
        pages = {359},
          doi = {10.3847/1538-3881/ae169d},
archivePrefix = {arXiv},
       eprint = {2510.23598},
 primaryClass = {astro-ph.EP},
       adsurl = {https://ui.adsabs.harvard.edu/abs/2025AJ....170..359B}
}

@ARTICLE{2026Bonidie,
       author = {{Bonidie}, Victoria and {Johnson}, Marshall C. and {Wang}, Ji and {Petz}, Sydney and {Kamen}, Jake and {Lenhart}, Calder and {Duck}, Alison and {Badenes}, Carles and {Strassmeier}, Klaus and {Ilyin}, Ilya},
        title = "{PEPSI Investigation, Retrieval, and Atlas of Numerous Giant Atmospheres (PIRANGA). IV. High-resolution Phased-resolved Spectroscopy of the Ultra-hot-Jupiter KELT-20 b}",
      journal = {\aj},
         year = 2026,
        month = jan,
       volume = {171},
       number = {1},
          eid = {34},
        pages = {34},
          doi = {10.3847/1538-3881/ae21be},
archivePrefix = {arXiv},
       eprint = {2511.09720},
 primaryClass = {astro-ph.EP},
       adsurl = {https://ui.adsabs.harvard.edu/abs/2026AJ....171...34B}
}

@ARTICLE{2020bHoeijmakers,
       author = {{Hoeijmakers}, H.~J. and {Seidel}, J.~V. and {Pino}, L. and {Kitzmann}, D. and {Sindel}, J.~P. and {Ehrenreich}, D. and {Oza}, A.~V. and {Bourrier}, V. and {Allart}, R. and {Gebek}, A. and {Lovis}, C. and {Yurchenko}, S.~N. and {Astudillo-Defru}, N. and {Bayliss}, D. and {Cegla}, H. and {Lavie}, B. and {Lendl}, M. and {Melo}, C. and {Murgas}, F. and {Nascimbeni}, V. and {Pepe}, F. and {S{\'e}gransan}, D. and {Udry}, S. and {Wyttenbach}, A. and {Heng}, K.},
        title = "{Hot Exoplanet Atmospheres Resolved with Transit Spectroscopy (HEARTS). IV. A spectral inventory of atoms and molecules in the high-resolution transmission spectrum of WASP-121 b}",
      journal = {\aap},
         year = 2020,
        month = sep,
       volume = {641},
          eid = {A123},
        pages = {A123},
          doi = {10.1051/0004-6361/202038365},
archivePrefix = {arXiv},
       eprint = {2006.11308},
 primaryClass = {astro-ph.EP},
       adsurl = {https://ui.adsabs.harvard.edu/abs/2020A&A...641A.123H}
}

@ARTICLE{2021Borsa,
       author = {{Borsa}, F. and {Allart}, R. and {Casasayas-Barris}, N. and {Tabernero}, H. and {Zapatero Osorio}, M.~R. and {Cristiani}, S. and {Pepe}, F. and {Rebolo}, R. and {Santos}, N.~C. and {Adibekyan}, V. and {Bourrier}, V. and {Demangeon}, O.~D.~S. and {Ehrenreich}, D. and {Pall{\'e}}, E. and {Sousa}, S. and {Lillo-Box}, J. and {Lovis}, C. and {Micela}, G. and {Oshagh}, M. and {Poretti}, E. and {Sozzetti}, A. and {Allende Prieto}, C. and {Alibert}, Y. and {Amate}, M. and {Benz}, W. and {Bouchy}, F. and {Cabral}, A. and {Dekker}, H. and {D'Odorico}, V. and {Di Marcantonio}, P. and {Figueira}, P. and {Genova Santos}, R. and {Gonz{\'a}lez Hern{\'a}ndez}, J.~I. and {Lo Curto}, G. and {Manescau}, A. and {Martins}, C.~J.~A.~P. and {M{\'e}gevand}, D. and {Mehner}, A. and {Molaro}, P. and {Nunes}, N.~J. and {Riva}, M. and {Su{\'a}rez Mascare{\~n}o}, A. and {Udry}, S. and {Zerbi}, F.},
        title = "{Atmospheric Rossiter-McLaughlin effect and transmission spectroscopy of WASP-121b with ESPRESSO}",
      journal = {\aap},
         year = 2021,
        month = jan,
       volume = {645},
          eid = {A24},
        pages = {A24},
          doi = {10.1051/0004-6361/202039344},
archivePrefix = {arXiv},
       eprint = {2011.01245},
 primaryClass = {astro-ph.EP},
       adsurl = {https://ui.adsabs.harvard.edu/abs/2021A&A...645A..24B}
}

@ARTICLE{2021Seidel,
       author = {{Seidel}, J.~V. and {Ehrenreich}, D. and {Allart}, R. and {Hoeijmakers}, H.~J. and {Lovis}, C. and {Bourrier}, V. and {Pino}, L. and {Wyttenbach}, A. and {Adibekyan}, V. and {Alibert}, Y. and {Borsa}, F. and {Casasayas-Barris}, N. and {Cristiani}, S. and {Demangeon}, O.~D.~S. and {Di Marcantonio}, P. and {Figueira}, P. and {Gonz{\'a}lez Hern{\'a}ndez}, J.~I. and {Lillo-Box}, J. and {Martins}, C.~J.~A.~P. and {Mehner}, A. and {Molaro}, P. and {Nunes}, N.~J. and {Palle}, E. and {Pepe}, F. and {Santos}, N.~C. and {Sousa}, S.~G. and {Sozzetti}, A. and {Tabernero}, H.~M. and {Zapatero Osorio}, M.~R.},
        title = "{Into the storm: diving into the winds of the ultra-hot Jupiter WASP-76 b with HARPS and ESPRESSO}",
      journal = {\aap},
         year = 2021,
        month = sep,
       volume = {653},
          eid = {A73},
        pages = {A73},
          doi = {10.1051/0004-6361/202140569},
archivePrefix = {arXiv},
       eprint = {2107.09530},
 primaryClass = {astro-ph.EP},
       adsurl = {https://ui.adsabs.harvard.edu/abs/2021A&A...653A..73S}
}

@ARTICLE{2026Blocker,
       author = {{Bl{\"o}cker}, A. and {Carone}, L. and {Helling}, Ch.},
        title = "{Inhomogeneous magnetic coupling in exoplanets: The stop and go of WASP-18 b's atmospheric flows}",
      journal = {\aap},
         year = 2026,
        month = mar,
       volume = {708},
          eid = {A84},
        pages = {A84},
          doi = {10.1051/0004-6361/202558210},
archivePrefix = {arXiv},
       eprint = {2602.18101},
 primaryClass = {astro-ph.EP},
       adsurl = {https://ui.adsabs.harvard.edu/abs/2026A&A...708A..84B}
}

@ARTICLE{2014Stevenson,
       author = {{Stevenson}, Kevin B. and {D{\'e}sert}, Jean-Michel and {Line}, Michael R. and {Bean}, Jacob L. and {Fortney}, Jonathan J. and {Showman}, Adam P. and {Kataria}, Tiffany and {Kreidberg}, Laura and {McCullough}, Peter R. and {Henry}, Gregory W. and {Charbonneau}, David and {Burrows}, Adam and {Seager}, Sara and {Madhusudhan}, Nikku and {Williamson}, Michael H. and {Homeier}, Derek},
        title = "{Thermal structure of an exoplanet atmosphere from phase-resolved emission spectroscopy}",
      journal = {Science},
         year = 2014,
        month = nov,
       volume = {346},
       number = {6211},
        pages = {838-841},
          doi = {10.1126/science.1256758},
archivePrefix = {arXiv},
       eprint = {1410.2241},
 primaryClass = {astro-ph.EP},
       adsurl = {https://ui.adsabs.harvard.edu/abs/2014Sci...346..838S}
}

@ARTICLE{2021Pepe,
       author = {{Pepe}, F. and {Cristiani}, S. and {Rebolo}, R. and {Santos}, N.~C. and {Dekker}, H. and {Cabral}, A. and {Di Marcantonio}, P. and {Figueira}, P. and {Lo Curto}, G. and {Lovis}, C. and {Mayor}, M. and {M{\'e}gevand}, D. and {Molaro}, P. and {Riva}, M. and {Zapatero Osorio}, M.~R. and {Amate}, M. and {Manescau}, A. and {Pasquini}, L. and {Zerbi}, F.~M. and {Adibekyan}, V. and {Abreu}, M. and {Affolter}, M. and {Alibert}, Y. and {Aliverti}, M. and {Allart}, R. and {Allende Prieto}, C. and {{\'A}lvarez}, D. and {Alves}, D. and {Avila}, G. and {Baldini}, V. and {Bandy}, T. and {Barros}, S.~C.~C. and {Benz}, W. and {Bianco}, A. and {Borsa}, F. and {Bourrier}, V. and {Bouchy}, F. and {Broeg}, C. and {Calderone}, G. and {Cirami}, R. and {Coelho}, J. and {Conconi}, P. and {Coretti}, I. and {Cumani}, C. and {Cupani}, G. and {D'Odorico}, V. and {Damasso}, M. and {Deiries}, S. and {Delabre}, B. and {Demangeon}, O.~D.~S. and {Dumusque}, X. and {Ehrenreich}, D. and {Faria}, J.~P. and {Fragoso}, A. and {Genolet}, L. and {Genoni}, M. and {G{\'e}nova Santos}, R. and {Gonz{\'a}lez Hern{\'a}ndez}, J.~I. and {Hughes}, I. and {Iwert}, O. and {Kerber}, F. and {Knudstrup}, J. and {Landoni}, M. and {Lavie}, B. and {Lillo-Box}, J. and {Lizon}, J.-L. and {Maire}, C. and {Martins}, C.~J.~A.~P. and {Mehner}, A. and {Micela}, G. and {Modigliani}, A. and {Monteiro}, M.~A. and {Monteiro}, M.~J.~P.~F.~G. and {Moschetti}, M. and {Murphy}, M.~T. and {Nunes}, N. and {Oggioni}, L. and {Oliveira}, A. and {Oshagh}, M. and {Pall{\'e}}, E. and {Pariani}, G. and {Poretti}, E. and {Rasilla}, J.~L. and {Rebord{\~a}o}, J. and {Redaelli}, E.~M. and {Santana Tschudi}, S. and {Santin}, P. and {Santos}, P. and {S{\'e}gransan}, D. and {Schmidt}, T.~M. and {Segovia}, A. and {Sosnowska}, D. and {Sozzetti}, A. and {Sousa}, S.~G. and {Span{\`o}}, P. and {Su{\'a}rez Mascare{\~n}o}, A. and {Tabernero}, H. and {Tenegi}, F. and {Udry}, S. and {Zanutta}, A.},
        title = "{ESPRESSO at VLT. On-sky performance and first results}",
      journal = {\aap},
         year = 2021,
        month = jan,
       volume = {645},
          eid = {A96},
        pages = {A96},
          doi = {10.1051/0004-6361/202038306},
archivePrefix = {arXiv},
       eprint = {2010.00316},
 primaryClass = {astro-ph.IM},
       adsurl = {https://ui.adsabs.harvard.edu/abs/2021A&A...645A..96P}
}

@ARTICLE{2018Bell,
       author = {{Bell}, Taylor J. and {Cowan}, Nicolas B.},
        title = "{Increased Heat Transport in Ultra-hot Jupiter Atmospheres through H$_{2}$ Dissociation and Recombination}",
      journal = {\apjl},
         year = 2018,
        month = apr,
       volume = {857},
       number = {2},
          eid = {L20},
        pages = {L20},
          doi = {10.3847/2041-8213/aabcc8},
archivePrefix = {arXiv},
       eprint = {1802.07725},
 primaryClass = {astro-ph.EP},
       adsurl = {https://ui.adsabs.harvard.edu/abs/2018ApJ...857L..20B}
}

@ARTICLE{2015Ryabchikova,
       author = {{Ryabchikova}, T. and {Piskunov}, N. and {Kurucz}, R.~L. and {Stempels}, H.~C. and {Heiter}, U. and {Pakhomov}, Yu and {Barklem}, P.~S.},
        title = "{A major upgrade of the VALD database}",
      journal = {\physscr},
         year = 2015,
        month = may,
       volume = {90},
       number = {5},
          eid = {054005},
        pages = {054005},
          doi = {10.1088/0031-8949/90/5/054005},
       adsurl = {https://ui.adsabs.harvard.edu/abs/2015PhyS...90e4005R}
}

@ARTICLE{2025Seidel,
       author = {{Seidel}, Julia V. and {Prinoth}, Bibiana and {Pino}, Lorenzo and {dos Santos}, Leonardo A. and {Chakraborty}, Hritam and {Parmentier}, Vivien and {Sedaghati}, Elyar and {Wardenier}, Joost P. and {Farret Jentink}, Casper and {Zapatero Osorio}, Maria Rosa and {Allart}, Romain and {Ehrenreich}, David and {Lendl}, Monika and {Roccetti}, Giulia and {Damasceno}, Yuri and {Bourrier}, Vincent and {Lillo-Box}, Jorge and {Hoeijmakers}, H. Jens and {Pall{\'e}}, Enric and {Santos}, Nuno and {Su{\'a}rez Mascare{\~n}o}, Alejandro and {Sousa}, Sergio G. and {Tabernero}, Hugo M. and {Pepe}, Francesco A.},
        title = "{Vertical structure of an exoplanet's atmospheric jet stream}",
      journal = {Nature},
         year = 2025,
        month = mar,
       volume = {639},
       number = {8056},
        pages = {902-908},
          doi = {10.1038/s41586-025-08664-1},
archivePrefix = {arXiv},
       eprint = {2502.12261},
 primaryClass = {astro-ph.EP},
       adsurl = {https://ui.adsabs.harvard.edu/abs/2025Natur.639..902S}
}

@ARTICLE{2022Cont,
       author = {{Cont}, D. and {Yan}, F. and {Reiners}, A. and {Nortmann}, L. and {Molaverdikhani}, K. and {Pall{\'e}}, E. and {Stangret}, M. and {Henning}, Th. and {Ribas}, I. and {Quirrenbach}, A. and {Caballero}, J.~A. and {Zapatero Osorio}, M.~R. and {Amado}, P.~J. and {Aceituno}, J. and {Casasayas-Barris}, N. and {Czesla}, S. and {Kaminski}, A. and {L{\'o}pez-Puertas}, M. and {Montes}, D. and {Morales}, J.~C. and {Morello}, G. and {Nagel}, E. and {S{\'a}nchez-L{\'o}pez}, A. and {Sedaghati}, E. and {Zechmeister}, M.},
        title = "{Silicon in the dayside atmospheres of two ultra-hot Jupiters}",
      journal = {\aap},
         year = 2022,
        month = jan,
       volume = {657},
          eid = {L2},
        pages = {L2},
          doi = {10.1051/0004-6361/202142776},
archivePrefix = {arXiv},
       eprint = {2112.10461},
 primaryClass = {astro-ph.EP},
       adsurl = {https://ui.adsabs.harvard.edu/abs/2022A&A...657L...2C}
}

@ARTICLE{2023Gandhi,
       author = {{Gandhi}, Siddharth and {Kesseli}, Aurora and {Zhang}, Yapeng and {Louca}, Amy and {Snellen}, Ignas and {Brogi}, Matteo and {Miguel}, Yamila and {Casasayas-Barris}, N{\'u}ria and {Pelletier}, Stefan and {Landman}, Rico and {Maguire}, Cathal and {Gibson}, Neale P.},
        title = "{Retrieval Survey of Metals in Six Ultrahot Jupiters: Trends in Chemistry, Rain-out, Ionization, and Atmospheric Dynamics}",
      journal = {\apj},
         year = 2023,
        month = jun,
       volume = {165},
       number = {6},
          eid = {242},
        pages = {242},
          doi = {10.3847/1538-3881/accd65},
archivePrefix = {arXiv},
       eprint = {2305.17228},
 primaryClass = {astro-ph.EP},
       adsurl = {https://ui.adsabs.harvard.edu/abs/2023AJ....165..242G}
}

@ARTICLE{2002Showman,
       author = {{Showman}, A.~P. and {Guillot}, T.},
        title = "{Atmospheric circulation and tides of ``51 Pegasus b-like'' planets}",
      journal = {\aap},
         year = 2002,
        month = apr,
       volume = {385},
        pages = {166-180},
          doi = {10.1051/0004-6361:20020101},
archivePrefix = {arXiv},
       eprint = {astro-ph/0202236},
 primaryClass = {astro-ph},
       adsurl = {https://ui.adsabs.harvard.edu/abs/2002A&A...385..166S}
}

@ARTICLE{2019Lothringer,
       author = {{Lothringer}, Joshua D. and {Barman}, Travis},
        title = "{The Influence of Host Star Spectral Type on Ultra-hot Jupiter Atmospheres}",
      journal = {\apj},
         year = 2019,
        month = may,
       volume = {876},
       number = {1},
          eid = {69},
        pages = {69},
          doi = {10.3847/1538-4357/ab1485},
archivePrefix = {arXiv},
       eprint = {1903.12183},
 primaryClass = {astro-ph.EP},
       adsurl = {https://ui.adsabs.harvard.edu/abs/2019ApJ...876...69L}
}

@ARTICLE{2021Parmentier,
       author = {{Parmentier}, Vivien and {Showman}, Adam P. and {Fortney}, Jonathan J.},
        title = "{The cloudy shape of hot Jupiter thermal phase curves}",
      journal = {\mnras},
         year = 2021,
        month = jan,
       volume = {501},
       number = {1},
        pages = {78-108},
          doi = {10.1093/mnras/staa3418},
archivePrefix = {arXiv},
       eprint = {2010.06934},
 primaryClass = {astro-ph.EP},
       adsurl = {https://ui.adsabs.harvard.edu/abs/2021MNRAS.501...78P}
}

@ARTICLE{2024Lam,
       author = {{Lam}, M.~B. and {Hoeijmakers}, H.~J. and {Prinoth}, B. and {Thorsbro}, B.},
        title = "{Secrets in the shadow: High precision stellar abundances of fast-rotating A-type exoplanet host stars through transit spectroscopy}",
      journal = {\aap},
         year = 2024,
        month = nov,
       volume = {691},
          eid = {A141},
        pages = {A141},
          doi = {10.1051/0004-6361/202450624},
archivePrefix = {arXiv},
       eprint = {2409.15951},
 primaryClass = {astro-ph.EP},
       adsurl = {https://ui.adsabs.harvard.edu/abs/2024A&A...691A.141L}
}

@ARTICLE{2012Perna,
       author = {{Perna}, Rosalba and {Heng}, Kevin and {Pont}, Fr{\'e}d{\'e}ric},
        title = "{The Effects of Irradiation on Hot Jovian Atmospheres: Heat Redistribution and Energy Dissipation}",
      journal = {\apj},
         year = 2012,
        month = may,
       volume = {751},
       number = {1},
          eid = {59},
        pages = {59},
          doi = {10.1088/0004-637X/751/1/59},
archivePrefix = {arXiv},
       eprint = {1201.5391},
 primaryClass = {astro-ph.EP},
       adsurl = {https://ui.adsabs.harvard.edu/abs/2012ApJ...751...59P}
}

@ARTICLE{2023Coulombe,
       author = {{Coulombe}, Louis-Philippe and {Benneke}, Bj{\"o}rn and {Challener}, Ryan and {Piette}, Anjali A.~A. and {Wiser}, Lindsey S. and {Mansfield}, Megan and {MacDonald}, Ryan J. and {Beltz}, Hayley and {Feinstein}, Adina D. and {Radica}, Michael and {Savel}, Arjun B. and {Dos Santos}, Leonardo A. and {Bean}, Jacob L. and {Parmentier}, Vivien and {Wong}, Ian and {Rauscher}, Emily and {Komacek}, Thaddeus D. and {Kempton}, Eliza M.-R. and {Tan}, Xianyu and {Hammond}, Mark and {Lewis}, Neil T. and {Line}, Michael R. and {Lee}, Elspeth K.~H. and {Shivkumar}, Hinna and {Crossfield}, Ian J.~M. and {Nixon}, Matthew C. and {Rackham}, Benjamin V. and {Wakeford}, Hannah R. and {Welbanks}, Luis and {Zhang}, Xi and {Batalha}, Natalie M. and {Berta-Thompson}, Zachory K. and {Changeat}, Quentin and {D{\'e}sert}, Jean-Michel and {Espinoza}, N{\'e}stor and {Goyal}, Jayesh M. and {Harrington}, Joseph and {Knutson}, Heather A. and {Kreidberg}, Laura and {L{\'o}pez-Morales}, Mercedes and {Shporer}, Avi and {Sing}, David K. and {Stevenson}, Kevin B. and {Aggarwal}, Keshav and {Ahrer}, Eva-Maria and {Alam}, Munazza K. and {Bell}, Taylor J. and {Blecic}, Jasmina and {Caceres}, Claudio and {Carter}, Aarynn L. and {Casewell}, Sarah L. and {Crouzet}, Nicolas and {Cubillos}, Patricio E. and {Decin}, Leen and {Fortney}, Jonathan J. and {Gibson}, Neale P. and {Heng}, Kevin and {Henning}, Thomas and {Iro}, Nicolas and {Kendrew}, Sarah and {Lagage}, Pierre-Olivier and {Leconte}, J{\'e}r{\'e}my and {Lendl}, Monika and {Lothringer}, Joshua D. and {Mancini}, Luigi and {Mikal-Evans}, Thomas and {Molaverdikhani}, Karan and {Nikolov}, Nikolay K. and {Ohno}, Kazumasa and {Palle}, Enric and {Piaulet}, Caroline and {Redfield}, Seth and {Roy}, Pierre-Alexis and {Tsai}, Shang-Min and {Venot}, Olivia and {Wheatley}, Peter J.},
        title = "{A broadband thermal emission spectrum of the ultra-hot Jupiter WASP-18b}",
      journal = {\nat},
         year = 2023,
        month = aug,
       volume = {620},
       number = {7973},
        pages = {292-298},
          doi = {10.1038/s41586-023-06230-1},
archivePrefix = {arXiv},
       eprint = {2301.08192},
 primaryClass = {astro-ph.EP},
       adsurl = {https://ui.adsabs.harvard.edu/abs/2023Natur.620..292C}
}

@ARTICLE{2016Komacek,
       author = {{Komacek}, Thaddeus D. and {Showman}, Adam P.},
        title = "{Atmospheric Circulation of Hot Jupiters: Dayside-Nightside Temperature Differences}",
      journal = {\apj},
         year = 2016,
        month = apr,
       volume = {821},
       number = {1},
          eid = {16},
        pages = {16},
          doi = {10.3847/0004-637X/821/1/16},
archivePrefix = {arXiv},
       eprint = {1601.00069},
 primaryClass = {astro-ph.EP},
       adsurl = {https://ui.adsabs.harvard.edu/abs/2016ApJ...821...16K}
}

@ARTICLE{2024Roth,
       author = {{Roth}, Alexander and {Parmentier}, Vivien and {Hammond}, Mark},
        title = "{Hot Jupiter diversity and the onset of TiO/VO revealed by a large grid of non-grey global circulation models}",
      journal = {\mnras},
         year = 2024,
        month = jun,
       volume = {531},
       number = {1},
        pages = {1056-1083},
          doi = {10.1093/mnras/stae984},
archivePrefix = {arXiv},
       eprint = {2404.09626},
 primaryClass = {astro-ph.EP},
       adsurl = {https://ui.adsabs.harvard.edu/abs/2024MNRAS.531.1056R}
}

@ARTICLE{2019Arcangeli,
       author = {{Arcangeli}, Jacob and {D{\'e}sert}, Jean-Michel and {Parmentier}, Vivien and {Stevenson}, Kevin B. and {Bean}, Jacob L. and {Line}, Michael R. and {Kreidberg}, Laura and {Fortney}, Jonathan J. and {Showman}, Adam P.},
        title = "{Climate of an ultra hot Jupiter. Spectroscopic phase curve of WASP-18b with HST/WFC3}",
      journal = {\aap},
         year = 2019,
        month = may,
       volume = {625},
          eid = {A136},
        pages = {A136},
          doi = {10.1051/0004-6361/201834891},
archivePrefix = {arXiv},
       eprint = {1904.02069},
 primaryClass = {astro-ph.EP},
       adsurl = {https://ui.adsabs.harvard.edu/abs/2019A&A...625A.136A}
}

@ARTICLE{2013Batygin,
       author = {{Batygin}, Konstantin and {Stanley}, Sabine and {Stevenson}, David J.},
        title = "{Magnetically Controlled Circulation on Hot Extrasolar Planets}",
      journal = {\apj},
         year = 2013,
        month = oct,
       volume = {776},
       number = {1},
          eid = {53},
        pages = {53},
          doi = {10.1088/0004-637X/776/1/53},
archivePrefix = {arXiv},
       eprint = {1307.8038},
 primaryClass = {astro-ph.EP},
       adsurl = {https://ui.adsabs.harvard.edu/abs/2013ApJ...776...53B}
}

@ARTICLE{2001Borysow,
       author = {{Borysow}, Aleksandra and {Jorgensen}, Uffe G. and {Fu}, Yi},
        title = "{High-temperature (1000-7000 K) collision-induced absorption of H''2 pairs computed from the first principles, with application to cool and dense stellar atmospheres}",
      journal = {\jqsrt},
         year = 2001,
        month = feb,
       volume = {68},
        pages = {235-255},
          doi = {10.1016/S0022-4073(00)00023-6},
       adsurl = {https://ui.adsabs.harvard.edu/abs/2001JQSRT..68..235B}
}

@BOOK{2008Gray,
       author = {{Gray}, David F.},
        title = "{The Observation and Analysis of Stellar Photospheres, 3rd ed.}",
         year = 2008,
         publisher = "{Cambridge University Press}",
       adsurl = {https://ui.adsabs.harvard.edu/abs/2008oasp.book.....G}
      
}

@ARTICLE{2018Komacek,
       author = {{Komacek}, Thaddeus D. and {Tan}, Xianyu},
        title = "{Effects of Dissociation/Recombination on the Day-Night Temperature Contrasts of Ultra-hot Jupiters}",
      journal = {Research Notes of the American Astronomical Society},
         year = 2018,
        month = may,
       volume = {2},
       number = {2},
          eid = {36},
        pages = {36},
          doi = {10.3847/2515-5172/aac5e7},
archivePrefix = {arXiv},
       eprint = {1805.07415},
 primaryClass = {astro-ph.EP},
       adsurl = {https://ui.adsabs.harvard.edu/abs/2018RNAAS...2...36K}
}

@ARTICLE{2021Bell,
       author = {{Bell}, Taylor J. and {Dang}, Lisa and {Cowan}, Nicolas B. and {Bean}, Jacob and {D{\'e}sert}, Jean-Michel and {Fortney}, Jonathan J. and {Keating}, Dylan and {Kempton}, Eliza and {Kreidberg}, Laura and {Line}, Michael R. and {Mansfield}, Megan and {Parmentier}, Vivien and {Stevenson}, Kevin B. and {Swain}, Mark and {Zellem}, Robert T.},
        title = "{A comprehensive reanalysis of Spitzer's 4.5 {\ensuremath{\mu}}m phase curves, and the phase variations of the ultra-hot Jupiters MASCARA-1b and KELT-16b}",
      journal = {\mnras},
         year = 2021,
        month = jul,
       volume = {504},
       number = {3},
        pages = {3316-3337},
          doi = {10.1093/mnras/stab1027},
archivePrefix = {arXiv},
       eprint = {2010.00687},
 primaryClass = {astro-ph.EP},
       adsurl = {https://ui.adsabs.harvard.edu/abs/2021MNRAS.504.3316B}
}

@ARTICLE{2025Prinoth,
       author = {{Prinoth}, B. and {Seidel}, J.~V. and {Hoeijmakers}, H.~J. and {Morris}, B.~M. and {Baratella}, M. and {Borsato}, N.~W. and {Damasceno}, Y.~C. and {Parmentier}, V. and {Kitzmann}, D. and {Sedaghati}, E. and {Pino}, L. and {Borsa}, F. and {Allart}, R. and {Santos}, N. and {Steiner}, M. and {Su{\'a}rez Mascare{\~n}o}, A. and {Tabernero}, H. and {Zapatero Osorio}, M.~R.},
        title = "{Titanium chemistry of WASP-121 b with ESPRESSO in 4-UT mode}",
      journal = {\aap},
         year = 2025,
        month = feb,
       volume = {694},
          eid = {A284},
        pages = {A284},
          doi = {10.1051/0004-6361/202452405},
archivePrefix = {arXiv},
       eprint = {2502.12262},
 primaryClass = {astro-ph.EP},
       adsurl = {https://ui.adsabs.harvard.edu/abs/2025A&A...694A.284P}
}

@ARTICLE{1962Dalgarno,
       author = {{Dalgarno}, A. and {Williams}, D.~A.},
        title = "{Rayleigh Scattering by Molecular Hydrogen.}",
      journal = {\apj},
         year = 1962,
        month = sep,
       volume = {136},
        pages = {690-692},
          doi = {10.1086/147428},
       adsurl = {https://ui.adsabs.harvard.edu/abs/1962ApJ...136..690D}
}

@ARTICLE{1965Chan,
       author = {{Chan}, Y.~M. and {Dalgarno}, A.},
        title = "{The refractive index of helium}",
      journal = {Proceedings of the Physical Society},
         year = 1965,
        month = feb,
       volume = {85},
       number = {2},
        pages = {227-230},
          doi = {10.1088/0370-1328/85/2/304},
       adsurl = {https://ui.adsabs.harvard.edu/abs/1965PPS....85..227C}
}

@ARTICLE{1988Borysow,
       author = {{Borysow}, Jacek and {Frommhold}, Lothar and {Birnbaum}, George},
        title = "{Collision-induced Rototranslational Absorption Spectra of H 2-He Pairs at Temperatures from 40 to 3000 K}",
      journal = {\apj},
         year = 1988,
        month = mar,
       volume = {326},
        pages = {509},
          doi = {10.1086/166112},
       adsurl = {https://ui.adsabs.harvard.edu/abs/1988ApJ...326..509B}
}

@ARTICLE{2026Seidel,
       author = {{Seidel}, Julia V. and {Parmentier}, Vivien and {Prinoth}, Bibiana and {Hood}, Thea and {Mehta}, Nishil and {De Lia}, Valentin and {Batygin}, Konstantin and {Guillot}, Tristan and {Van den Broeck}, Ragnar and {Beltz}, Hayley and {Thorsbro}, Brian and {Debras}, Florian and {Koll}, Daniel D.~B. and {Komacek}, Thaddeus D. and {Rauscher}, Emily and {Pino}, Lorenzo and {Brogi}, Matteo and {Wardenier}, Joost P. and {Bean}, Jacob L. and {Benneke}, Bj{\"o}rn and {D{\'e}sert}, Jean-Michel L.~B. and {Drake}, Pablo and {Gandhi}, Siddharth and {Hammond}, Mark and {Kasper}, David and {Line}, Michael R. and {Lee}, Elspeth K.~H. and {Pelletier}, Stefan and {Seifahrt}, Andreas and {Simonnin}, Adrien and {Smith}, Peter C.~B. and {Stevenson}, Kevin B.},
        title = "{Magnetic field strengths of hot giant exoplanets consistent with Solar System values}",
      journal = {Nature Astronomy},
         year = 2026,
        month = aug,
       volume = {10},
        pages = {1145-1156},
          doi = {10.1038/s41550-026-02870-1},
 primaryClass = {astro-ph.EP},
       adsurl = {https://ui.adsabs.harvard.edu/abs/2026NatAs..10.1145S}
}

@ARTICLE{1996Freytag,
       author = {{Freytag}, B. and {Ludwig}, H.-G. and {Steffen}, M.},
        title = "{Hydrodynamical models of stellar convection. The role of overshoot in DA white dwarfs, A-type stars, and the Sun.}",
      journal = {\aap},
         year = 1996,
        month = sep,
       volume = {313},
        pages = {497-516},
       adsurl = {https://ui.adsabs.harvard.edu/abs/1996A&A...313..497F}
}

@ARTICLE{2026Borsato,
       author = {{Borsato}, N.~W. and {Thorsbro}, B. and {Hoeijmakers}, H.~J. and {Zucker}, D.~B. and {Pelletier}, S. and {Prinoth}, B.},
        title = "{Sorting a mess: I. Addressing the velocity-axis correlation of cross-correlation functions: A census of atomic and ionised species in KELT-9b's atmosphere}",
      journal = {\aap},
         year = 2026,
        month = oct,
       volume = {714},
          eid = {A412},
        pages = {A412},
          doi = {10.1051/0004-6361/202556732},
       adsurl = {https://ui.adsabs.harvard.edu/abs/2026A&A...714A.412B}
}

@ARTICLE{2022Borsa,
       author = {{Borsa}, F. and {Giacobbe}, P. and {Bonomo}, A.~S. and {Brogi}, M. and {Pino}, L. and {Fossati}, L. and {Lanza}, A.~F. and {Nascimbeni}, V. and {Sozzetti}, A. and {Amadori}, F. and {Benatti}, S. and {Biazzo}, K. and {Bignamini}, A. and {Boschin}, W. and {Claudi}, R. and {Cosentino}, R. and {Covino}, E. and {Desidera}, S. and {Fiorenzano}, A.~F.~M. and {Guilluy}, G. and {Harutyunyan}, A. and {Maggio}, A. and {Maldonado}, J. and {Mancini}, L. and {Micela}, G. and {Molinari}, E. and {Molinaro}, M. and {Pagano}, I. and {Pedani}, M. and {Piotto}, G. and {Poretti}, E. and {Rainer}, M. and {Scandariato}, G. and {Stoev}, H.},
        title = "{The GAPS Programme at TNG. XXXIII. HARPS-N detects multiple atomic species in emission from the dayside of KELT-20b}",
      journal = {\aap},
         year = 2022,
        month = jul,
       volume = {663},
          eid = {A141},
        pages = {A141},
          doi = {10.1051/0004-6361/202142768},
archivePrefix = {arXiv},
       eprint = {2204.04948},
 primaryClass = {astro-ph.EP},
       adsurl = {https://ui.adsabs.harvard.edu/abs/2022A&A...663A.141B}
}

\onecolumn
\begin{appendix}

\section{The KELT-20 system}

\begin{table*}[h]
\caption{KELT-20 and KELT-20b parameters.}
\centering
\begin{threeparttable}
\begin{tabular}{lcll}
\hline
\hline
        \multicolumn{4}{c}{KELT-20} \\
        Parameter & Value & Unit & Reference \\ \hline
        HD entry & HD 185603 & ... & \citet{1923Cannon}\\
        RA (J2000) & 19:38:38.73   & ... & \citet{2017Lund}\\
        Dec (J2000) & +31:13:09.2  & ... & \citet{2017Lund}\\
        Stellar Radius $R_s$ & $1.561^{+0.058}_{-0.064}$ & $R_\odot$ & \citet{2017Lund}\\
        Effective temperature $T_\mathrm{eff}$ & $8730^{+250}_{-260}$ & K& \citet{2017Lund} \\
        Spectral type & A2 V & ... & \citet{2017Lund} \\
        Systemic radial velocity $\gamma$ & -24.6 $\pm$ 0.7 & km\,s$^{-1}$ & \citet{2026Seidel, 1996Freytag} \\ 
        1$^\mathrm{st}$ limb darkening coefficient $u_1$ & 0.2752 & ... & \citet{2022Patel} \\ 
        2$^\mathrm{nd}$ limb darkening coefficient $u_2$& 0.3179 & ... & \citet{2022Patel} \\ 
        Projected rotational velocity $V\sin(i)$ & 116.49 $\pm$ 0.08& km\,s$^{-1}$ & \citet{2026Seidel}  \\ 
        \hline
        \multicolumn{4}{c}{KELT-20b} \\
        Parameter & Value & Unit & Reference \\ \hline
        Transit Depth $(R_p / R_s)^2$ & 0.11440 $\pm$ 0.00062 & ... & \citet{2023Kokori} \\
        Radius $R_p$ & $1.735^{+0.070}_{-0.075}$& $R_\mathrm{Jup}$& \citet{2017Lund} \\
        Equilibrium temperature $T_\mathrm{eq}$ & 2262$\pm$73& K & \citet{2017Lund}\\
        Mass $M_p$ & $2.16^{+0.21}_{-0.22}$ & $M_\mathrm{Jup}$ & \citet{2023Gandhi} \\
        Epoch of the transit midpoint & 2459393.03066 & BJD$_\mathrm{TDB}$& \citet{2023Kokori}\\
        Duration of the transit $T_{14}$ & $3.57^{+0.0218}_{-0.0211}$ & h & \citet{2017Lund} \\
        Period $P$ & 3.47410042$\pm$0.00000022 & d & \citet{2023Kokori}\\
        Semi-Major axis $a$ & $0.0542^{+0.0014}_{-0.0021}$ & au  & \citet{2017Lund} \\
        Inclination $i$ & $86.12^{+0.28}_{-0.27}$ & deg & \citet{2017Lund} \\
        Obliquity $\lambda$ & $0.03\pm 0.01$ & deg & \citet{2026Seidel}  \\

\hline
\end{tabular}
\end{threeparttable}
\label{tab:KELT_param}
\end{table*}

\section{Estimation of the correlations in the detection maps}
\label{App:Correlations_Kp_vsys}

The estimation of the noise in a $K_p-v_\mathrm{sys}$ map is usually done by computing the standard deviation of a region far from the expected signal, and then the division by this value normalizes the map in $\sigma$ significance, as shown for example in \citet{2025Simonnin}. The main issue of this method is that points close to each other are actually highly correlated, and not drawn from a random normal distribution. Thus, the $\sigma$ value tend to be overestimated since correlations lower the standard deviation of a set of points. Moreover, the final value highly depends on the size and position of the box, showing that it is not a robust method. We present here our normalization method, highly inspired by the previous works of \citet{2020bHoeijmakers} and \citet{2022Prinoth}.

The basic idea of $K_p-v_\mathrm{sys}$ maps is to integrate the signal of the CCF over multiple trajectories of the planet in order to find the best fit value. The integration is performed over many orbital phases, after interpolation of the CCF to the expected velocity of the planet. Thus, two trajectories in the $K_p-v_\mathrm{sys}$ maps can have different values due to interpolation, while sampling the exact same pixels. Therefore, our goal is to tell which trajectories in the map are actually sampling different pixels of the CCFs.

\begin{figure}
    \sidecaption
    \includegraphics[width=0.7\linewidth]{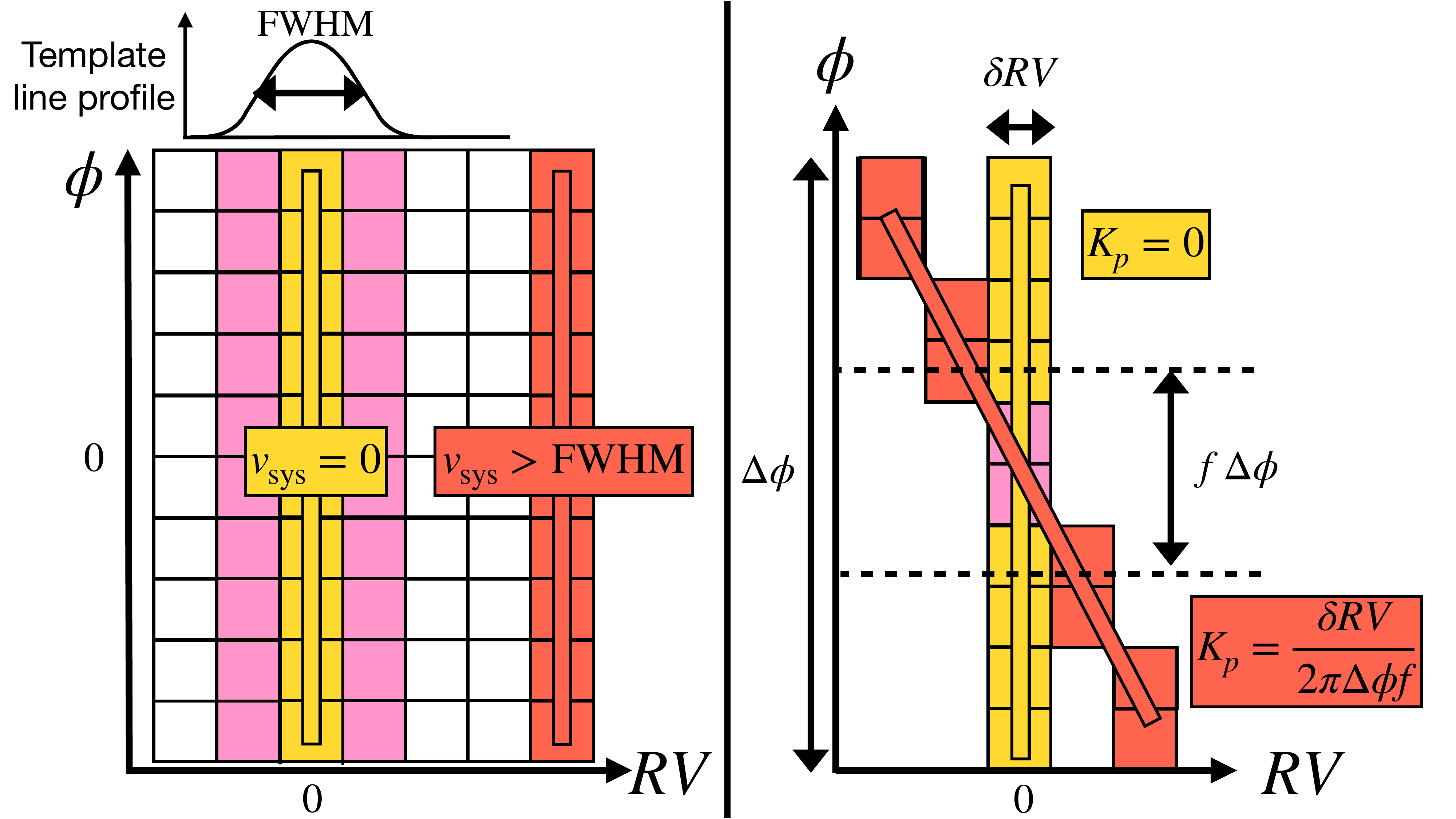}
    \caption{Estimation of the correlated trajectories when computing a $K_p-v_\mathrm{sys}$ map. \textit{Left :} Correlation in $v_\mathrm{sys}$ due to the line broadening of the template. The reference trajectory in yellow is correlated to the pink CCF pixels. However, the red trajectory is far from the centre of the line profile in the velocity space, therefore it is not correlated to the reference. \textit{Right :} Correlation in $K_p$ due to the geometry of the trajectories. The $K_p=0$ yellow trajectory and $K_p < 0$ red trajectory are correlated since they both integrate a few similar pixels, represented in pink. We can estimate the fraction $f$ of pixels correlated and the associated $K_p$ by considering which slope crosses the pixel located in the neighbour column of the reference trajectory. }
    \label{fig:Kp_vsys_correlations}
\end{figure}

The role of $v_\mathrm{sys}$ is to shift the entire trajectory by a constant radial velocity, as shown in the left panel of Fig.~\ref{fig:Kp_vsys_correlations}. Consequently, we would like to know to what extent are radial velocity bins of the CCFs correlated between each other. This is given by the width of the spectral lines of the template used to perform the cross-correlation. In our case, the $\mathrm{FWHM}$ of each line is at least $\mathrm{FWHM}_{MX}=  3.62$\,km\,s$^{-1}$, due to the spectral broadening used to match the one of MAROON-X. However, higher $\mathrm{FWHM}$ can be achieved for intense lines such as the Na doublet, or Ca+ triplet. In order to take these wide lines into account, we therefore choose to sample this parameter by $\Delta v_\mathrm{sys} = 7.5 \; \mathrm{km\,s^{-1}} \gtrsim 2 \;\mathrm{FWHM}_{MX}$. This sampling step is independent on any chosen resolution.

The dependency on $K_p$ can be estimated using the reasonable assumption that the radial velocity of the planet is linearly varying as a function of the orbital phase. As shown in the right panel of Fig.~\ref{fig:Kp_vsys_correlations}, the trajectory in the $(v, \phi)$ space is a straight line parametrized by $v_p =  2\pi \, K_p \,\phi + v_\mathrm{sys}$. Therefore, varying $K_p$ is equivalent to a rotation of the line. If we assume that $\delta RV$ is the resolution of the CCF, $K_p$ needs to be increased by $\frac{\delta RV}{2\pi \phi_{\max}}$ so that the last value is interpolated to a different pixel. We can generalise this idea, and find that: 
$$\Delta K_p = \frac{1}{1-f} \frac{\delta RV}{2\pi (\phi_{\max} - \phi_{\min})}$$ if we want a fraction $f\in[0,1]$ of the pixels not to be correlated to our reference trajectory. Therefore, $\Delta K_p$ is actually depending on the resolution of the CCF. In our case, we considered a fraction $f=0.8$, $\delta RV = 1$\,km\,s$^{-1}$ and $\phi_{\max}= - \phi_{\min} = 0.027 $, leading to $\Delta K_p \approx 15 $\,km\,s$^{-1}$.

\begin{figure}
    \centering
    \includegraphics[width=0.9\linewidth]{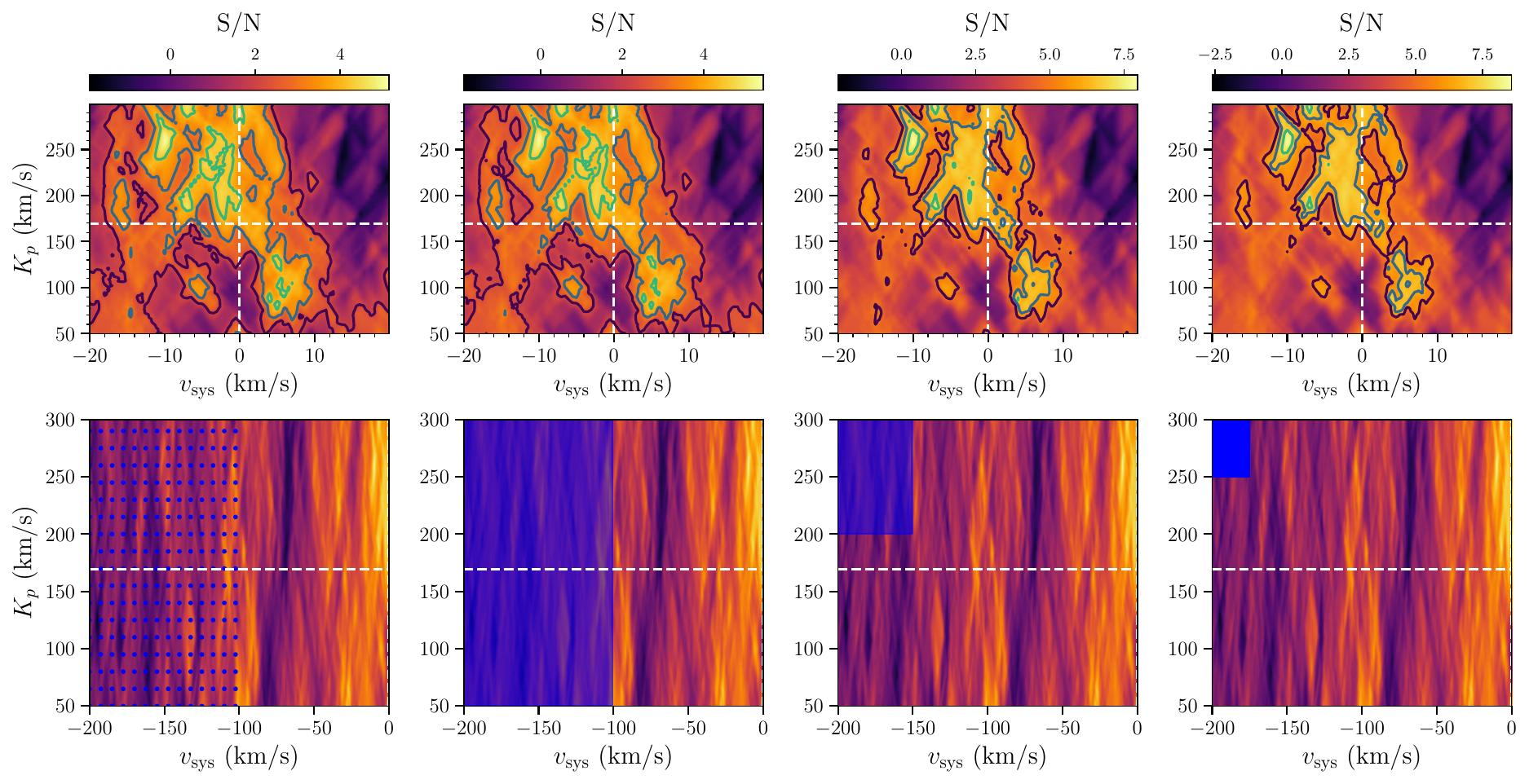}
    \caption{Impact of the sampling method on the $\sigma$ estimation. Top panels show $K_p-v_\mathrm{sys}$ of VO associated with the normalisation computed using the standard deviation of the set of points represented on the bottom panels. Contours show the $1,2,3\sigma$ regions from the maximum S/N of the map. Starting from the left, the first column shows the S/N using the sampling method used in this work. Second, third and fourth panels show the results without sampling, using increasingly small regions of the map.}
    \label{fig:sampling_comparison}
\end{figure}

Fig.~\ref{fig:sampling_comparison} provides a comparison between the different normalization methods. If we consider large contiguous regions, both the sampling method and the box method are agreeing. However, if we decrease the size the box, the S/N is overestimated. As shown in Fig.~\ref{fig:sampling_comparison}, a tentative detection can be interpreted as a detection if we do not choose wisely the size of the box. Therefore, it is crucial not to choose normalization boxes that are too small, so that the S/N of the detections are not overestimated. This shows that there is a clear correlated noise in the map, and that sampling methods provide the most accurate estimations of the S/N of detected species.

\section{Comparison of the different types of contribution functions }
\label{App:Contrib_functions}

Contribution functions are a way of describing quantitatively which pressure layers lead to the observed absorption/emission when doing radiative transfer. In this section, we compare three  methods that allow to build these functions, and test whether they are reliable when cross-correlation is applied to the spectroscopic data. Indeed, there is no prescribed method to build a wavelength-integrated contribution function that combines each spectral line. The first and second methods are relatively similar. We first compute a reference spectrum, assuming an isothermal $P$-$T$ profile at equilibrium chemistry. Then, we successively compute one spectrum for each pressure layer, where all parameters are the same, except that the density of the layer is set to zero \citep{2019Molliere}. Finally, we compute the CCF between the reference spectrum and each one of the zero-density spectrum. Variations of the cross-correlation indicate that the layer probed is contributing to the total cross-correlation. The second method is very similar, except that instead of setting the density of the layer to zero, we Doppler shift the species opacity of the layer in order to decorrelate its contribution. 

\begin{figure}
    \centering
    \includegraphics[width=0.48\linewidth]{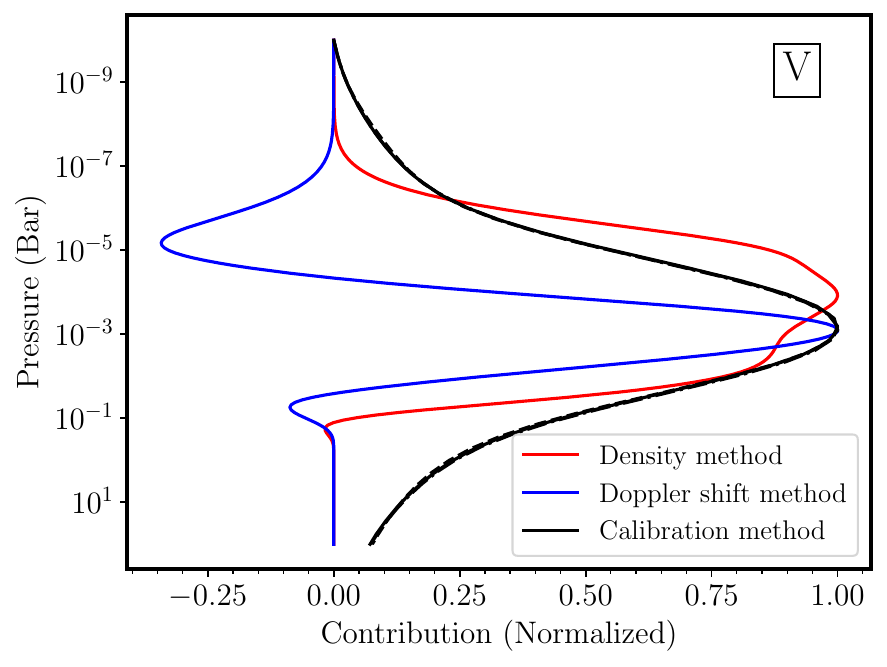}
    \includegraphics[width=0.48\linewidth]{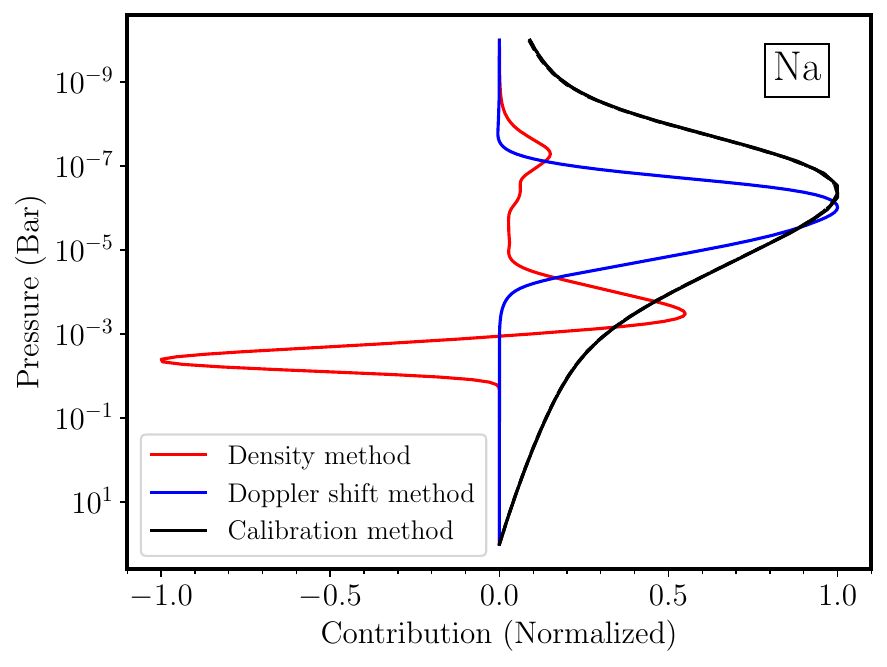}
    \caption{Comparison of the three different methods for evaluating contribution functions, for the two species V and Na. The red, blue, and black lines respectively show the methods that uses variations of density, variations of Doppler shift, and the full calibrated wind shear curve. In addition, solid, dashed, and dotted black curves show the contribution assuming different calibration profiles, respectively -50\,km\,s$^{-1}$ to 0\,km\,s$^{-1}$, 0\,km\,s$^{-1}$ to -50\,km\,s$^{-1}$, and -30\,km\,s$^{-1}$ to 20\,km\,s$^{-1}$. }
    \label{fig:contrib_comparison}
\end{figure}

The third method is the one that we introduce in this work. Instead of computing one spectrum for each pressure layer, we probe all layers at once by setting a gradient of velocity inside the 1D atmosphere. To this purpose, we apply a Doppler shift to the opacity table following a known calibration wind shear curve (red curve in Fig.\ref{fig:contribution_func}). The wind calibration curve can be either increasing or decreasing as a function of pressure, can assume negative or positive velocities, but must be monotonous. If the calibration is conform to this assumption, the peak of the curve will be insensitive to the chosen profile (solid, dashed and dotted-dashed black curves in Fig.~\ref{fig:contrib_comparison}). Then, we compute the CCF using the reference case. Instead of comparing the value of the correlation itself, we use the profile of the correlation as a function of the input radial velocity. The idea is that the radial velocity axis can be directly transformed into a pressure axis using the calibration curve. The main advantage of this method is that it is fast since all layers are probed at once. We also argue that it is more accurate for cross-correlation spectroscopy since it does not rely on unphysical gradients of quantities.

Fig.~\ref{fig:contrib_comparison} shows the comparison of the contribution for the three methods, and for V and Na. The case of Na shows why the density-based contribution function cannot be trusted to map Doppler shift measurements. The transmission spectrum of Na is dominated by the D1 and D2 lines. These are among the strongest lines in the optical range, and therefore expect it to probe the low pressure. However, the related contribution function announces a pressure of $P=10^{-2}-10^{-3}$\,bar. In fact, the intrinsic information given by this function is the pressure level from which the photons of the D1 and D2 lines where absorbed. However, these lines are so wide in velocity space that most photons are absorbed by the wings, and not the core. Conversely, the position of the peak of the line is determined by a much smaller amount of photons, coming from higher in the atmosphere. That is why the two other methods disagree by orders of magnitude, they predict the pressure layer probed by these photons absorbed close to the core of the line only. We also notice that probing the contribution level by level is subject to a result with positive and negative contributions due to effects of varying continuum, which is relatively hard to interpret. This behaviour is replicated for any species that has relatively broad and strong spectral lines inside its line list, such as Na, Ca+, Mg, Fe, and Cr. The two velocity-based methods manage to take into account the fact that the peak of absorption is weighting more in the Doppler shift estimation than the continuum. In the case of V, the two velocity-based contribution also agree with each other with predictions of $P\approx 10^{-3} $\,bar. However, the density-based contribution function underestimates the result by a factor $\approx 7$. Therefore, we completely reject the first method that uses variations of density to compute the contribution functions. We choose to stick to the contribution function computed from the new method that uses a calibrated wind shear curve. We believe that is the most coherent contribution function out of the three described in this section, since it relies on processes that are closer to the actual data reduction and analysis. Finally, this method is also much faster because it only requires the computation of a single spectrum, instead of one per pressure layer (usually $\sim 100$ layers are used).

\section{Additional figures}
\label{App:additional_figs}

\begin{figure}
    \centering
    \includegraphics[trim={1cm 0.5cm 2cm 2cm},clip, width=\linewidth]{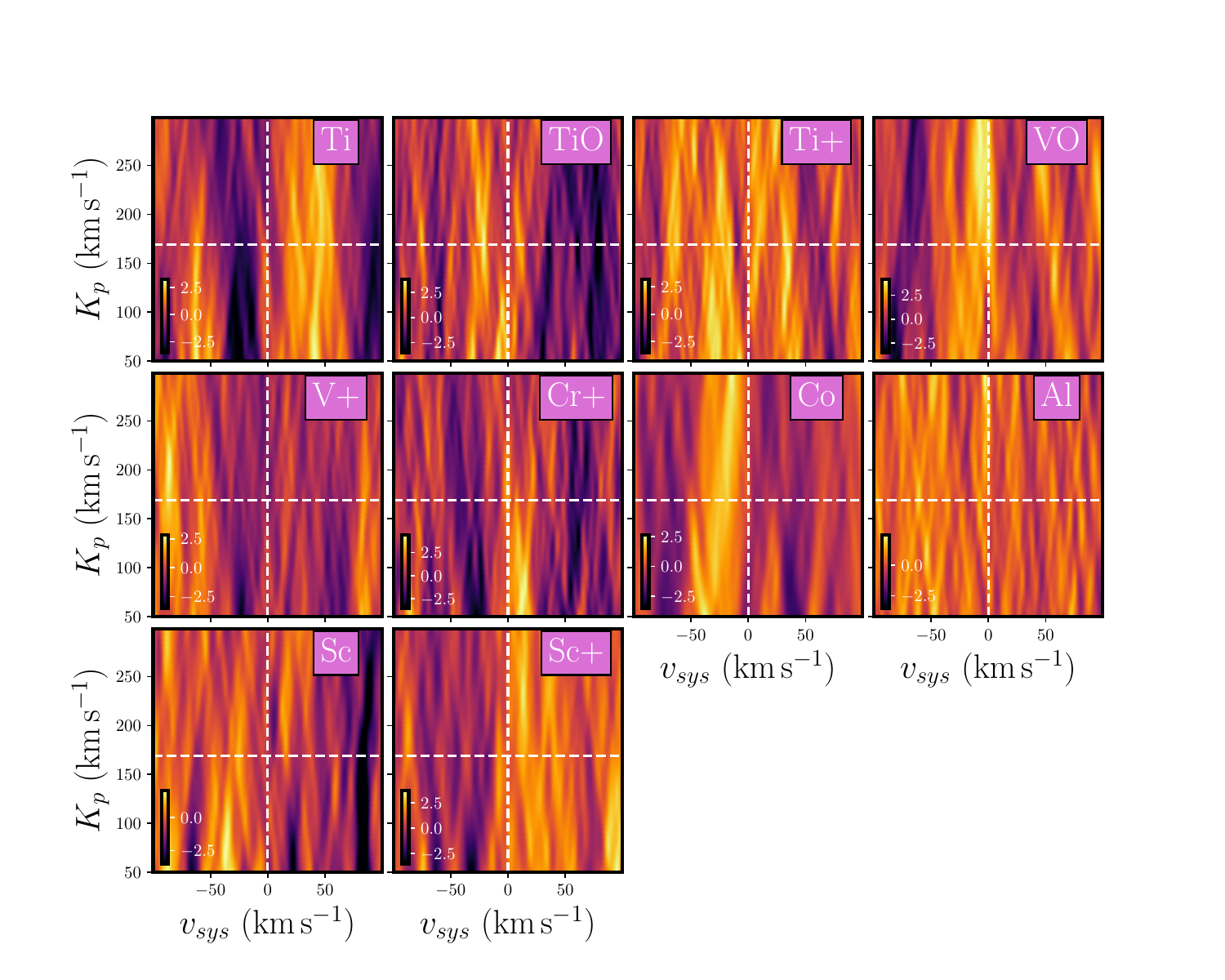}
    \caption{Same as Fig.~\ref{fig:detection_maps}, with 10 undetected species.}
    \label{fig:undetection_maps}
\end{figure}

\begin{figure}
    
    \includegraphics[width=0.7\linewidth]{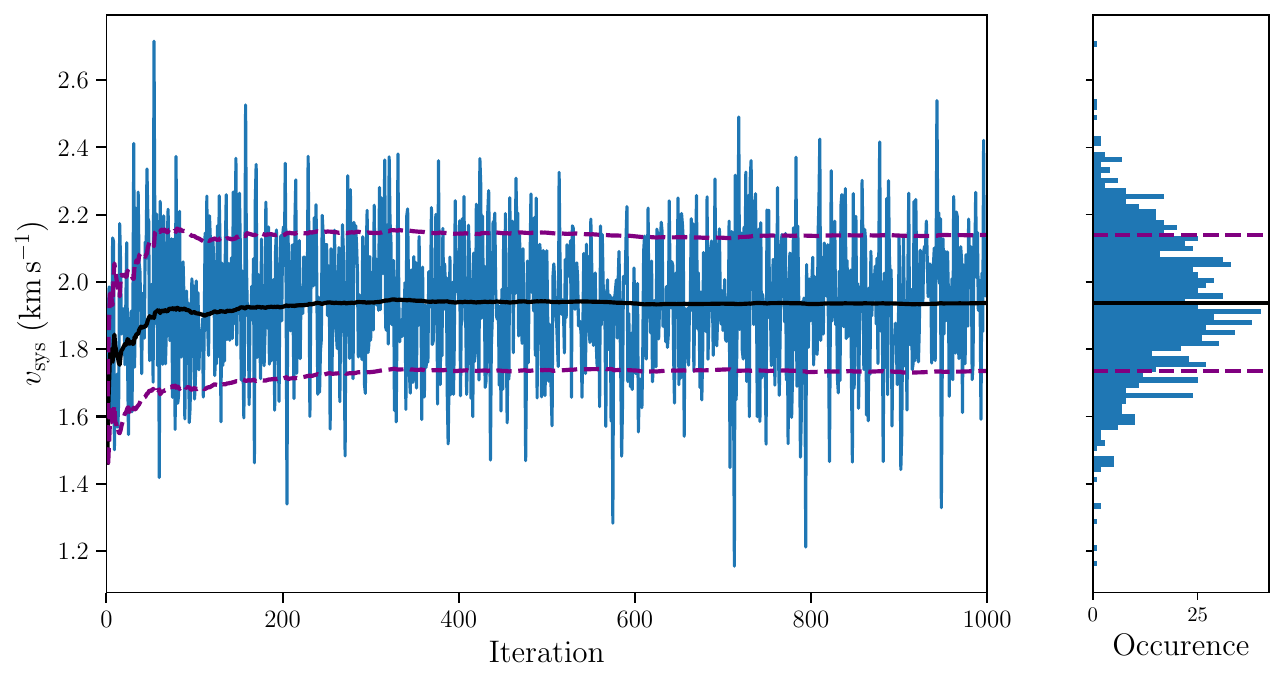} \\
    \sidecaption
    \includegraphics[width=0.7\linewidth]{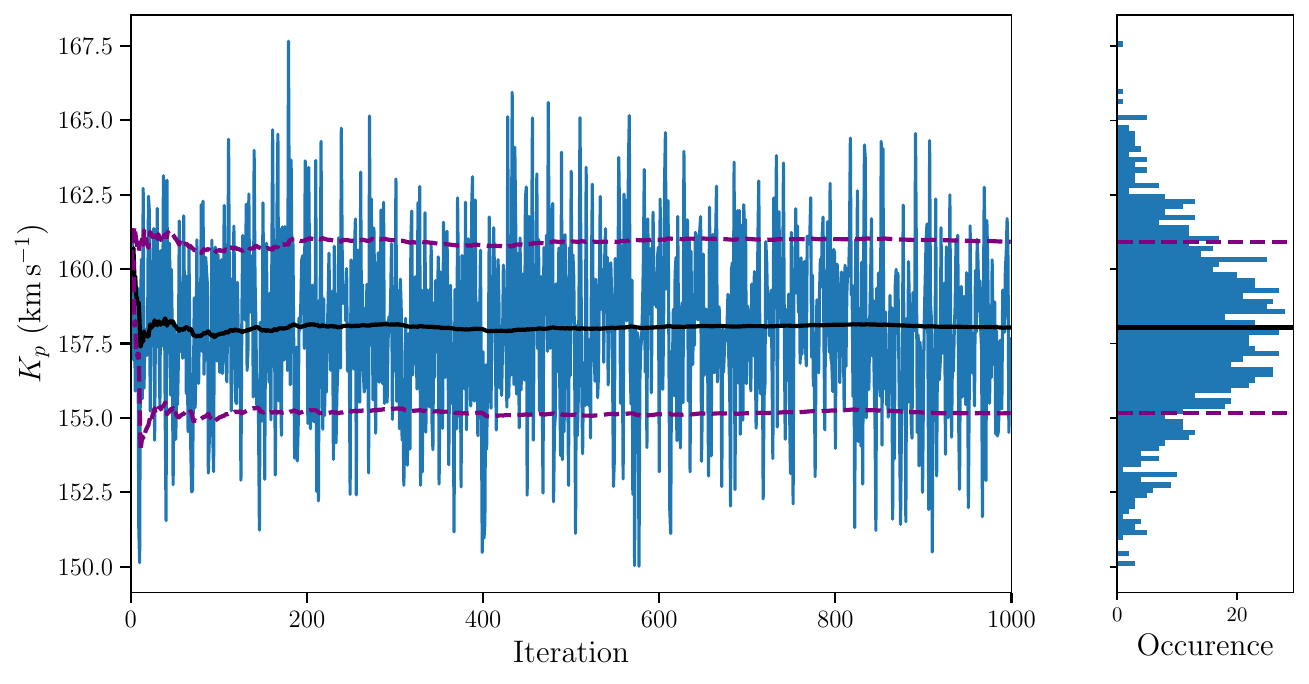} 
    \caption{Bootstrap convergence test on $v_\mathrm{sys}$ (top panels) and $K_p$ (bottom panels), using 1000 Monte-Carlo iterations for the Na detection. The left panels show the values obtained for each iteration of the method. The black solid line represents the average of the $N$ first samples, while the purple dashed lines are the $\pm1 \sigma$ deviation of the $N$ first samples. The right panels show the histogram of the distribution of the obtained values, with the black solid line and purple dashed lines representing respectively the average, and $\pm1 \sigma$  deviation.}
    \label{fig:bootstrap}
\end{figure}

\begin{figure}
    \centering
    \includegraphics[width=0.9\linewidth]{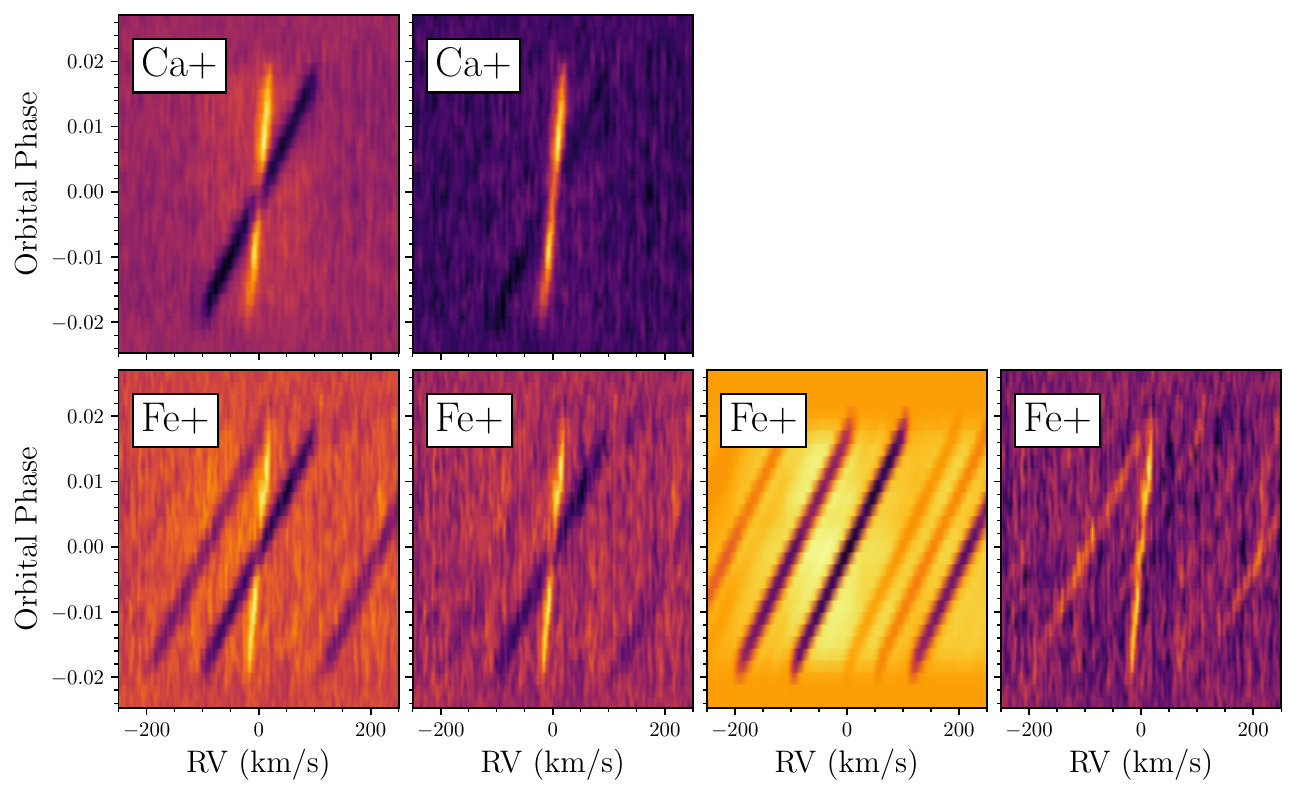}    \caption{CCFs of Ca+ and Fe+ as a function of the orbital phase and the radial velocity shift RV. Starting from the left, the first column shows the CCFs with no RM correction. The second column displays the CCFs computed using initial data divided by the {\tt{StarRotator}} residuals. The correction is satisfactory for Ca+, but important residuals are still visible for Fe+. The third column is a RM mask model computed by cross-correlating the {\tt{StarRotator}} spectra with the template. Finally, the last column represents the CCF after fitting and subtracting the RM mask to the data. The Fe+ CCF is now corrected to a satisfactory level, similarly to the one of Ca+. However, the consequence is that aliases are now slightly over corrected.}
    \label{fig:RM_masks}
\end{figure}

\begin{figure}
    \includegraphics[width=0.35\linewidth]{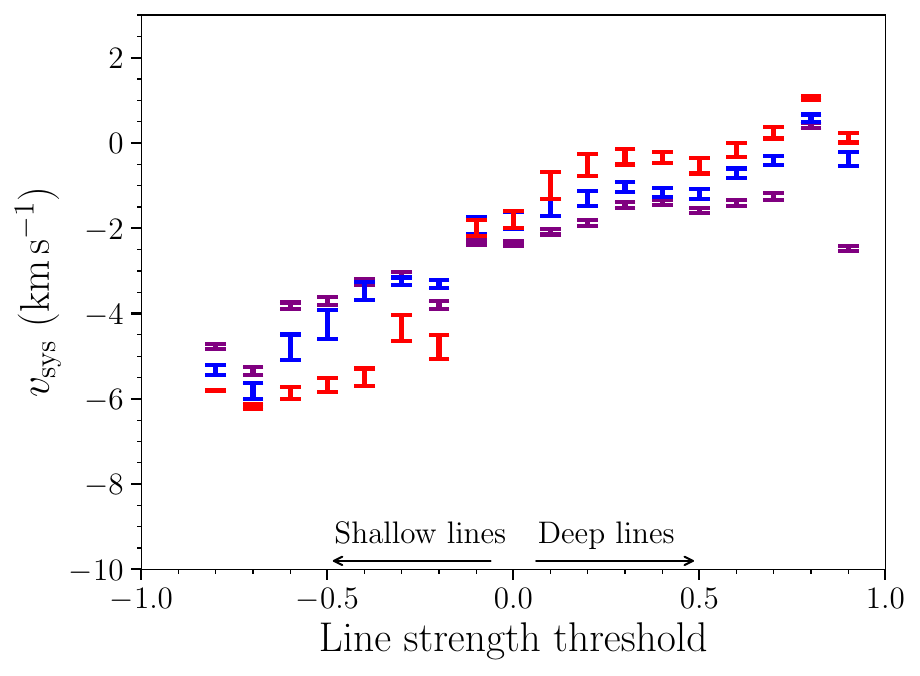}
    \includegraphics[width=0.31\linewidth]{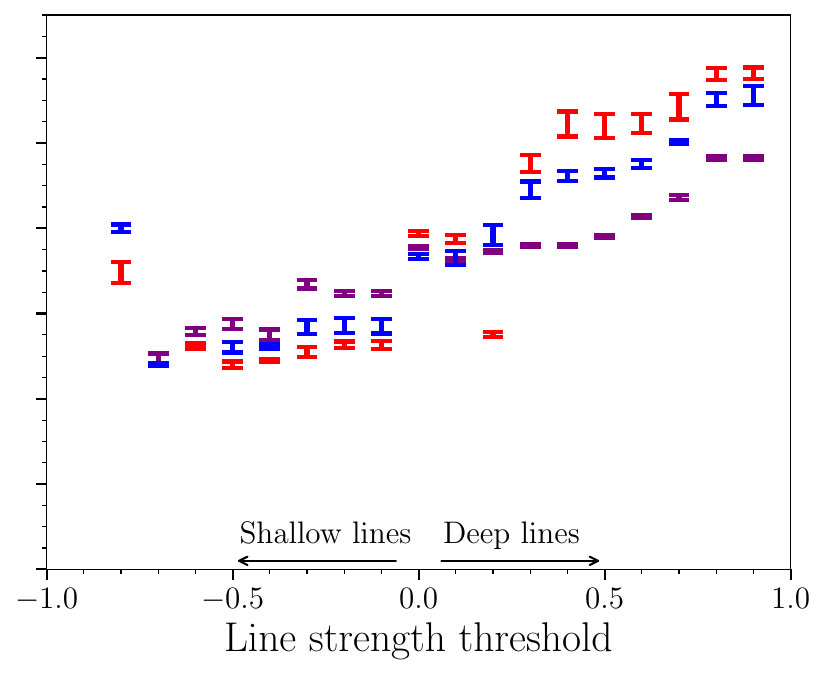}
    \includegraphics[width=0.31\linewidth]{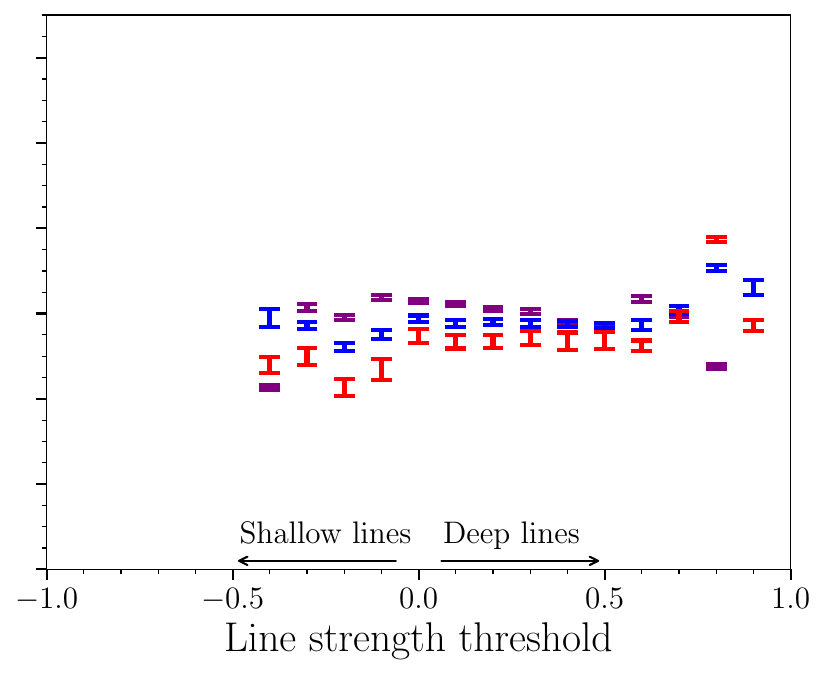}    
    \caption{Fitted velocity of Fe, Cr, and Ca as a function of the line strength threshold, respectively in the right, middle, and left panels. The threshold varies between -1 and 1, with negative values progressively selecting weak lines, while positive values progressively selecting strong lines. Each point is fitted with 3 methods: 2D Gaussian fit of the $K_p-v_\mathrm{sys}$ map (Purple), 1D Gaussian fit of the $K_p-$averaged $K_p-v_\mathrm{sys}$ map (Blue) and 1D Gaussian of the CCF where the maximum detection $K_p$ is achieved. The line strength threshold represents the fraction $f$ of the line depth that we filter inside the template, based on the depth of the strongest spectral line $D_{max}$. For example, $f=0.3$ means that all lines that are stronger than $0.3\times D_{max}$ are considered in the template. Negative fractions are opposite filtering, i.e. $f=-0.3$ means that all lines that are weaker than $(1 - 0.3)\times D_{max} = 0.7\times D_{max} $ are considered in the template. This representation with positive and negative values allows for a continuous filtering that gradually restricts the template.}
    \label{fig:all_cut_param_Fe_Cr_Ca}
\end{figure}

\begin{figure}
    \centering
    \includegraphics[width=0.8\linewidth]{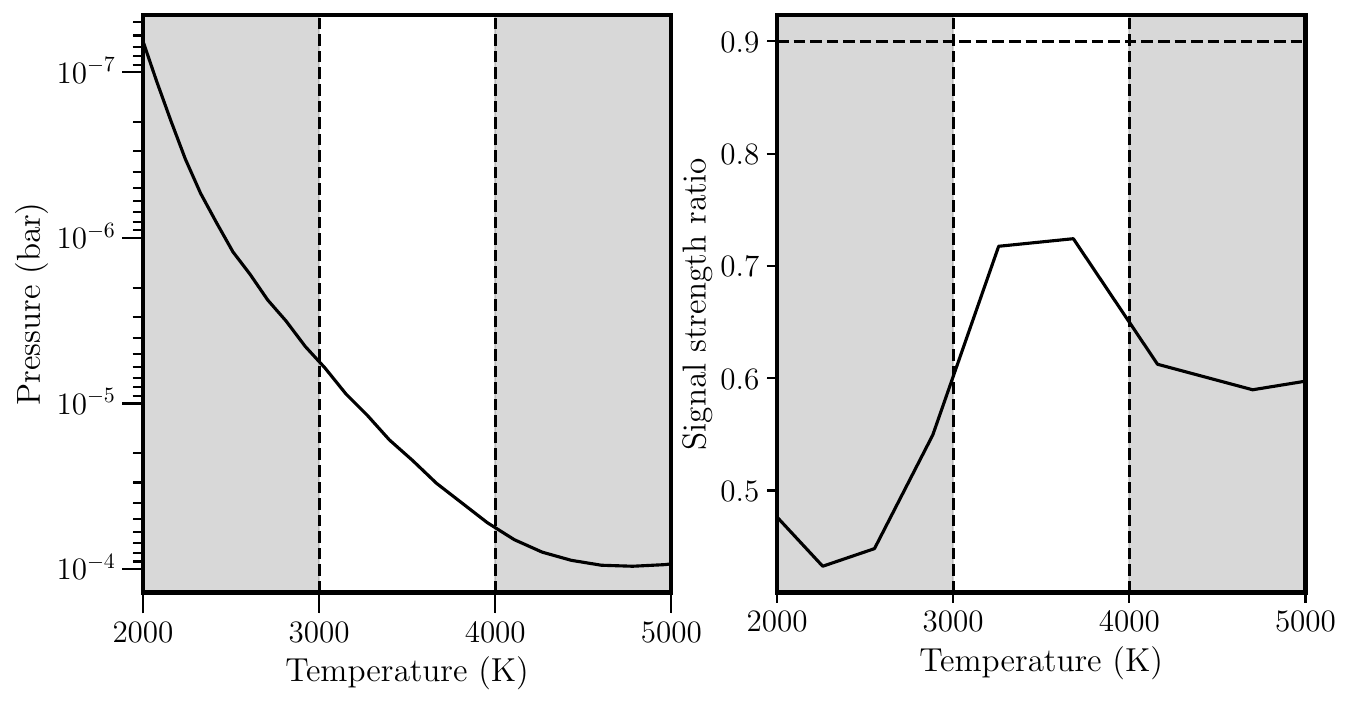}
    \caption{Same as Fig.~\ref{fig:P_and_SNR_variations_with_T}, but with Na.}
    \label{fig:P_and_SNR_of_Na}
\end{figure}

\begin{figure}
    \centering
    \includegraphics[width= \linewidth]{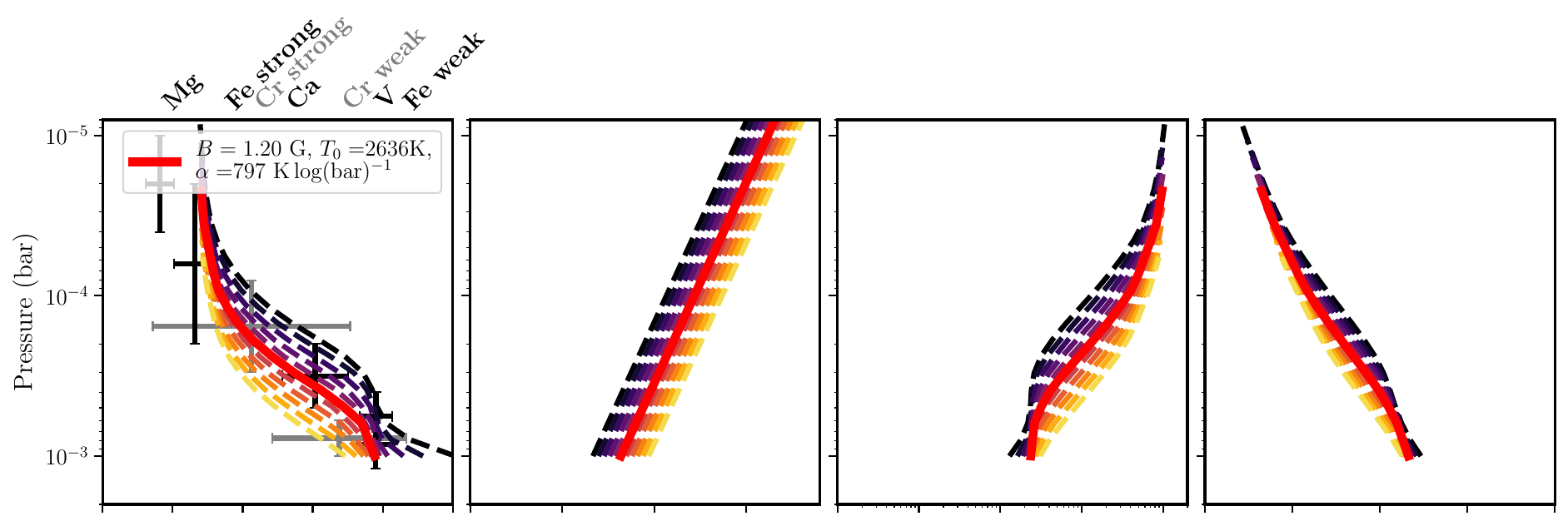} \\
    \includegraphics[width=\linewidth]{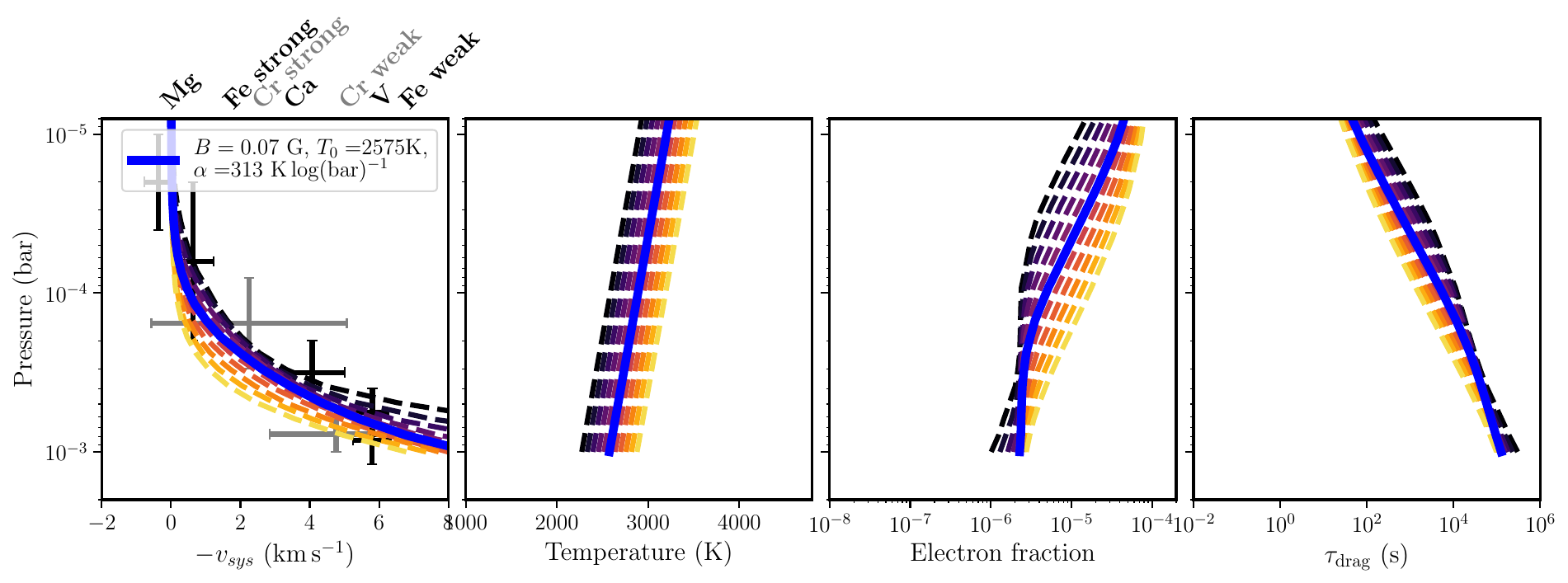} 

    \caption{Same as Fig.\ref{fig:alpha_var_model}, but when varying the temperature at $10^{-3}$\,bar $T_0$ instead of the slope of the $P$-$T$ profile. The absolute temperature of the profile is shifting the overall wind speed to higher or lower values. Similar behaviour is observed for the magnetic field $B$. Consequently, there is a degeneracy between these two parameters with no further information.}
    \label{fig:T0_var_model}
\end{figure}

\end{appendix}

\twocolumn

\end{document}